\documentclass[12pt]{article}
\usepackage{amscd,amssymb,amsmath,latexsym,enumerate}
\usepackage[mathscr]{euscript}
\usepackage{mathrsfs}
\usepackage{epsfig}
\usepackage{fancybox}
\usepackage{verbatim}
\usepackage{tikz}
\usepackage{tikz-cd}
\usetikzlibrary{arrows}

\usepackage{todonotes}
\usepackage{multicol}
\usepackage{graphicx}
\usepackage{amsfonts}
\usepackage{amsthm}
\usepackage{amsmath}
\usepackage{hyperref}
\usepackage{mathtools}

\usepackage{color}

\usepackage{xcolor}
\definecolor{MyBlue}{cmyk}{1,0.13,0,0.63}
\definecolor{MyGreen}{cmyk}{0.91,0,0.88,0.52}
\newcommand{\mylinkcolor}{MyBlue}
\newcommand{\mycitecolor}{MyGreen}
\newcommand{\myurlcolor}{black}

\usepackage{hyperref}
\hypersetup{%
  bookmarksnumbered=true,bookmarksopen=false,%
  plainpages=false,
  linktocpage=true,%
  colorlinks=true,breaklinks=true,%
  linkcolor=\mylinkcolor,citecolor=\mycitecolor,urlcolor=\myurlcolor,%
  pdfpagelayout=OneColumn,%
  pageanchor=true,%
}

\title{Bulk-interface correspondence \\ for lossless topological photonic crystals}

\author{Timo Feistl, 
Hermann Schulz-Baldes
\\
\\
{\small FAU Erlangen-N\"urnberg, Department Mathematik, Cauerstr. 11, D-91058 Erlangen, Germany}
}

\date{ }

\newtheorem{theorem}{Theorem}[section]
\newtheorem{proposition}[theorem]{Proposition}
\newtheorem{lemma}[theorem]{Lemma}
\newtheorem{corollary}[theorem]{Corollary}

\newtheorem{remark}[theorem]{Remark}

\newtheorem{assumption}[theorem]{Assumption}

\newcommand{\NM}{{\mathbb N}}
\newcommand{\RM}{{\mathbb R}}

\newcommand{\Hh}{{\cal H}}

\def\esssup{\mathop{\rm ess\,sup}}

\newcommand{\id}{{\mbox{\rm\tiny id}}}
\newcommand{\ap}{{\mbox{\rm\tiny ap}}}
\newcommand{\idB}{{\mbox{\rm id}}}

\newcommand{\ev}{{\mbox{\tiny\rm ev}}}
\newcommand{\evB}{{\mbox{\rm ev}}}

\newcommand{\loc}{{\mbox{\tiny\rm loc}}}
\newcommand{\WH}{{\mbox{\tiny\rm WH}}}

\newcommand{\Ch}{{\rm Ch}} 
\newcommand{\Ind}{{\rm Ind}}

\newcommand{\Aut}{{\rm Aut}}

\newcommand{\Coc}{{\mbox{Co}}}

\newcommand{\bulk}{{\mbox{\rm\tiny bulk}}}

\begin{document}

\maketitle

\begin{abstract}
A bulk-interface correspondence for planar interfaces between two lossless photonic crystals in spatial dimension $2$ and $3$ is proved using the exponential map of $K$-theory for a suitable short exact sequence of $C^*$-algebras. After pairing with cyclic cohomology, this allows to give a rigorous proof of Haldane and Raghu's claim that the number of edge photon modes at the interface is a topologically robust quantity that can be expressed by Chern numbers of suitable energy bands of the bulk systems. In particular, a rigorous meaning to the Chern numbers of the lowest energy band of the Maxwell Hamiltonian is given. 
\vspace{.1cm}

\noindent {\bf Keywords:} bulk-interface correspondence, topological photonic crystals 



\end{abstract}



\section{Introduction}
Topological photonic crystals provide a setting in which robust wave phenomena can arise from the global topology of the underlying bulk band structure. 
Similarly to the case of electronic solid state systems, the photonic band structure may carry non-trivial topological invariants whose physical manifestation as robust boundary-localized photon modes at the interface between topologically distinct media has been confirmed experimentally ({\it e.g.} \cite{Wang,Ski,Pen}) and numerically ({\it e.g.} \cite{Ski2,Pru,Oo,Dev2}). 
The precise relation between bulk topological data and the spectral and localization properties of boundary states, the bulk-interface correspondence, has consequently become a central theme in topological photonics and has been investigated extensively in a variety of settings \cite{Ts,Oz,CL,CL24,WLC}.

\vspace{.2cm}

Following \cite{HR}, we will use the Hamiltonian formulation of source-free classical electrodynamics in an approximation that neglects the frequency dependence of the material weights $\epsilon$ and $\mu$. In this work, both of the weights are supposed to be $1$-periodic in the bulk and hence homogeneous configurations (like random or quasiperiodic weights) are not considered here, even though the formalism would in principle allow to cover such cases. Specifically, this means that for spatial dimension $d\in \{2,3\}$ and frequency $\omega$, the electromagnetic field $(H,E):\mathbb{R}^d\rightarrow \mathbb{C}^6$ satisfies 
\begin{equation}
    \label{eq: eigenvalue problem Maxwell}
    \begin{pmatrix}
        0& -i\,\mathrm{rot}^{[d]}\\
        i\,\mathrm{rot}^{[d]}&0
    \end{pmatrix}\begin{pmatrix}
        H\\E
    \end{pmatrix}=\omega \begin{pmatrix}
        \mu&0\\
        0&\epsilon
    \end{pmatrix}\begin{pmatrix}
        H\\E
    \end{pmatrix},
\end{equation}
where 
\begin{equation*}
    \mathrm{rot}^{[3]}=\begin{pmatrix}
        0&-\partial_3&\partial_2\\
        \partial_3&0&-\partial_1\\
        -\partial_2&\partial_1&0
    \end{pmatrix} \quad \text{ and } \quad  \mathrm{rot}^{[2]}=\begin{pmatrix}
        0&0&\partial_2\\
        0&0&-\partial_1\\
        -\partial_2&\partial_1&0
    \end{pmatrix}.
\end{equation*}
A single $d$-dimensional bulk photonic crystal is then given by specifying material weights 
\begin{equation}
V_{\bulk}=\begin{pmatrix}
    \mu &0\\
    0&\epsilon
\end{pmatrix}:\mathbb{R}^d\rightarrow \mathbb{C}^{6\times 6},
\label{eq-VDiag}
\end{equation}
which is hence assumed to be $1$-periodic as well as self-adjoint and uniformly bounded from above and from below away from $0$.  Then 
\begin{equation*}
    H_{V_{\bulk}}^{[d]}=V_{\bulk}^{-\frac{1}{2}}\begin{pmatrix}
        0& -i\,\mathrm{rot}^{[d]}\\
        i\,\mathrm{rot}^{[d]}&0
    \end{pmatrix}V_{\bulk}^{-\frac{1}{2}}
\end{equation*}
is self-adjoint on an appropriate domain in $L^2(\mathbb{R}^d,\mathbb{C}^6)$ and \eqref{eq: eigenvalue problem Maxwell} can be rewritten as the eigenvalue problem
\begin{equation*}
    H_{V_{\bulk}}^{[d]}\psi=\omega \psi \quad \text{ where }\quad \psi =V_{\bulk}^{\frac{1}{2}}\begin{pmatrix}
        H\\E
    \end{pmatrix}.
\end{equation*}
Therefore, following the literature ({\it e.g.} \cite{HR,Oz,dNL2,CL}), this Maxwell-Hamiltonian $H_{V_{\bulk}}^{[d]}$ will be used to describe the lossless bulk photonic crystal. The so-called longitudinal modes in the infinite dimensional kernel of the Maxwell-Hamiltonian do not satisfy the divergence part of the Maxwell equations and are thus unphysical (see \cite{Wed} and \cite{dNL2} for a detailed discussion). We will, however, not immediately discard them and instead manually deal with the kernel later for technical reasons. Let us stress that the material weights are not required to be real-valued, namely gyrotropic photonic crystals which can break the time-reversal symmetry and thus exhibit topological behavior can be considered ({\it e.g.} \cite{HR,Oz}). Further let us note that there is also a second order version of the Maxwell Hamiltonian (see {\it e.g.} \cite{dNL2}) for which bulk-boundary correspondence results have been established in certain settings using more direct microlocal \cite{Dro,FB,LZ}  instead of $K$-theory techniques.

\vspace{.2cm}

The aim is to study the interface between two photonic crystals in the half-spaces $\{x_1>0\}$ and $\{x_1<0\}$ with a planar soft edge $\{x_1=0\}\subseteq \mathbb{R}^d$. This will be modeled by a suitable material weight $V$ on all of $\RM^d$ which asymptotically agrees with two bulk photonic crystals $V_\pm$ for $x_1\rightarrow \pm\infty$, while still satisfying Assumption~\ref{as: assumptions on V}. The associated interface Hamiltonian is denoted $H_V^{[d]}$. For the bulk-interface correspondence, focus on a situation where both bulk Hamiltonians $H_{V_\pm}^{[d]}$ have common gaps $0<\omega_1<\omega_2<...$ in their spectra. That this can happen for suitable $V$ is well established numerically and in several special cases also rigorously. For example \cite{Fil} proves gaps of $H_V^{[3]}$ for certain periodic, but diagonal $V$ and \cite{Fig} treats the related problem of gaps of the second order Maxwell operator in $2d$. Given such common bulk gaps, Haldane and Raghu \cite{HR,HR2} famously predicted that  topological photonic Hamiltonians $H_V$ host edge modes in the bulk gaps which are localized along the interface and that the number of these edge modes weighted by their direction of propagation $\#_{\omega_N}$ in the bulk gap $\omega_N$ is a topologically protected quantity. Explicitly, for $d=2$, they give the formula 
\begin{equation}
    \#_{\omega_N}
    =\sum_{n=0}^{N-1}\delta \Ch_{n},
\label{eq-2dIDIntro}
\end{equation}
where for $n\geq 1$, $\delta\Ch_{n}=\Ch_{n,+}-\mathrm{Ch}_{n,-}$ is the difference of the Chern numbers $\mathrm{Ch}_{n,\pm}$ of the spectral projection $P_{(\omega_n,\omega_{n+1})}(H_{V_\pm}^{[2]})$ of the bulk Maxwell Hamiltonians $H_{V_\pm}^{[2]}$ onto the energy band between the gaps $\omega_{n}$ and $\omega_{n+1}$.  To give a rigorous meaning to  $\delta\Ch_{0}$ associated to the lowest frequency band in \eqref{eq-2dIDIntro} is one of the main achievements of this work. This is based on a regularization procedure which is explained in detail in Corollary~\ref{cor: Haldane formula}.  The identity \eqref{eq-2dIDIntro} is, of course, similar to  bulk-interface correspondence in the integer quantum Hall effect, for which it has been established rigorously by a variety of techniques \cite{KSV,Bal,dNG,DZ,dNGP,Bou}. The proof of \eqref{eq-2dIDIntro} uses several prior results from the series of works \cite{dNL1,dNL2,dNL3} as well as the more recent treatment of the bulk-boundary correspondence for unbounded translation-invariant Hamiltonians \cite{KSt}.

\vspace{.2cm}

For the proof of \eqref{eq-2dIDIntro} we follow the well-established framework of using a suitable short exact sequence of $C^*$-algebras
\begin{equation}
    \label{eq: intro short exact seq periodic}
    0\rightarrow \mathcal{E}_d\rightarrow \hat{\mathcal{A}}_d\rightarrow \mathcal{A}_d\oplus\mathcal{A}_d\rightarrow 0,
\end{equation}
where $\mathcal{A}_d\oplus\mathcal{A}_d$, $\mathcal{E}_d$ and $\hat{\mathcal{A}}_d$ contain the relevant observables in the two asymptotic bulks, on the edge between them and on the entire interface system respectively.  Similar short exact sequences have been used previously for bulk-interface or bulk-boundary correspondences in tight-binding models (see \cite{dNG,dNGP} and also \cite{PS} for an overview and more references) or in translationally invariant continuum models \cite{KSt}. Here $1$-periodic instead of fully translationally invariant continuum bulk models are studied. The appropriate $C^*$-algebras are defined and characterized in Section~\ref{sec: algebras for periodic continuous media}. 

\vspace{.2cm}

To explain how the exact sequence \eqref{eq: intro short exact seq periodic} is put to work, let us focus on the case $d=2$ and a given bulk gap $\omega_n$ (for both bulks). Associated to $\omega_n$ is then relatively straight-forward to construct a corresponding edge invariant $\bigl[E_{\omega_n}(H_V^{[2]})\bigr]_1$ as an element of the $K_1$-group $K_1(\mathcal{E}_2)$ of the edge $C^*$-algebra $\mathcal{E}_2$.  The main result, Theorem~\ref{th: bulk interface correspondence for Maxwell}, then uses the exponential map of $K$-theory 
\begin{equation*}
    \partial: K_0(\mathcal{A}_2)\oplus K_0(\mathcal{A}_2)\rightarrow K_1(\mathcal{E}_2)
\end{equation*}
associated with the short exact sequence \eqref{eq: intro short exact seq periodic} to express the edge invariants $\bigl[E_{\omega_N}(H_V^{[2]})\bigr]_1\in K_1(\mathcal{E}_2)$ as image of  suitable elements of the $K_0$-group $K_0(\mathcal{A}_2)$ of the bulk algebra which are regularizations of the bulk projections $P_{(\omega_n,\omega_{n+1})}(H_{V_\pm}^{[2]})$. The number of edge  modes $\#_{\omega_N}$ and the Chern numbers then arise from this $K$-theoretic bulk-interface correspondence by pairing the edge  invariants $\bigl[E_{\omega_N}(H_V^{[2]})\bigr]_1$ and the bulk $K_0$-invariants with suitable cyclic cocycles on the algebras. These cyclic cocycles and their domains are set up for the periodic continuum situation in Section~\ref{sec: duality of Chern}.  Theorem~\ref{th: duality of chern pairings} then proves a duality property of the pairings with cyclic cohomology. This extends similar duality results that are known for the Wiener-Hopf extension \cite{KS,SSto} to the bulk-interface short exact sequence \eqref{eq: intro short exact seq periodic}. 

\vspace{.2cm}

The main obstacle in applying the standard framework sketched above \cite{KRS,KS,PS,SSto,KSt}   to photonic crystals is that it is subtle to check which continuous functional calculus of the Maxwell Hamiltonian takes values in the above $C^*$-algebras, owing to the fact that this operator is unbounded and has a large kernel that is not isolated from the rest of the spectrum. Indeed it turns out that while for $n\geq 1$,  $P_{(\omega_n,\omega_{n+1})}(H^{[d]}_{V_\pm})$ lie in the bulk algebra and can thus directly be used to define elements of $K_0(\mathcal{A}_2)$ and corresponding Chern numbers $\mathrm{Ch}_{n,\pm}$, the lowest energy band is problematic. The Maxwell Hamiltonians do not have a gap at or directly above $0$ and generically, neither $P_{(0,\omega_1)}(H^{[d]}_{V_\pm})$ nor $P_{[0,\omega_1)}(H^{[d]}_{V_\pm})$ nor $P_{(-\omega_1,\omega_1)}(H^{[d]}_{V_\pm})$ lie in the bulk algebra or its unitization.  As the kernel of the Maxwell Hamiltonian contains the unphysical longitudinal modes, it would be natural to restrict the attention to its orthogonal complement and correspondingly consider $P_{(-\omega_1,\omega_1)}(H^{[d]}_{V_\pm})-P_{\{0\}}(H^{[d]}_{V_\pm})$.  However, this projection still does not lie in the bulk algebra or its unitization. This is a consequence of the fact that the kernel is not isolated from the rest of the spectrum. It will be discussed in Section~\ref{sec: setup} that after Bloch-Floquet transforming and viewing the projections as vector bundles over the Brillouin torus $\mathbb{T}^2$, removing the entire kernel creates a discontinuity at $0\in \mathbb{T}^2$. This difficulty was already noted in \cite{dNL3}.  In $d=2$, this problem is fixed by regularizing the bulk Maxwell-Hamiltonians, that is by considering a small analytic perturbation $H^{[d]}_V(s)$ with the property that $P_{(-\omega_1,\omega_1)}(H^{[d]}_{V_\pm}(s))-P_{\{0\}}(H^{[d]}_{V_\pm}(s))$ now does lie on the bulk algebra for $s\ne 0$. We then show that for small enough $s$, the edge  invariant of the regularized Maxwell-Hamiltonian agrees with the unregularized one (Theorem~\ref{th: bulk interface correspondence for Maxwell}). This, in particular, recovers Haldane and Raghu's formula for the number of edge  modes (Corollary~\ref{cor: Haldane formula}). 

\vspace{.2cm}

In Section~\ref{sec: 3D photonic crystals}, we show that $3d$ photonic crystals behave analogously (Theorem~\ref{th: bulk interface 3D}), provided that the topological invariant of the lowest bulk energy band is suitably defined. As no useful $3d$ regularization is known, we are unable to define this invariant as a class in $K_0(\mathcal{A}_3)$. However, for the proof of Theorem~\ref{th: bulk interface 3D lowest band} a layer stacking argument is applied which  nevertheless yields a bulk-interface correspondence of the numerical topological invariants, namely  the number of edge  modes is equal to a suitable bulk Chern number. This is then analogous to the $3d$ quantum Hall effect.


\section{$C^*$-algebraic description of edges}
\label{sec: algebras for periodic continuous media}

This section sets up the short exact sequence \eqref{eq: intro short exact seq periodic} for the bulk-interface correspondence of periodic continuum models and the bulk, interface and edge $C^*$-algebras appearing in it. Several aspects of this are scattered throughout the literature, and, in particular, the algebras themselves are known.  But for the present purposes, it is necessary to combine them into a short exact sequence and further to study certain faithful representations that physically correspond to position and momentum space as well as their relation via the Bloch-Floquet and Zak transforms. The Maxwell Hamiltonians $H_V^{[d]}$ are unbounded and will turn out to be affiliated to the $C^*$-algebras, and this section sets up some of the technical details required to verify this. All of this is spelled out in some detail and for general spatial dimension $d\in\mathbb{N}$ as it might also be of independent interest to describe bulk-interface correspondences in other ({\it e.g.} electronic) periodic continuous topological systems. 

\vspace{.2cm}

Let $\alpha:\mathbb{R}^d\rightarrow \Aut(C(\mathbb{T}^d))$ be the natural $\mathbb{R}^d$ action by translations on the $C^*$-algebra $C(\mathbb{T}^d)$ of continuous functions on the $d$-torus $\mathbb{T}^d$ of side length $1$; that is $\alpha_y(f)(k)=f([k-y])$ for $f\in C(\mathbb{T}^d)$. 
Here and throughout, $[x]$ denotes the equivalence class of $x\in\mathbb{R}^d$ in $\mathbb{T}^d$ for the natural quotient projection $\mathbb{R}^d\rightarrow\mathbb{T}^d$. Then $(C(\mathbb{T}^d), \mathbb{R}^d,\alpha)$ is a $C^*$-dynamical system and we can define the bulk algebra in $d$ dimensions as the corresponding crossed product 
\begin{equation*}
    \mathcal{A}_d= C(\mathbb{T}^d)\rtimes_\alpha \mathbb{R}^d.
\end{equation*}
This is a special case of the algebras studied in \cite[Section 4]{BdN}, see in particular \cite[Example 4.3]{BdN}. 
\begin{proposition}
\label{prop: properties of the bulk}
For $d\in\mathbb{N}$, the bulk algebra $\mathcal{A}_d$ has the following properties.
    \begin{enumerate}
        \item[(i)] $\mathcal{A}_d= C(\mathbb{T}^d)\rtimes_\alpha \mathbb{R}^d\cong C(\mathbb{T}^d)\otimes K\bigl(L^2([0,1]^d)\bigr)\cong C\bigl(\mathbb{T}^d, K\bigl(L^2([0,1]^d)\bigr)\bigr)$ where $K(L^2([0,1]^d))$ denotes the $C^*$-algebra of compact operators on $L^2([0,1]^d)$. In particular, $\mathcal{A}_d$ is stable and nuclear. 
        \item[(ii)] $\mathcal{A}_d\cong \mathcal{A}_{d-1}\otimes \mathcal{A}_1$
        \item[(iii)] $K_0(\mathcal{A}_d)\cong K_1(\mathcal{A}_d)\cong\mathbb{Z}^{2^{d-1}}$
        \item[(iv)] For every $y\in\mathbb{R}^d$, the map 
$$
            \bar{\alpha}_y:C_{\mbox{\rm\tiny c}}\bigl(\mathbb{R}^d,C(\mathbb{T}^d)\bigr)\rightarrow C_{\mbox{\rm\tiny c}}\bigl(\mathbb{R}^d,C(\mathbb{T}^d)\bigr),\; 
            \qquad \bar{\alpha}_y(f)(s)=\alpha_y(f(s))\;,\;\;s\in\RM^d\;,
$$
extends to an automorphism of $\mathcal{A}_d=C(\mathbb{T}^d)\rtimes_\alpha \mathbb{R}^d$ and $\bar{\alpha}_{y_1}\circ\bar{\alpha}_{y_2}=\bar{\alpha}_{y_1+y_2}$ for all $y_1,y_2\in\mathbb{R}^d$.  
    \end{enumerate}
\end{proposition}

Here and throughout this article, tensor products of two $C^*$-algebras will always involve one nuclear one so that there is no ambiguity in the choice of the norm. It will sometimes be convenient, but not physically relevant, to set $\mathcal{A}_0=\mathbb{C}$. 

\begin{proof}
(i) is \cite[Theorem~4.30]{Wil} applied to the groups $G=\mathbb{R}^d$ and $H=\mathbb{Z}^d$ with $C^*(H)\cong C(\mathbb{T}^d)$.  
    (ii) follows immediately from (i).  Also  (iii) follows again from (i)  (or alternatively the Connes isomorphism) as  $K_*(\mathcal{A}_d)\cong K_*(C(\mathbb{T}^d))$ and the latter is given by $\mathbb{Z}^{2^{d-1}}$ (\cite[Section 6.5]{WO}). For item (iv) let us note that the continuity of $\alpha_y$ guarantees that for $f\in C_{\mbox{\rm\tiny c}}(\mathbb{R}^d, C(\mathbb{T}^d))$, one also has 
    \begin{equation*}
        \bigl(\mathbb{R}^d\ni s\mapsto \alpha_y (f(s))\bigr)\in C_{\mbox{\rm\tiny c}}(\mathbb{R}^d,C(\mathbb{T}^d)).
    \end{equation*} 
    Also $\bar\alpha_y$ is linear on $C_{\mbox{\rm\tiny c}}(\mathbb{R}^d, C(\mathbb{T}^d))$ and one can verify by computation that, since $\mathbb{R}^d$ is abelian, it is furthermore multiplicative and involutive. Explicitly for $f_1,f_2\in C_{\mbox{\rm\tiny c}}(\mathbb{R}^d, C(\mathbb{T}^d))$, we have on the one hand
    \begin{equation*}
        \bar\alpha_y(f_1*f_2)(s)=\alpha_y\bigl(f_1*f_2(s)\bigr)=\int_{\mathbb{R}^d}\alpha_y(f_1(r))\alpha_{y+r}(f_2(s-r))dr
    \end{equation*}
    and on the other hand 
    \begin{equation*}
        \bigl(\bar\alpha_y(f_1)*\bar\alpha_y(f_2)\bigr)(s)=\int_{\mathbb{R}^d}\bar\alpha_y(f_1)(r)\alpha_r\bigl(\bar\alpha_y(f_2)(s-r)\bigr)dr=\int_{\mathbb{R}^d}\alpha_y(f_1(r))\alpha_{r+y}(f_2(s-r))dr.
    \end{equation*}
Similarly $\bar\alpha_y(f_1^*)(s)=\alpha_y(f_1^*(s))=\alpha_y\bigl(\alpha_s(f_1(-s)^*)\bigr)=\alpha_{y+s}(f_1(-s)^*)$ as well as  $\bigl(\bar\alpha_y(f_1)\bigr)^*(s)=\alpha_s\bigl(\bigl(\bar\alpha_y(f_1)(-s)\bigr)^*\bigr)=\alpha_s\bigl(\alpha_y(f_1(-s))^*\bigr)=\alpha_{s+y}\bigl(f_1(-s)^*\bigr)$.

\vspace{.1cm}

    Now $\bar\alpha_y$ is clearly isometric for the $L^1$ norm on $C_{\mbox{\rm\tiny c}}\bigl(\mathbb{R}^d, C(\mathbb{T}^d)\bigr)$ because $\alpha_y$ is a *-automorphism. Thus \cite[Example 2.44 and Corollary 2.47]{Wil} guarantees that $\bar\alpha_y$ extends to a *-automorphism of $C(\mathbb{T}^d)\rtimes_\alpha\mathbb{R}^d$.  Lastly $\bar{\alpha}_{y_1}\circ\bar{\alpha}_{y_2}=\bar{\alpha}_{y_1+y_2}$  holds on $C_{\mbox{\rm\tiny c}}(\mathbb{R}^d, C(\mathbb{T}^d))$ and then extends by continuity and density. 
\end{proof}

There are several natural faithful representations of the bulk algebra $\mathcal{A}_d$.

\begin{proposition}[Evaluation representations of the bulk algebra]
\label{prop: bulk evaluation reps}
    For $k\in\mathbb{T}^d$ consider the *-homomorphisms $\evB_{k}:C(\mathbb{T}^d)\rightarrow \mathbb{C}, g\mapsto g(k)$ and the faithful representation $\pi_{C(\mathbb{T}^d)}$ of $C(\mathbb{T}^d)$ on $L^2(\mathbb{T}^d)$ which maps $f$ to the multiplication operator $M_f:L^2(\mathbb{T}^d)\ni \psi\mapsto f\psi $. Let $\pi:\mathcal{A}_d\rightarrow B\big(L^2(\mathbb{R}^d\times \mathbb{T}^d)\bigr)$ be the integrated form of the left regular representation of $(C(\mathbb{T}^d), \pi_{C(\mathbb{T}^d)})$ and $\pi_k:\mathcal{A}_d\rightarrow B(L^2(\mathbb{R}^d))$ be the integrated form of the left regular representation of $(C(\mathbb{T}^d),\evB_k)$ for each $k\in\mathbb{T}^d$. Further let $U_y\in U(L^2(\mathbb{R}^d))$ denote the unitary left shift $U_y\psi(x)=\psi(x-y)$ by $y\in\mathbb{R}^d$ that appears in the left regular representations. 
    \begin{enumerate}
        \item[(i)] $\pi$ is a faithful non-degenerate representation of $\mathcal{A}_d$ which for 
        $f\in C_{\mbox{\rm\tiny c}}\bigl(\mathbb{R}^d, C(\mathbb{T}^d)\bigr)$ is given by 
        \begin{equation}
            \label{eq: full rep bulk}
            \pi(f)(\Psi)(x,k)=\int_{\mathbb{R}^d}f(s)([k+x])\Psi(x-s,k)ds\qquad \mathrm{for}\;\Psi\in L^2(\mathbb{R}^d\times \mathbb{T}^d).
        \end{equation}
        \item[(ii)] For every $k\in\mathbb{T}^d$, $\pi_k$ is a faithful non-degenerate representation of $\mathcal{A}_d$.         For an element $f\in C_{\mbox{\rm\tiny c}}\bigl(\mathbb{R}^d, C(\mathbb{T}^d)\bigr)$, one has 
        \begin{equation}
            \label{eq: explicit evaluation rep bulk}
            \pi_k(f)(\psi)(x)=\int_{\mathbb{R}^d}f(s)([k+x])\psi(x-s)ds \qquad
            \mathrm{for}\; \psi\in L^2(\mathbb{R}^d)\;\mathrm{and}\;x\in\mathbb{R}^d.
        \end{equation}
        \item[(iii)] $U_y\pi_k(f)U_y^*=\pi_k(\bar\alpha_y(f))$ for all $y\in\mathbb{R}^d$ and $f\in\mathcal{A}_d$ as well as $k\in\mathbb{T}^d$.    In particular, for $y\in\mathbb{Z}^d$, one has  $U_y\pi_k(\cdot)U_y^*=\pi_k(\cdot)$ for all $k\in\mathbb{T}^d$ which is exactly the desired periodicity. (Note, however, that $\mathcal{A}_d$ does not contain all $A\in B(L^2(\mathbb{R}^d))$ with $U_yAU_y^*=A$ $\forall\,  y\in\mathbb{Z}^d$.)
        \item[(iv)] $\pi_k=\pi_0\circ\bar\alpha_{-k}=U_k^*\pi_0(\cdot)U_k$ for all $k\in\mathbb{T}^d$.
        Hence, all evaluation representations $\pi_k$ are unitarily equivalent. 
    \end{enumerate}
\end{proposition}
(i) is a special case of \cite[Proposition 5.10]{BdN}.
\begin{proof}
    $\pi_{C(\mathbb{T}^d)}$ is a nondegenerate and faithful representation of $C(\mathbb{T}^d)$ and thus the integrated form $\pi$ of the left regular representation of $\pi_{C(\mathbb{T}^d)}$ is non-degenerate by \cite[Lemma 2.17 and Proposition 2.23]{Wil} and faithful as a representation of the reduced crossed product $C(\mathbb{T}^d)\rtimes_{\alpha,r}\mathbb{R}^d$ by definition of the reduced crossed product (see {\it e.g.} \cite[Section 7.2]{Wil}). But $\mathbb{R}^d$ is amenable and thus the reduced and the full crossed product agree which means that $\pi$ is a faithful representation of $\mathcal{A}_d$. 

\vspace{.1cm}

    By definition, the left-regular representation $(\tilde\pi_{C(\mathbb{T}^d)},V_s)$ associated with $\pi_{C(\mathbb{T}^d)}$ is a representation on $L^2(\mathbb{R}^d, L^2(\mathbb{T}^d))$, which will be identified with $L^2(\mathbb{R}^d\times\mathbb{T}^d)$ throughout. Explicitly, it is given by 
    \begin{equation*}
        \tilde{\pi}_{C(\mathbb{T}^d)}(g)\Psi(x,k)=\pi_{C(\mathbb{T}^d)}(\alpha_{-x}(g))\Psi(x,k)=g([k+x])\Psi(x,k)
    \end{equation*}
    and $V_s\Psi(x,k)=\Psi(x-s,k)$ for $\Psi\in L^2(\mathbb{R}^d\times\mathbb{T}^d)$.
    Hence for $f\in C_{\mbox{\rm\tiny c}}(\mathbb{R}^d, C(\mathbb{T}^d))$, the integrated form is
    \begin{equation*}
        \pi(f)\Psi(x,k)=\int_{\mathbb{R}^d}\bigl(\tilde{\pi}_{C(\mathbb{T}^d)}(f(s))V_s\Psi\bigr)(x,k)ds=\int_{\mathbb{R}^d}f(s)([k+x])(V_s\Psi)(x,k)ds
    \end{equation*}
    for $\Psi\in L^2(\mathbb{R}^d\times\mathbb{T}^d)$.
    This is \eqref{eq: full rep bulk} and thus finishes the proof of (i). 

\vspace{.1cm}
    
    Analogously, the left-regular representation of $\evB_k$ is $(\tilde{\evB}_k,U_y)$ where 
    \begin{equation*}
        \tilde{\evB}_k:C(\mathbb{T}^d)\rightarrow B(L^2(\mathbb{R}^d)), 
        \qquad
        \tilde{\evB}_k(g)\psi(x)=\evB_k\bigl(\alpha_{-x}(g)\bigr)\psi(x)=g([k+x])\psi(x) 
    \end{equation*}
    and $U_y$ is as stated in the proposition. On general grounds, the integrated form $\pi_k$ is then a representation of the crossed product $\mathcal{A}_d$. For $f\in C_{\mbox{\rm\tiny c}}(\mathbb{R}^d,C(\mathbb{T}^d))$, one has by definition 
    \begin{equation}
        \pi_k(f)\psi(x)=\int_{\mathbb{R}^d}\bigl(\tilde{\evB}_k(f(s))U_s\psi\bigr)(x)ds=\int_{\mathbb{R}^d}f(s)([k+x])(U_s\psi)(x)ds
\label{eq: full rep bulk2}
    \end{equation}
    for $\psi\in L^2(\mathbb{R}^d)$ and this is \eqref{eq: explicit evaluation rep bulk}. 
    Comparing \eqref{eq: full rep bulk}  and \eqref{eq: full rep bulk2} now shows that for $f\in C_{\mbox{\rm\tiny c}}(\mathbb{R}^d,C(\mathbb{T}^d))$ and $\Psi\in L^2(\mathbb{R}^d\times\mathbb{T}^d)$, one has
    \begin{equation}
        \label{eq: direct sum rep stuff}
        \pi(f)\Psi(x,k)=\bigl(\pi_k(f)\Psi(\cdot,k)\bigr)(x).
    \end{equation}
    Note that the right hand side is well-defined for almost all $k\in\mathbb{T}^d$ since $\Psi\in L^2(\mathbb{R}^d\times\mathbb{T}^d)$ implies that $\Psi(\cdot,k)\in L^2(\mathbb{R}^d)$ for almost all $k$ by Fubini-Tonelli. This can be extended to all $f\in \mathcal{A}_d$ with a density argument. 
    Explicitly let $f\in \mathcal{A}_d$. For $n\in\mathbb{N}$, there is $f_n\in C_{\mbox{\rm\tiny c}}(\mathbb{R}^d,C(\mathbb{T}^d))$ such that $\|f-f_n\|<\frac{1}{n}$. Since representations are *-homomorphisms, this also guarantees that $\|\pi(f)-\pi(f_n)\|, \|\pi_k(f)-\pi_k(f_n)\|<\frac{1}{n}$ for all $k$.
    Now for $\Psi\in L^2(\mathbb{R}^d\times\mathbb{T}^d)$, this means that on the one hand $\pi(f_n)\Psi \rightarrow\pi (f)\Psi$ in $L^2(\mathbb{R}^d\times\mathbb{T}^d)$ and on the other hand 
        \begin{align*}
            \|\bigl(k\mapsto\pi_k(f_n)\Psi(\cdot,k)\bigr)-\bigl(k\mapsto\pi_k(f)\Psi(\cdot,k)\bigr)\|_2^2&=\int_{\mathbb{T}^d}\|\pi_k(f_n)\Psi(\cdot,k)-\pi_k(f)\Psi(\cdot,k)\|_2^2dk\\
            &\leq\frac{1}{n}\int_{\mathbb{T}^d}\|\Psi(\cdot,k)\|_2^2dk=\frac{1}{n}\|\Psi\|^2.
        \end{align*}
    Hence $\bigl(k\mapsto \pi_k(f_n)\Psi(\cdot,k)\bigr)\rightarrow\bigl(k\mapsto\pi_k(f)\Psi(\cdot,k)\bigr)$ in $L^2(\mathbb{R}^d\times\mathbb{T}^d)$. But this establishes that \eqref{eq: direct sum rep stuff} also holds for $f\in\mathcal{A}_d$.
    
    \vspace{.1cm}
    
    For the proof of (iii) fix $y\in\mathbb{R}^d$. Then for $f\in C_{\mbox{\rm\tiny c}}(\mathbb{R}^d,C(\mathbb{T}^d))$, \eqref{eq: explicit evaluation rep bulk} yields 
        \begin{align*}
            U_y\pi_k(f)U_y^*\psi(x)&=\bigl(\pi_k(f)U_y^*\psi\bigr)(x-y)=\int_{\mathbb{R}^d}f(s)([k+x-y])(U_{-y}\psi)(x-y-s)ds\\
            &=\int_{\mathbb{R}^d}f(s)([k+x-y])\psi(x-s)ds=\int_{\mathbb{R}^d}\alpha_y\bigl(f(s)\bigr)([k+x])\psi(x-s)ds\\
            &=\pi_k\bigl(\bar\alpha_y(f)\bigr)\psi(x)
        \end{align*}
    for every $\psi\in L^2(\mathbb{R}^d)$. By continuity and density, this equality then extends to the entire crossed product $\mathcal{A}_d$. 

\vspace{.2cm}

    (iv) follows from a similar computation. 
        One has $\bar\alpha_{-k}(f)(s)=\alpha_{-k}(f(s))=\bigl(x\mapsto f(s)([x+k])\bigr)$ for $f\in C_{\mbox{\rm\tiny c}}(\mathbb{R}^d,C(\mathbb{T}^d))$. Therefore 
    \begin{equation*}
        \pi_0\bigl(\bar\alpha_{-k}(f)\bigr)\psi(x)=\int_{\mathbb{R}^d}\bar\alpha_{-k}(f)(s)([x])\psi(x-s)ds=\int_{\mathbb{R}^d}f(s)([x+k])\psi(x-s)ds=\pi_k(f)\psi(x)
    \end{equation*}
    for all $\psi\in L^2(\mathbb{R}^d)$. By density and continuity, this establishes $\pi_k=\pi_0\circ\bar\alpha_{-k}$. (iii) then yields $\pi_k=U_k^*\pi_0(\cdot)U_k$. 

\vspace{.2cm}

    Lastly the faithfulness of $\pi_k$ now follows from \eqref{eq: direct sum rep stuff} and (iv). Indeed suppose there is $f\in \mathcal{A}_d$ and $k_0\in\mathbb{T}^d$ such that $\pi_{k_0}(f)=0$. Then (iv) implies that $\pi_k(f)=0$ for all $k\in\mathbb{T}^d$ which means $\pi(f)=0$ due to \eqref{eq: direct sum rep stuff}. But $\pi$ is faithful by (i), hence we conclude $f=0$.  
\end{proof}

This way of inferring faithfulness of the evaluation representations $\pi_k$ from the faithfulness of $\pi$ (which is the direct integral of the $\pi_k$ representations) and the fact that the individual evaluation representations are all pairwise equivalent is relatively well-known. For the bulk algebras, it is a special case of \cite[Proposition 5.10]{BdN}. 

\vspace{.2cm}

Recall that the Bloch-Floquet transform $\mathcal{B}:L^2(\mathbb{R}^d)\rightarrow L^2(\mathbb{T}^d\times [0,1]^d)$ is a unitary map densely defined by 
\begin{equation}
    \label{eq: Bloch Floquet}
    (\mathcal{B}\psi)(k,x')=\sum_{n\in\mathbb{Z}^d}e^{-2\pi ik\cdot n}\psi(x'+n)
\end{equation}
and that its inverse is given by 
\begin{equation}
    \label{eq: inverse Bloch Floquet}
    (\mathcal{B}^*\psi)(x)=\int_{\mathbb{T}^d}e^{2\pi ik\cdot (x-[x])}\psi(k,[x])dk.
\end{equation}
Another version of the Bloch-Floquet transform called the Zak transform $\mathcal{Z}$ also commonly appears in this context, see {\it e.g.} \cite{dNL1,dNL3}. It uses the following uniformly continuous unitary group action 
\begin{equation}
    \label{eq: def of G}
    \mathbb{R}^d\ni k\mapsto \mathcal{G}_k\in B\bigl(L^2([0,1]^d)\bigr)\text{ with }\mathcal{G}_k\psi(x)=e^{2\pi i k\cdot x}\psi(x). 
\end{equation}
The Zak transform is then a unitary map 
\begin{equation*}
    \mathcal{Z}:L^2(\mathbb{R}^d)\rightarrow L^2_{\mathcal{G}}\coloneqq \bigl\{\psi\in L^2_{\loc}(\mathbb{R}^d\times [0,1]^d)\,:\, \psi(k+m,\cdot)=\mathcal{G}_m^*\psi(k,\cdot)\text{ for all }m\in\mathbb{Z}^d\bigr\}
\end{equation*}
densely defined by 
\begin{equation}
    \label{eq: Zak}
    (\mathcal{Z}\psi)(k,x')=\sum_{n\in\mathbb{Z}^d}e^{-2\pi ik\cdot (n+x')}\psi(x'+n),
\end{equation}
with inverse 
\begin{equation*}
    (\mathcal{Z}^*\psi)(x)=\int_{[0,1]^d}e^{2\pi ik\cdot x}\psi(k,[x])dk.
\end{equation*}
Furthermore, the $C^*$-algebra of continuous $\mathcal{G}$-equivariant functions $\mathbb{R}^d\rightarrow K(L^2([0,1]^d))$ will be used. It is denoted by
\begin{align}
C_\mathcal{G}& \bigl(\mathbb{R}^d, K(L^2([0,1]^d))\bigr)
\nonumber
\\
&
=\Bigl\{A\in C\bigl(\mathbb{R}^d, K(L^2 ([0,1]^d))\big)\,:\, A(k+n)=\mathcal{G}_{n}^*A(k)\mathcal{G}_n \text{ for all }k\in\mathbb{R}^d\text{ and } n\in\mathbb{Z}^d\Bigr\}.
\label{eq: def G equivariant cont}
        \end{align}
Throughout, $C(\mathbb{T}^d,K(L^2([0,1]^d)))$ will be identified with its image under its natural faithful representation on $L^2(\mathbb{T}^d\times [0,1]^d)$ and $C_\mathcal{G}(\mathbb{R}^d,K(L^2([0,1]^d)))$ with its image under the natural faithful representation on $L^2_{\mathcal{G}}$. 
\begin{proposition}
\label{prop: Bloch-Floquet rep}
\begin{enumerate}
    \item[]
    \item[(i)] The Bloch-Floquet transform makes the isomorphism $\mathcal{A}_d\cong C(\mathbb{T}^d,K(L^2([0,1]^d)))$ from Proposition~\ref{prop: properties of the bulk} explicit: 
    \begin{equation*}
        \mathcal{B}\pi_0(\mathcal{A}_d)\mathcal{B}^*=C\bigl(\mathbb{T}^d,K(L^2([0,1]^d))\bigr),
    \end{equation*}   
    The corresponding faithful representation
    \begin{equation*}
        \pi_\mathcal{B}:\mathcal{A}_d\rightarrow C\bigl(\mathbb{T}^d,K(L^2([0,1]^d))\bigr)\subseteq B\bigl(L^2(\mathbb{T}^d\times [0,1]^d)\bigr),\qquad 
        \pi_\mathcal{B}(f)=\mathcal{B}\pi_0(f)\mathcal{B}^*,
    \end{equation*}
will be called    the Bloch-Floquet representation. 
    \item[(ii)] The $C^*$-algebra from \eqref{eq: def G equivariant cont} satisfies 
    \begin{equation*}
        \mathcal{Z}\pi_0(\mathcal{A}_d)\mathcal{Z}^*=C_\mathcal{G}\bigl(\mathbb{R}^d,K(L^2([0,1]^d))\bigr),
    \end{equation*}
    and the faithful representation
    \begin{equation*}
        \pi_\mathcal{Z}:\mathcal{A}_d\rightarrow C_\mathcal{G}\bigl(\mathbb{R}^d,K(L^2([0,1]^d))\bigr)\subseteq B\bigl(L^2_{\mathcal{G}}\bigr),\qquad \pi_\mathcal{Z}(f)=\mathcal{Z}\pi_0(f)\mathcal{Z}^*
    \end{equation*}
will be called   the Zak-representation of $\mathcal{A}_d$.  
\end{enumerate}  
\end{proposition}
The Bloch-Floquet and Zak representations provide the connection between the crossed product construction of the bulk algebra $\mathcal{A}_d$ and the band structure picture commonly used for periodic continuum models. 
\begin{proof}
(i) Let $f\in C_{\mbox{\rm\tiny c}}(\mathbb{R}^d,C(\mathbb{T}^d))$. For $\psi\in L^2(\mathbb{T}^d\times[0,1]^d)$, \eqref{eq: Bloch Floquet}, \eqref{eq: inverse Bloch Floquet} and \eqref{eq: explicit evaluation rep bulk} then yield 
    \begin{align*}
        \mathcal{B}\pi_0(f)\mathcal{B}^*\psi(k,x')&=\sum_{n\in\mathbb{Z}^d}e^{-2\pi ik\cdot n}(\pi_0(f)\mathcal{B}^*\psi)(x'+n)\\&=\sum_{n\in\mathbb{Z}^d}e^{-2\pi ik\cdot n}\int_{\mathbb{R}^d}f(s)([x'+n])(\mathcal{B}^*\psi)(x'+n-s)ds\\
        &=\int_{\mathbb{R}^d}f(s)(x')\int_{\mathbb{T}^d}\sum_{n\in\mathbb{Z}^d}e^{2\pi in\cdot (q-k)}e^{2\pi iq\cdot (x'-s-[x'-s])}\psi(q,[x'-s])dq\,ds\\
        &=\int_{\mathbb{R}^d}f(x'-s)(x')e^{2\pi ik\cdot (s-[s])}\psi(k,[s])ds,
    \end{align*}
    where the Fourier inversion theorem was used. 
Next decompose $s\in\mathbb{R}^d$ as $s=[s]+(s-[s])=m+s'$ with $s'\in\mathbb{T}^d$ and $m\in\mathbb{Z}^d$ and split the integral over $\mathbb{R}^d$ accordingly to obtain
    \begin{align}
        \mathcal{B}\pi_0(f)\mathcal{B}^*\psi(k,x')&=\int_{\mathbb{T}^d}\sum_{m\in\mathbb{Z}^d}e^{-2\pi ik\cdot m}f(x'-s'+m)(x')\psi(k,s')ds'
        \nonumber
        \\
        &=\int_{\mathbb{T}^d}e^{2\pi i k\cdot (x'-s'-[x'-s'])}\bigl((\mathcal{B}\otimes \idB)f\bigr)(k,[x'-s'],x')\psi(k,s')ds',
        \label{eq: expression for Bloch Floquet of evaluation rep}
    \end{align}
    where 
$$
        \mathcal{B}\otimes {\rm id}:L^2(\mathbb{R}^d\times\mathbb{T}^d)=L^2(\mathbb{R}^d)\otimes L^2(\mathbb{T}^d)\rightarrow L^2(\mathbb{T}^d\times [0,1]^d)\otimes L^2(\mathbb{T}^d)=L^2(\mathbb{T}^d\times [0,1]^d\times \mathbb{T}^d) 
$$    
is unitary.  Now $f\in C_{\mbox{\rm\tiny c}}(\mathbb{R}^d\times\mathbb{T}^d)$ implies $(\mathcal{B}\otimes {\rm id})(f)\in C(\mathbb{T}^d\times [0,1]^d\times \mathbb{T}^d)$ since the sum 
$$
        \bigl((\mathcal{B}\otimes {\rm id})f\bigr)(k,x',y')=\sum_{m\in\mathbb{Z}^d}e^{-2\pi ik\cdot m}f(m+x',y')
$$
    only has finitely many non-vanishing terms due to the compact support of $f$.    Hence $\mathcal{B}\otimes {\rm id}$ restricts to a map $C_{\mbox{\rm\tiny c}}(\mathbb{R}^d\times \mathbb{T}^d)\rightarrow C\bigl(\mathbb{T}^d, L^2([0,1]^d\times \mathbb{T}^d)\bigr)$. This map has a dense range.  Indeed, its range contains all functions of the form 
$$
        (k,x',y')\mapsto e^{-2\pi i k\cdot n}f(x'+n,y')
$$    
where $n\in \mathbb{Z}^d$ and $f\in C(\mathbb{R}^d\times \mathbb{T}^d)$ is supported on $(n+[0,1]^d)\times \mathbb{T}^d$.     But then Stone-Weierstrass and a density argument in $L^2([0,1]^d\times \mathbb{T}^d) $ guarantee that the closure of the range also includes $(k,x',y')\mapsto g(k)f(x',y')$ for $g\in C(\mathbb{T}^d)$ and $f\in L^2([0,1]^d\times\mathbb{T}^d)$. 
    This implies the claim.  Now for $A\in C\bigl(\mathbb{T}^d, L^2([0,1]^d\times \mathbb{T}^d)\bigr)$, consider the continuous family of Hilbert-Schmidt operators $I_A\in C\bigl(\mathbb{T}^d,K(L^2([0,1]^d))\bigr)$ defined by
$$
        I_A(k)\psi(x')=\int_{\mathbb{T}^d}e^{2\pi ik\cdot(x'-y'-[x'-y'])}A(k,[x'-y'],x')\psi(y')dy'.
$$
    Then \eqref{eq: expression for Bloch Floquet of evaluation rep} shows that $\mathcal{B}\pi_0(f)\mathcal{B}^*=I_{(\mathcal{B}\otimes \id)f}\in \pi_\mathcal{B}(\mathcal{A}_d)$ for every $f\in C_{\mbox{\rm\tiny c}}(\mathbb{R}^d,C(\mathbb{T}^d))$.     Moreover, $\mathcal{B}\pi_0(C_{\mbox{\rm\tiny c}}(\mathbb{R}^d,C(\mathbb{T}^d)))\mathcal{B}^*$ is dense in $C(\mathbb{T}^d,K(L^2([0,1]^d)))$ since it was just argued that it is dense in the set of continuous families of Hilbert-Schmidt operators on $L^2([0,1]^d)$ and since the set of Hilbert-Schmidt operators on $L^2([0,1]^d)$ is dense in $K(L^2([0,1]^d))$ in operator norm. The faithfulness of $\pi_\mathcal{B}$ is inherited from the faithfulness of $\pi_0$ since $\mathcal{B}$ is unitary. 

\vspace{.2cm}

    For (ii), note that $\mathcal{Z}\pi_0(\mathcal{A}_d)\mathcal{Z}^*=\mathcal{Z}\mathcal{B}^*\bigl(\mathcal{B}\pi_0(\mathcal{A}_d)\mathcal{B}^*\bigr)\mathcal{B}\mathcal{Z}^*$ and thus the claim reduces to 
    \begin{equation}
        \label{eq: claim Zak rep}
        \mathcal{Z}\mathcal{B}^*C\bigl(\mathbb{T}^d, K(L^2([0,1]^d))\bigr)\mathcal{B}\mathcal{Z}^*=C_\mathcal{G}\bigl(\mathbb{R}^d, K(L^2([0,1]^d))\bigr). 
    \end{equation}
Firstly, one can read off from \eqref{eq: Zak} and \eqref{eq: Bloch Floquet} that 
$$
\mathcal{Z}\psi(k,x')=\sum_{n\in\mathbb{Z}^d}e^{-2\pi ik\cdot (x'+n)}\psi(x'+n)=e^{-2\pi ik\cdot x'}(\mathcal{B}\psi)([k],x')=\bigl(\mathcal{G}_k^*(\mathcal{B}\psi([k],\cdot)\bigl)(x') 
$$    
and thus $\mathcal{Z}\mathcal{B}^*\psi(k,x')=(\mathcal{G}_k^*\psi([k],\cdot))(x')$.  Hence if $([k]\mapsto A([k]))\in C(\mathbb{T}^d,K(L^2([0,1]^d)))$, then $\mathcal{Z}\mathcal{B}^*(k\mapsto A(k))\mathcal{B}\mathcal{Z}^*=(k\mapsto \tilde A(k))$ with
$$        
\tilde A(k)=\mathcal{G}_k^*A([k])\mathcal{G}_k \qquad \text{ for every }k\in\mathbb{R}^d.
$$
 Here, $\tilde A(k)\in K(L^2([0,1]^d))$ for every $k\in\mathbb{R}^d$ and the map $\mathbb{R}^d\ni k\mapsto \tilde A(k)$ is continuous in operator norm because both $k\mapsto A([k])$ and $k\mapsto \mathcal{G}_k$ are.    Moreover, for $n\in\mathbb{Z}^d$, 
$$
\tilde A(k+n)=\mathcal{G}_{k+n}^*A([k+n])\mathcal{G}_{k+n}=\mathcal{G}_n^*\mathcal{G}_k^*A([k])\mathcal{G}_k\mathcal{G}_n=\mathcal{G}_n^*\tilde A(k)\mathcal{G}_n \text{ for all }k\in\mathbb{R}^d. 
$$
In total, this shows that 
$$
\mathcal{Z}\mathcal{B}^*C\bigl(\mathbb{T}^d, K(L^2([0,1]^d))\bigr)\mathcal{B}\mathcal{Z}^*\subseteq C_\mathcal{G}\bigl(\mathbb{R}^d, K(L^2([0,1]^d))\bigr). 
$$    
A similar computation shows the converse inclusion and thus establishes \eqref{eq: claim Zak rep}. 
\end{proof}

\begin{remark}[Translationally invariant bulk algebra]
    \label{rem: translationally invariant algebra}
{\rm    The $C^*$-algebra $\mathcal{A}_d^t\coloneqq C^*(\mathbb{R}^d)=\mathbb{C}\rtimes_{\id}\mathbb{R}^d$
is commonly used in the literature ({\it e.g.} \cite{KS,KSt}) to describe operators which are translationally invariant on $\mathbb{R}^d$ instead of just periodic. The algebra $\mathcal{A}_d^t$ has a faithful representation $\pi_0^t$ on $L^2(\mathbb{R}^d)$ ({\it e.g.} as a special case of results in \cite{BdN}) given by
$$        
\pi^t_0(g)\psi(x)=\int_{\mathbb{R}^d}g(s)\psi(x-s)ds
\,,
\qquad
\psi\in L^2(\mathbb{R}^d)\,,\;\;\; g\in C_{\mbox{\rm\tiny c}}(\mathbb{R}^d)
\;.
$$
Using the $L^2$-Fourier transform $\mathcal{F}$, one has  $\mathcal{F}\pi_0^t(\mathcal{A}_d^t)\mathcal{F}^*=C_0(\mathbb{R}^d)$ \cite{KSt}. 
}
\hfill $\diamond$
\end{remark}
\begin{proposition}[Inclusion of the translationally invariant bulk algebra]
    \label{prop: inclusion of translationally invariant}
    \begin{enumerate}
        \item[]
        \item[(i)] The inclusion $\iota_t':\mathbb{C}\rightarrow C(\mathbb{T}^d)$ given by $ z\mapsto (\mathbb{T}^d\ni k\mapsto z)$ is $(\idB, \alpha)$-equivariant and  the induced *-homomorphism $\iota_t:\mathcal{A}_d^t\rightarrow \mathcal{A}_d$ is injective.  Hence $\mathcal{A}_d^t$ is a (commutative) $C^*$-subalgebra of $\mathcal{A}_d$. 
        \item[(ii)] The subset $\bigl(\iota_t(\mathcal{A}_d^t)\bigr)\mathcal{A}_d$ is dense in $\mathcal{A}_d$, {\it i.e.} $\mathcal{A}_d^t$ is non-degenerate in $\mathcal{A}_d$.     In particular, there is an injective *-homomorphism $\mathcal{M}(\mathcal{A}_d^t)\rightarrow\mathcal{M}(\mathcal{A}_d)$ between the multiplier algebras that extends $\iota_t$. As such, $\mathcal{M}(\mathcal{A}_d^t)$ is a (commutative) $C^*$-subalgebra of $\mathcal{M}(\mathcal{A}_d)$. 
    \end{enumerate}
    
\end{proposition}

\begin{proof}
(i) The equivariance is clear.  By definition of the induced *-homomorphism $\iota_t$ and Proposition~\ref{prop: bulk evaluation reps}, 
    \begin{equation*}
        \pi_0(\iota_t(g))\psi(x)=\int_{\mathbb{R}^d}\iota_t'(g(s))([x])\psi(x-s)ds=\int_{\mathbb{R}^d}g(s)\psi(x-s)ds=\pi_0^t(g)\psi(x),
    \end{equation*}
    for all $\psi\in L^2(\mathbb{R}^d)$ and $g\in C_{\mbox{\rm\tiny c}}(\mathbb{R}^d)$, where $\pi_0^t$ is the faithful representation of $\mathcal{A}_d^t$ from Remark~\ref{rem: translationally invariant algebra}. But this means that $\|\pi_0(\iota_t(g))\|=\|\pi_0^t(g)\|$ and thus $\|\iota_t(g)\|=\|g\|$ for all $g\in \mathcal{A}_d^t$ since both $\pi_0$ and $\pi_0^t$ are isometric.

\vspace{.1cm}
    
    For (ii), pick a sequence of mollifiers $\eta_n\in C_{\mbox{\rm\tiny c}}(\mathbb{R}^d)$; namely $\eta_n\geq0$, $\mathrm{supp}(\eta_n)\subseteq B_{\frac{1}{n}}(0)$ and $\int_{\mathbb{R}^d}\eta_n(x)dx=1$ for all $n\in\mathbb{N}$.  Then $\eta_n\in \mathcal{A}_d^t$ and one can check that $(\eta_n)_{n\in\mathbb{N}}$ is an approximate identity for $L^1(\mathbb{R}^d, \mathbb{C})$ (with convolution as multiplication). This is done explicitly in \cite[Lemma 1.72]{Wil}.     For $n\in\mathbb{N}$, let us now define $f_n\in C_{\mbox{\rm\tiny c}}(\mathbb{R}^d, C(\mathbb{T}^d))$ with $f_n(s)=\bigl(x\mapsto \eta _n(s)\bigr)$. As in the proof of \cite[Proposition 7.6.4]{Ped}, one can check that $(f_n)_{n\in\mathbb{N}}$ is an approximate unit for the crossed product $\mathcal{A}_d=C(\mathbb{T}^d)\rtimes\mathbb{R}^d$.     But by definition $f_n=\iota_t(\eta_n)$ for every $n\in\mathbb{N}$ and this, in particular, guarantees that for $f\in \mathcal{A}_d$, 
    \begin{equation*}
        \iota_t(\eta_n)f=f_nf\rightarrow f \qquad \mbox{for }\;n\rightarrow\infty.
    \end{equation*}
    In particular, $\bigl(\iota_t(\mathcal{A}_d^t)\bigr)\mathcal{A}_d$ is dense in $\mathcal{A}_d$.  The existence of an injective *-homomorphic extension to the multiplier algebras is then a standard consequence of this property. 
\end{proof}

Next, the interface algebra $\hat{\mathcal{A}}_d$ is introduced. Similarly to the bulk algebra, it is constructed as a crossed product with $\mathbb{R}^d$, but now the algebra of periodic functions $C(\mathbb{T}^d)$ is replaced by the algebra of continuous functions that are periodic in $d-1$ directions and only asymptotically periodic in the remaining direction. Let us introduce
\begin{align}
    C_{\ap}(\mathbb{R})
    \nonumber 
    =  
    \Bigl\{h\in C_b(\mathbb{R})\,:\, \exists \;h_{\pm\infty}\in C(\mathbb{T}^1)\;& \mathrm{with}\;\lim_{a\rightarrow\infty}  \sup_{x\in[a,\infty)}\big|h(x)-h_{\infty}([x])\big|=0\;
    \\ & \mathrm{and}\;
    \lim_{a\rightarrow-\infty}\sup_{x\in(-\infty,a]}\big|h(x)-h_{-\infty}([x])\big|=0\Bigr\},
    \label{eq: definition of C_ap}
\end{align}
which will be referred to as the algebra of asymptotically periodic continuous functions. This algebra and also what we will call the interface algebra for $d=1$ below was considered in \cite{Rod}. 
\begin{proposition}
    \label{prop: properties of C_ap}
    \begin{enumerate}
        \item[]
        \item[(i)] $C_{\ap}(\mathbb{R})\subseteq C_b(\mathbb{R})$ is a separable $C^*$-subalgebra. 
        \item[(ii)] $C_0(\mathbb{R})\subseteq C_{\ap}(\mathbb{R})$ is a closed ideal. 
        \item[(iii)] The maps $q_{\pm}':C_{\ap}(\mathbb{R})\rightarrow C(\mathbb{T}^1)$ defined by  $q_{\pm}'(h)= h_{\pm\infty}$ are surjective *-homomorphisms. 
    \end{enumerate}
\end{proposition}
\begin{proof}
(i)    Let $g,h\in C_{\ap}(\mathbb{R})$ and $z\in\mathbb{C}$. Then clearly $zg+h\in C_{\ap}(\mathbb{R})$ and the complex conjugate $\bar g\in C_{\ap}(\mathbb{R})$, satisfying 
    \begin{equation}
        \label{eq: ap hom 1}
        (zg+h)_{\pm\infty}=zg_{\pm\infty}+h_{\pm\infty}\quad\mathrm{and}\quad(\bar g)_{\pm\infty}=\bar g_{\pm\infty}.
    \end{equation}  
Moreover, 
    \begin{align}
        \sup_{x\in[a,\infty)} & \big|g(x)h(x)-g_{\infty}([x])h_\infty([x])\big| 
      \nonumber
        \\
        &\leq\sup_{x\in[a,\infty)}\big|g(x)h(x)-g_{\infty}([x])h(x)\big|+\sup_{x\in[a,\infty)}\big|g_{\infty}([x])h(x)-g_{\infty}([x])h_\infty([x])\big| 
        \nonumber
        \\
        &\leq\|h\|_\infty\sup_{x\in[a,\infty)}\big|g(x)-g_\infty([x])\big|+\|g_\infty\|\sup_{x\in[a,\infty)}\big|h(x)-h_\infty([x])\big|
    \label{eq: ap hom 2}
    \end{align}
    for every $a\in\mathbb{R}$. Combining this with an analogous argument for $(gh)_{-\infty}$ shows that $gh\in C_{\ap}(\mathbb{R})$ with $(gh)_{\pm\infty}=g_{\pm\infty}h_{\pm\infty}$.
    Hence $C_{\ap}(\mathbb{R})$ is a *-subalgebra of $C_b(\mathbb{R})$.    Next let us verify that $C_{\ap}(\mathbb{R})$ is closed. Suppose that $h_n\in C_{\ap}(\mathbb{R})$ for $n\in\mathbb{N}$ and $h\in C_b(\mathbb{R})$ with $\|h_n-h\|_\infty \rightarrow0$ for $n\rightarrow\infty$. 
    For $n,m\in\mathbb{N}$ and $a\in\mathbb{R}$, one then has
    \begin{align*}
            \|(h_n)_\infty& -(h_m)_\infty\|_\infty=\sup_{x\in[a,\infty)}\big|(h_n)_\infty([x])-(h_m)_\infty([x])\big|\\
            &\leq\sup_{x\in[a,\infty)}\big|(h_n)_\infty([x])-h_n(x)\big|+\sup_{x\in[a,\infty)}\big|h_n(x)-h_m(x)\big|+\sup_{x\in[a,\infty)}\big|h_m(x)-(h_m)_\infty([x])\big|.
        \end{align*}
    This and an analogous estimate for $h_{-\infty}$ establish that $(h_m)_{\pm\infty}$ is a Cauchy sequence in $(C(\mathbb{T}^1),\|\cdot\|_\infty)$ and hence converges to some $h_{\pm\infty}\in C(\mathbb{T}^1)$. Then 
        \begin{align*}
            \sup_{x\in[a,\infty)} & \big|h(x)-h_\infty([x])\big|\\
            &\leq\sup_{x\in[a,\infty)}\big|h(x)-h_n(x)\big|+\sup_{x\in[a,\infty)}\big|(h_n)_\infty([x])-h_n(x)\big|+\sup_{x\in[a,\infty)}\big|(h_n)_\infty([x])-h_\infty([x])\big|
        \end{align*}
    for every $a\in\mathbb{R}$ and $n\in\mathbb{N}$. Therefore $\lim_{a\rightarrow\infty}\sup_{x\in[a,\infty)}\big|h(x)-h_\infty([x])\big|=0$ and one can argue similarly for $h_{-\infty}$ to conclude $h\in C_{\ap}(\mathbb{R})$. 

\vspace{.1cm}

    It is clear that given $h\in C_{\ap}(\mathbb{R})$, the functions $h_{\pm\infty}\in C(\mathbb{T}^1)$ from \eqref{eq: definition of C_ap} are unique. Hence $q_{\pm}'$ are well-defined. \eqref{eq: ap hom 1} and \eqref{eq: ap hom 2} already guarantee that $q_{\pm}'$ are *-homomorphisms.  
    For $f\in C(\mathbb{T}^1) $ pick $g\in C_b(\mathbb{R})$ with $g(x)=0$ for $x\leq 0$ and $g(x)=1$ for $x\geq 1$. Then $h=(\mathbb{R}\ni x\mapsto g(x)f([x]))$ is in $C_{\ap}(\mathbb{R})$ and $h_\infty=f$. Hence $q_{+}'$ is surjective. The argument works analogously for $q_{-}'$. This finishes the proof of (iii).

\vspace{.1cm}

    (ii) is also a consequence of \eqref{eq: ap hom 2}.    Lastly one can explicitly check that $C_{\ap}(\mathbb{R})$ is separable because both $C(\mathbb{T}^1)$ and $C_0(\mathbb{R})$ are.
\end{proof}
\begin{lemma}
    \label{lemma: short exact sequence of function algebras}
    Set $q'= q_{+}'\oplus q_{-}':C_{\ap}(\mathbb{R})\rightarrow C(\mathbb{T}^1)\oplus C(\mathbb{T}^1)$ and let $\idB:C(\mathbb{T}^{d-1})\rightarrow C(\mathbb{T}^{d-1})$ be the identity map and $\iota':C_0(\mathbb{R})\rightarrow C_{\ap}(\mathbb{R})$ the inclusion. Then the following sequence of $C^*$-algebras is short exact:
    \begin{equation*}
        0\rightarrow C_0(\mathbb{R})\otimes C(\mathbb{T}^{d-1}) \xrightarrow[]{\iota'\otimes \id}C_{\ap}(\mathbb{R})\otimes C(\mathbb{T}^{d-1})\xrightarrow[]{q'\otimes \id}C(\mathbb{T}^d )\oplus C(\mathbb{T}^d)\rightarrow 0.
    \end{equation*}
\end{lemma}
This also implies $C_{\ap}(\mathbb{R})/C_0(\mathbb{R})\cong C(\mathbb{T}^1)\oplus C(\mathbb{T}^1)$. 
\begin{proof}
It is sufficient to show that 
    \begin{equation*}
        0\rightarrow C_0(\mathbb{R}) \xrightarrow[]{\iota'}C_{\ap}(\mathbb{R})\xrightarrow[]{q'}C(\mathbb{T}^1 )\oplus C(\mathbb{T}^1)\rightarrow 0
    \end{equation*}
    is short exact. Indeed,  since $\bigl(C(\mathbb{T}^1)\oplus C(\mathbb{T}^1)\bigr)\otimes C(\mathbb{T}^{d-1})\cong C(\mathbb{T}^d)\oplus C(\mathbb{T}^d)$, the claim then follows because nuclear $C^*$-algebras (such as the commutative algebra $C(\mathbb{T}^{d-1})$) are exact. The inclusion $\iota':C_0(\mathbb{R})\rightarrow C_{\ap}(\mathbb{R})$ is clearly an injective homomorphism. Clearly $q'=q_{+}'\oplus q_{-}'$ is a *-homomorphism because $q_{\pm}'$ are homomorphisms. Next for given $f_{1,2}\in C(\mathbb{T}^1)$ pick $g_{1,2}\in C_b(\mathbb{R})$ with $g_1(x)=0$ for $x\leq0$, $g_1(x)=1$ for $x\geq 1$ and $g_2(x)=1$ for $x\leq -1$, $g_2(x)=0$ for $x\geq0$.   Then $h=(\mathbb{R}\ni x\mapsto g_1(x)f_1([x])+g_2(x)f_2([x]))$ is in $C_{\ap}(\mathbb{R})$ with $h_{\infty}=f_1$ and $h_{-\infty}=f_2$. This establishes that $q'$ is surjective. 
    Lastly for $h\in C_{\ap}(\mathbb{R})$ we have $h\in C_0(\mathbb{R})$ if and only if $h_{\pm\infty}=0$. But this means that $\ker(q')=\mathrm{ran}(\iota')$. 
\end{proof}

Let $\hat{\alpha}$ be the natural action of $\mathbb{R}^d$ on $C_{\ap}(\mathbb{R})\otimes C(\mathbb{T}^{d-1}) $ by translation. Also denote by $\alpha^{\mathcal{E}}$ the restriction of $\hat{\alpha}$ to $C_0(\mathbb{R})\otimes C(\mathbb{T}^{d-1})$. Then the interface and edge algebra are defined as 
\begin{equation*}
    \hat{\mathcal{A}}_d= \bigl(C_{\ap}(\mathbb{R})\otimes C(\mathbb{T}^{d-1})\bigr)\rtimes_{\hat\alpha}\mathbb{R}^d
\;,
\qquad    
\mathcal{E}_d= \bigl(C_{0}(\mathbb{R})\otimes C(\mathbb{T}^{d-1})\bigr)\rtimes_{\alpha^{\mathcal{E}}}\mathbb{R}^d.
\end{equation*}
The interface algebra also has faithful evaluation representations which again provide the position space interpretation of this algebra.
\begin{proposition}[Evaluation representations of the interface algebra]
    \label{prop: interface evaluation reps}
    For $r\in\mathbb{R}$ and $k\in\mathbb{T}^{d-1}$ consider the evaluation *-homomorphism $\evB_{(r,k)}:C_{\ap}(\mathbb{R})\otimes C(\mathbb{T}^{d-1})\rightarrow \mathbb{C}$ defined by $ \evB_{(r,k)}(g)= g(r,k)$. Denote by $\hat{\pi}_{(r,k)}$ the integrated form of the left-regular representation of $(C_{\ap}(\mathbb{R})\otimes C(\mathbb{T}^{d-1}),\evB_{(r,k)})$ and again by $U_y\in U(L^2(\mathbb{R}^d ))$  the translation operator $U_y\psi(x)=\psi(x-y)$ by $y\in\mathbb{R}^d$. Finally consider also the representation $\pi_{\ap}:C_{\ap}(\mathbb{R})\otimes C(\mathbb{T}^{d-1})\rightarrow B(L^2(\mathbb{R}\times \mathbb{T}^{d-1}))$ given by $ \pi_{\ap}(g)\psi(x)=g(x)\psi(x)$ and the integrated form $\hat{\pi}$ of the left-regular representation associated with $(C_{\ap}(\mathbb{R})\otimes C(\mathbb{T}^{d-1}),\pi_{\ap})$. 
    \begin{enumerate}
        \item[(i)] $\hat{\pi}$ is a faithful non-degenerate representation of $\hat{\mathcal{A}}_d$ with 
        \begin{equation}
            \label{eq: explicit interface eval 1}
            \hat{\pi}(f)\Psi(x,y)=\int_{\mathbb{R}^d}f(s)(y+x)\Psi(x-s,y)ds,\;\qquad\;\Psi\in L^2(\mathbb{R}^d\times(\mathbb{R}\times\mathbb{T}^{d-1})),
        \end{equation}
        for all $f\in C_{\mbox{\rm\tiny c}}\bigl(\mathbb{R}^d,C_{\ap}(\mathbb{R})\otimes C(\mathbb{T}^{d-1})\bigr)$.
        \item[(ii)] For every $(r,k)\in\mathbb{R}\times \mathbb{T}^{d-1}$, $\hat{\pi}_{(r,k)}$ is a faithful non-degenerate representation of $\hat{\mathcal{A}}_d$ with 
        \begin{equation}
            \label{eq: explict interface eval 2}
            \hat{\pi}_{(r,k)}(f)\psi(x)=\int_{\mathbb{R}^d}f(s)((r,k)+x)\psi(x-s)ds,\;\qquad\;\psi\in L^2(\mathbb{R}^d),
        \end{equation}
        for all $f\in C_{\mbox{\rm\tiny c}}\bigl(\mathbb{R}^d,C_{\ap}(\mathbb{R})\otimes C(\mathbb{T}^{d-1})\bigr)$.
        \item[(iii)] For every $y\in\mathbb{R}^d$, the map $        \bar{\hat{\alpha}}_y:C_{\mbox{\rm\tiny c}}\bigl(\mathbb{R}^d,C_{\ap}(\mathbb{R})\otimes C(\mathbb{T}^{d-1})\bigr)\rightarrow C_{\mbox{\rm\tiny c}}\bigl(\mathbb{R}^d,C_{\ap}(\mathbb{R})\otimes C(\mathbb{T}^{d-1})\bigr)$ defined by
        \begin{equation*}
 \bar{\hat{\alpha}}_y(f)(s)=\hat{\alpha}_y(f(s)) 
        \end{equation*}
        extends to a *-automorphism of $\hat{\mathcal{A}}_d$. 
One  also has $\bar{\hat{\alpha}}_{y_1}\circ\bar{\hat{\alpha}}_{y_2}=\bar{\hat{\alpha}}_{y_1+y_2}$ for all $y_1,y_2\in\mathbb{R}^d$. 
        \item[(iv)] $U_y\hat{\pi}_{(r,k)}(\cdot)U_y^*=\hat{\pi}_{(r,k)}\circ\bar{\hat{\alpha}}_y$ for every $y\in\mathbb{R}^d$ and $(r,k)\in\mathbb{R}\times\mathbb{T}^{d-1}$.
        In particular, if $y\in\mathbb{Z}^d$ with $y_1=0$, then $U_y\hat\pi_{(r,k)}(\cdot)U_y^*=\hat\pi_{(r,k)}$. Hence the elements of the interface algebra are periodic in the $d-1$ directions parallel to the edge. 
        \item[(v)] One has $\hat{\pi}_{(r,k)}=\hat{\pi}_{(0,0)}\circ\bar{\hat{\alpha}}_{-(r,k)}=U_{(r,k)}^*\hat{\pi}_{(0,0)}(\cdot)U_{(r,k)}$ for every $(r,k)\in\mathbb{R}\times\mathbb{T}^{d-1}$. 
    \end{enumerate}
\end{proposition}
\begin{proof}
    The proof of (iii) is analogous to that of part (iv) of Proposition~\ref{prop: properties of the bulk}. The rest is similar to Proposition~\ref{prop: bulk evaluation reps}. More precisely,    $\hat{\pi}$ is a faithful non-degenerate representation because it is the integrated form of the left-regular representation associated with $\pi_{\ap}$, which is faithful and nondegenerate. 
    One can read off from \eqref{eq: explicit interface eval 1} and \eqref{eq: explict interface eval 2} that 
    \begin{equation*}
    \hat\pi(f)\Psi(x,y)=\hat\pi_y(f)\bigl(\Psi(\cdot,y)\bigr)(x)
    \end{equation*}
    for $f\in C_{\mbox{\rm\tiny c}}\bigl(\mathbb{R}^d, C_{\ap}(\mathbb{R})\otimes C(\mathbb{T}^{d-1})\bigr)$ and then again extend this equality to the entire crossed product $\hat{\mathcal{A}}_d$ using a density argument. 
    
\vspace{.1cm}
    
    Now suppose for some given $(r_0,k_0)\in\mathbb{R}\times\mathbb{T}^{d-1}$ and $f\in\hat{\mathcal{A}}_d$ we have $\hat\pi_{(r_0,k_0)}(f)=0$. Then (v) implies that $\hat\pi_{(r,k)}(f)=0$ for all $(r,k)\in\mathbb{R}\times\mathbb{T}^{d-1}$ and thus $\hat\pi(f)=0$. Hence the faithfulness of $\hat\pi$ also guarantees that all the $\hat \pi_{(r,k)}$ are faithful. 
\end{proof}
The "evaluations at infinity" 
\begin{equation*}
    \hat{\pi}_{\pm\infty}:\hat{\mathcal{A}}_d\rightarrow B(L^2(\mathbb{R}^d)), 
    \qquad
    \hat\pi_{\pm\infty}= \pi_0\circ((q_{\pm}'\otimes id)\rtimes \idB)
\end{equation*}
are also natural representations of $\hat{\mathcal{A}}_d$. However, they are not faithful (since $\mathcal{A}_d$ and $\hat{\mathcal{A}}_d$ are not isomorphic).
\begin{proposition}[Inclusion of $\mathcal{A}_d$ in $\hat{\mathcal{A}}_d$]
\label{prop: inclusion of bulk in interface}
\begin{enumerate}
    \item[]
    \item[(i)] The injective *-homomorphism 
    \begin{equation}
        \label{eq: lambda'}
        \lambda':C(\mathbb{T}^d)\rightarrow C_{\ap}(\mathbb{R})\otimes C(\mathbb{T}^{d-1}), 
        \qquad 
        \lambda'(g)(x)=g([x]),
    \end{equation}
    is $(\alpha,\hat \alpha)$-equivariant and the induced *-homomorphism $\lambda=\lambda'\rtimes \idB :\mathcal{A}_d\rightarrow\hat{\mathcal{A}}_d$ is injective. Furthermore $\hat\pi_{(0,0)}\circ\lambda=\pi_0$. 
    \item[(ii)] $\lambda(\mathcal{A}_d)\hat{\mathcal{A}}_d$ is a dense subset of $\hat{\mathcal{A}}_d$. 
    In particular, there is an injective *-homomorphism $\mathcal{M}(\mathcal{A}_d)\rightarrow\mathcal{M}(\hat{\mathcal{A}}_d)$ that extends $\lambda$ and as such $\mathcal{M}(\mathcal{A}_d)$ is a $C^*$-subalgebra of $\mathcal{M}(\hat{\mathcal{A}}_d)$. 
\end{enumerate}

\end{proposition}
\begin{proof}
    Equivariance is clear and then it is sufficient to verify $\hat\pi_{(0,0)}\circ(\lambda'\rtimes \idB )=\pi_0$ for $f\in C_{\mbox{\rm\tiny c}}(\mathbb{R}^d, C(\mathbb{T}^d))$ since both $\pi_0$ and $\hat\pi_{(0,0)}$ are isometric. But by \eqref{eq: explicit evaluation rep bulk} and \eqref{eq: explict interface eval 2}, one has 
    \begin{equation*}
        \hat\pi_{(0,0)}(\lambda'\rtimes \idB (f))\psi(x)=\int_{\mathbb{R}^d}(\lambda'\rtimes \idB )(f)(s)(x)\psi(x-s)ds=\int_{\mathbb{R}^d}f(s)([x])\psi(x-s)ds=\pi_0(f)\psi(x)
    \end{equation*}
    for all $\psi\in L^2(\mathbb{R}^d)$. This establishes (i). 

\vspace{.1cm}

    For (ii), pick a sequence of mollifiers $\eta_n\in C_{\mbox{\rm\tiny c}}(\mathbb{R}^d)$; namely $\eta_n\geq0$, $\mathrm{supp}(\eta_n)\subseteq B_{\frac{1}{n}}(0)$ and $\int_{\mathbb{R}^d}\eta_n(x)dx=1$ for all $n\in\mathbb{N}$. 
    Then $\eta_n\in \mathcal{A}_d^t$ and one can check that $(\eta_n)_{n\in\mathbb{N}}$ is an approximate identity for $L^1(\mathbb{R}^d, \mathbb{C})$ (with convolution as multiplication). This is done explicitly in \cite[Lemma 1.72]{Wil}.     For $n\in\mathbb{N}$, let us now define $g_n\in C_{\mbox{\rm\tiny c}}(\mathbb{R}^d, C(\mathbb{T}^d))\subseteq \mathcal{A}_d$ with $g_n(s)=\bigl(x\mapsto \eta _n(s)\bigr)$ and $f_n\in C_{\mbox{\rm\tiny c}}(\mathbb{R}^d, C_{\ap}(\mathbb{R})\otimes C(\mathbb{T}^{d-1}))$ with $f_n(s)=\bigl(x\mapsto \eta _n(s)\bigr)$.    As in the proof of \cite[Proposition 7.6.4]{Ped}, one can check that $(f_n)_{n\in\mathbb{N}}$ is an approximate unit for the crossed product $\hat{\mathcal{A}}_d$.    
    But by definition $f_n=\lambda (g_n)$ for every $n\in\mathbb{N}$ and this, in particular, guarantees that for $f\in \hat{\mathcal{A}}_d$, 
    \begin{equation*}
        \lambda(g_n)f=f_nf\rightarrow f, \;\;\qquad n\rightarrow\infty.
    \end{equation*}
    This shows that $\lambda(\mathcal{A}_d)\hat{\mathcal{A}}_d$ is dense in $\hat{\mathcal{A}}_d$.     The existence of an injective *-homomorphic extension to the multiplier algebras is then a consequence of this property. 
\end{proof}
\begin{remark}
    \label{rem: edge algebra as compacts times bulk d-1}
{\rm
One has $\mathcal{E}_d\cong K(L^2(\mathbb{R}))\otimes \mathcal{A}_{d-1}$ which justifies the use of $\mathcal{E}_d$ to model the operators localized close to the edge. 
    Specifically, the evaluation representation $\hat{\pi}_{(0,0)}|_{\mathcal{E}_d}$ provides an isomorphism 
    \begin{equation*}
        \mathcal{E}_d\cong K\bigl(L^2(\mathbb{R})\bigr)\otimes \pi_0(\mathcal{A}_{d-1}). 
    \end{equation*}
    For $d=1$, this is \cite[Theorem 4.24]{Wil} with $\mathcal{E}_1=C_0(\mathbb{R})\rtimes_{\alpha^\mathcal{E}}\mathbb{R}$. For $d>1$, it follows from \cite[Proposition 3.11]{Wil} with $\mathbb{R}^d=\mathbb{R}^{d-1}\times \mathbb{R}$ 
    \begin{align*}
        \mathcal{E}_d&=(C_0(\mathbb{R})\otimes C(\mathbb{T}^{d-1}))\rtimes_{\alpha^\mathcal{E}}\mathbb{R}^d\cong \Bigl(\bigl(C_0(\mathbb{R})\otimes C(\mathbb{T}^{d-1})\bigr)\rtimes_{\alpha^{\mathcal{E}}|_{\mathbb{R}\times\{0\}}}\mathbb{R}\Bigr)\rtimes_{\alpha^\mathcal{E}|_{\{0\}\times \mathbb{R}^{d-1}}}\mathbb{R}^{d-1}\\
        &=\Bigl(\bigl(C_0(\mathbb{R})\otimes C(\mathbb{T}^{d-1})\bigr)\rtimes_{\alpha^{\mathcal{E}}\otimes \id}\mathbb{R}\Bigr)\rtimes_{\alpha^\mathcal{E}|_{\{0\}\times \mathbb{R}^{d-1}}}\mathbb{R}^{d-1} \\
        &\cong\Bigl(\bigl(C_0(\mathbb{R})\rtimes_{\alpha^{\mathcal{E}}}\mathbb{R}\bigr)\otimes C(\mathbb{T}^{d-1})\Bigr)\rtimes_{\id\otimes \alpha}\mathbb{R}^{d-1}\cong\bigl(C_0(\mathbb{R})\rtimes_{\alpha^{\mathcal{E}}}\mathbb{R}\bigr)\otimes \bigl(C(\mathbb{T}^{d-1})\rtimes_\alpha\mathbb{R}^{d-1}\bigr)\\ 
        & \cong K\bigl(L^2(\mathbb{R})\bigr)\otimes \mathcal{A}_{d-1},
    \end{align*}
combined with the explicit form of the evaluation representations $\hat\pi_{(0,0)}$ and $\pi_0$.  This also establishes that for $d\geq 2$, $K_0(\mathcal{E}_d)\cong K_0(\mathcal{A}_{d-1})\cong \mathbb{Z}^{2^{d-2}}$ and $K_1(\mathcal{E}_d)\cong K_1(\mathcal{A}_{d-1})\cong \mathbb{Z}^{2^{d-2}}$. 
    Moreover, for $d\geq 2$, $\mathcal{A}_{d-1}$ is stable and thus actually $\mathcal{E}_d\cong \mathcal{A}_{d-1}$ as $C^*$-algebras. 
}
\hfill $\diamond$
\end{remark}

\begin{proposition}[Short exact sequence for bulk-interface correspondence]
    \label{prop: short exact sequence bulk boundary}
    \begin{enumerate}
        \item[]
        \item[(i)] The map $\iota'\otimes \idB:C_0(\mathbb{R})\otimes C(\mathbb{T}^{d-1})\rightarrow C_{\ap}(\mathbb{R})\otimes C(\mathbb{T}^{d-1})$ is $(\alpha^{\mathcal{E}}, \hat{\alpha})$-equivariant and the map $q'\otimes \idB:C_{\ap}(\mathbb{R})\otimes C(\mathbb{T}^{d-1})\rightarrow C(\mathbb{T}^d)\oplus C(\mathbb{T}^d)$ is $(\hat\alpha,\alpha\oplus \alpha)$-equivariant.        Hence they induce *-homomorphisms of the corresponding crossed products which we denote by $\iota$ and $q$. 
        \item[(ii)]The sequence 
        \begin{equation}
        \label{eq: short exact bulk interface periodic}
            0\rightarrow \mathcal{E}_d\xrightarrow[]{\iota}\hat{\mathcal{A}}_d\xrightarrow[]{q}\mathcal{A}_d\oplus\mathcal{A}_d\rightarrow0
        \end{equation}
        or, more explicitly, 
        \begin{equation*}
\!\!\!\!\!\!\!\!            0\rightarrow \bigl(C_{0}(\mathbb{R})\otimes C(\mathbb{T}^{d-1})\bigr)\rtimes_{\alpha^{\mathcal{E}}}\mathbb{R}^d\xrightarrow[]{\iota}\bigl(C_{\ap}(\mathbb{R})\otimes C(\mathbb{T}^{d-1})\bigr)\rtimes_{\hat\alpha}\mathbb{R}^d\xrightarrow[]{q}C(\mathbb{T}^d)\rtimes_\alpha\mathbb{R}^d \oplus C(\mathbb{T}^d)\rtimes_\alpha\mathbb{R}^d\rightarrow0
        \end{equation*}
        is short exact. 
        \item[(iii)] Since $q$ is surjective, there is a unique extension to a surjective *-homomorphism $q:\mathcal{M}(\hat{\mathcal{A}}_d)\rightarrow \mathcal{M}(\mathcal{A}_d)\oplus\mathcal{M}(\mathcal{A}_d)$, see Appendix~\ref{app-Affiliated}.   Recall the inclusion $\lambda: \mathcal{M}(\mathcal{A}_d)\rightarrow \mathcal{M}(\hat{\mathcal{A}}_d)$ from Proposition~\ref{prop: inclusion of bulk in interface}. 
        If $f\in \mathcal{M}(\mathcal{A}_d)$, then $q\bigl(\lambda(f)\bigr)=(f,f)$. 
        \item[(iv)] For $m>0$ choose $\chi_\pm\in C(\mathbb{R}^d,[0,1])$ which are constant in  $x_2,...,x_d$ and satisfy $\chi_+(x)=0$ for $x_1\leq 0$ and $\chi_+(x)=1$ for $x_1\geq m$ as well as $\chi_-(x)=0$ for $x_1\geq 0$ and $\chi_-(x)=1$ for $x_1\leq -m$.         Then the map 
        \begin{equation*}
            \Lambda: \mathcal{A}_d\oplus\mathcal{A}_d\oplus\mathcal{E}_d\rightarrow \hat{\pi}_{(0,0)}(\hat{\mathcal{A}}_d), \qquad (f_1 ,f_2 ,e)\mapsto \chi_+\pi_0(f_1)\chi_++\chi_-\pi_0(f_2)\chi_-+\hat\pi_{(0,0)}(e)
        \end{equation*}
        is a well-defined continuous linear (but not multiplicative) bijection. Moreover, for any $e\in\mathcal{E}_d$,  
        \begin{equation*}
        \hat\pi_{(0,0)}^{-1}\circ\Lambda_e:\mathcal{A}_d\oplus\mathcal{A}_d\rightarrow \hat{\mathcal{A}}_d,  \qquad  (f_1 \oplus f_2)\mapsto \hat\pi_{(0,0)}^{-1}(\Lambda(f_1 ,f_2 ,e))
        \end{equation*}
        is a lift for $q$, that is, $q\circ \hat\pi_{(0,0)}^{-1}\circ\Lambda_e=
        {\rm id}_{\mathcal{A}_d\oplus\mathcal{A}_d}$.
    \end{enumerate}   
\end{proposition}

This proposition introduces the short exact sequence of $C^*$-algebras that will be  used to establish the $K$-theoretic bulk-interface correspondence for photonic crystals in Theorem~\ref{th: bulk interface correspondence for Maxwell}.  Parts (iii) and (iv) cover more technical aspects of this short exact sequence which are  used in later arguments. Lemma 4.3 in \cite{KSt} contains an analogue of part (iv) for the translationally invariant instead of the $1$-periodic situation with a similar proof.
 
\begin{proof}[Proof of Proposition~\ref{prop: short exact sequence bulk boundary}]
$C_0(\mathbb{R})\otimes C(\mathbb{T}^{d-1})$ is an ideal in $C_{\ap}(\mathbb{R})\otimes C(\mathbb{T}^{d-1})$ which is invariant under the $\mathbb{R}^d$-action by translation. Hence $\iota'\otimes \idB$ is equivariant. 
Next, for $h\in C_{\ap}(\mathbb{R})$, one has $(\hat\alpha_s(h))_{\pm\infty}=\alpha_s(h_{\pm\infty})$ for all $s\in\mathbb{R}$. Indeed 
\begin{equation*}
    \lim_{a\rightarrow\infty}\sup_{x\in[a,\infty)}\big|\hat\alpha_s(h)(x)-\alpha_s(h_{\infty})([x])\big|=\lim_{a\rightarrow\infty}\sup_{x\in[a,\infty)}\big|h(x-s)-h_{\infty}([x-s])\big|=0
\end{equation*}
and similarly for $h_{-\infty}$. This establishes that $q'\otimes \idB$ is equivariant. The existence of the induced homomorphisms $\iota$ and $q$\ is then a consequence of \cite[Corollary 2.48]{Wil}. 

\vspace{.1cm}

(ii) follows from applying \cite[Theorem 3.19]{Wil} to Lemma~\ref{lemma: short exact sequence of function algebras}. 

\vspace{.1cm}

For (iii), note that the map $\lambda'$ from \eqref{eq: lambda'} satisfies $(q'\otimes \idB)\circ\lambda'(h)=(h,h)$ for all $h\in C(\mathbb{T}^d)$ by definition.  
Hence if $f\in C_{\mbox{\rm\tiny c}}(\mathbb{R}^d, C(\mathbb{T}^d))$, then $q\circ\lambda(f)\in C_{\mbox{\rm\tiny c}}(\mathbb{R}^d, C(\mathbb{T}^d))\oplus C_{\mbox{\rm\tiny c}}(\mathbb{R}^d, C(\mathbb{T}^d))$ with $q\circ\lambda(f)(s)=\bigl((q'\otimes\idB )\circ\lambda'(f(s))\bigr)=\bigl(f(s), f(s)\bigr)$.  
Since $C_{\mbox{\rm\tiny c}}(\mathbb{R}^d,C(\mathbb{T}^d))\subseteq \mathcal{A}_d$ is dense, this extends by continuity to yield $q\bigl(\lambda(f)\bigr)=(f,f)$ for all $f\in \mathcal{A}_d$.  
It remains to extend this equality to $f\in \mathcal{M}(\mathcal{A}_d)$.  
By \cite[Proposition 2.3.7]{WO}, the extensions of $q$ and $\lambda$ to the multiplier algebras are continuous in the strict topology and by \cite[Proposition 2.3.5]{WO}, $\mathcal{A}_d$ and $\hat{\mathcal{A}}_d$ are strictly dense in $\mathcal{M}(\mathcal{A}_d)$ and $\mathcal{M}(\hat{\mathcal{A}}_d)$ respectively.  
Hence the equality $q(\lambda(f))=(f,f)$ extends to $f\in \mathcal{M}(\mathcal{A}_d)$. 

\vspace{.1cm}

Lastly for (iv), first consider $f_1,f_2\in C_{\mbox{\rm\tiny c}}(\mathbb{R}^d,C(\mathbb{T}^d))$ and $e\in C_{\mbox{\rm\tiny c}}\bigl(\mathbb{R}^d, C_0(\mathbb{R})\otimes C(\mathbb{T}^{d-1})\bigr)$. 
Setting 
\begin{equation}
    \label{eq: specific f construction}
    f(s)(x)=\chi_+(x)f_1(s)([x])\chi_+(x-s)+\chi_-(x)f_2(s)([x])\chi_-(x-s)+e(s)(x)
\end{equation}
for $s\in\mathbb{R}^d$ then defines $f\in C_{\mbox{\rm\tiny c}}\bigl(\mathbb{R}^d, C_{\ap}(\mathbb{R})\otimes C(\mathbb{T}^{d-1})\bigr)$ and for $\psi\in L^2(\mathbb{R}^d)$, the explicit expressions \eqref{eq: explicit evaluation rep bulk}, \eqref{eq: explict interface eval 2} of $\pi_0$ and $\hat\pi_{(0,0)}$ then yield
\begin{align*}
    \bigl( \chi_+& \pi_0(f_1)\chi_++\chi_-\pi_0(f_2)\chi_-+\hat\pi_{(0,0)}(e)\bigr)\psi(x)
    \\ & =
    \int_{\mathbb{R}^d}\Bigl(\chi_+(x)f_1(s)([x])\chi_+(x-s)+\chi_-(x)f_2(s)([x])\chi_-(x-s)+e(s)([x])\Bigr)\psi(x-s)ds
    \\
    & =\hat\pi_{(0,0)}(f)\psi(x).
\end{align*}
This shows that indeed $\Lambda(f_1,f_2,e)\in \hat{\pi}_{(0,0)}(\hat{\mathcal{A}}_d)$.  
Since the evaluation representations are isometric, a density argument extends this to all $(f_1,f_2,e)\in \mathcal{A}_d\oplus\mathcal{A}_d\oplus\mathcal{E}_d$. 
Linearity and continuity of $\Lambda$ are then clear. Moreover, the $f=\hat\pi_{(0,0)}^{-1}\Lambda(f_1,f_2,e)\in C_{\mbox{\rm\tiny c}}\bigl(\mathbb{R}^d, C_{\ap}(\mathbb{R})\otimes C(\mathbb{T}^{d-1})\bigr)$ from  \eqref{eq: specific f construction} satisfies $q_+(f)=f_1$ and $q_-(f)=f_2$ by construction. 
Therefore, $q(f)=q\circ\hat\pi_{(0,0)}^{-1}\circ\Lambda(f_1,f_2,e)=(f_1,f_2)$ as claimed and this identity can again be extended to $\mathcal{A}_d\oplus\mathcal{A}_d\oplus\mathcal{E}_d$ using a density argument.  
This also shows that $\Lambda$ is injective. 

\vspace{.2cm}

Lastly to establish surjectivity, let $f\in C_{\mbox{\rm\tiny c}}(\mathbb{R}^d,C_{\ap}(\mathbb{R})\otimes C(\mathbb{T}^{d-1}))$. 
Then setting 
\begin{equation*}
    e(s)(x)=f(s)(x)-\chi_+(x)q_+(f)(s)([x])\chi_+(x-s)-\chi_-(x)q_-(f)(s)([x])\chi_-(x-s)
\end{equation*}
for $s\in\mathbb{R}^d$ defines $e\in C_{\mbox{\rm\tiny c}}\bigl(\mathbb{R}^d,C_0(\mathbb{R})\otimes C(\mathbb{T}^{d-1})\bigr)$ (see Proposition~\ref{prop: properties of C_ap}) and using the explicit expressions of the evaluation representations again shows that 
\begin{equation*}
\hat\pi_{(0,0)}(e)=\hat\pi_{(0,0)}(f)-\chi_+\pi_0\bigl(q_+(f)\bigr)\chi_+-\chi_-\pi_0\bigl(q_-(f)\bigr)\chi_-.
\end{equation*}
Hence $\hat\pi_{(0,0)}(f)=\Lambda\bigl(q_+(f),q_-(f),e\bigr)$. A density argument then proves that $\Lambda$ is surjective.
\end{proof}
\begin{remark}
    \label{rem: half version of short exact sequence}
{\rm
    There is another natural short exact sequence associated with \eqref{eq: short exact bulk interface periodic}: 
    \begin{equation}
    \label{eq: short exact halfspace}
    0\rightarrow \mathcal{E}_d\xrightarrow{\iota}\hat{\mathcal{A}}_{h,d}\xrightarrow{q_h}\mathcal{A}_d\rightarrow0,
\end{equation}
where $\hat{\mathcal{A}}_{h,d}=q^{-1}(\mathcal{A}_d\oplus\{0\})$ is a $C^*$-subalgebra of $\hat{\mathcal{A}_d}$, $q_h=q|_{\hat{\mathcal{A}}_{h,d}}$ and we identified $\mathcal{A}_d\oplus \{0\}\cong\mathcal{A}_d$. 
Indeed $\ker(q)= \ker (q_h)$ and thus $\mathcal{E}_d\subseteq\hat{\mathcal{A}}_{h,d}$ is a $C^*$-subalgebra. Also $q_h$ is surjective by definition and $\mathrm{ran}(\iota)=\ker(q)=\ker(q_h)$ because \eqref{eq: short exact bulk interface periodic} is exact.  
One can check that with $C_{\ap,0}(\mathbb{R})=q_-'^{-1}(\{0\})\subseteq C_{\ap}(\mathbb{R})$ and $\hat\alpha^h$ the restriction of $\hat\alpha$ to $C_{\ap,0}(\mathbb{R})\otimes C(\mathbb{T}^{d-1})$, one has $\hat{\mathcal{A}}_{h,d}=(C_{\ap,0}(\mathbb{R})\otimes C(\mathbb{T}^{d-1}))\rtimes_{\hat\alpha^h}\mathbb{R}^d$. The index $h$ in the objects of \eqref{eq: short exact halfspace} indicates that this exact sequence describes a half-space situation.

\vspace{.1cm}

We will denote by $\partial:K_0(\mathcal{A}_d)\oplus K_0(\mathcal{A}_d)\rightarrow K_1(\mathcal{E}_d)$ the exponential map of $K$-theory of the short exact sequence \eqref{eq: short exact bulk interface periodic} and by $\partial_h:K_0(\mathcal{A}_d)\rightarrow K_1(\mathcal{E}_d)$ the exponential map of \eqref{eq: short exact halfspace}. 
Then 
\begin{equation}
    \label{eq: relation between exponential maps}
    \partial (f,0)=\partial_h(f)\qquad\text{for all }\;f\in K_0(\mathcal{A}_d).
\end{equation}
This follows from the naturality of the exponential map (see {\it e.g.} \cite[Proposition 12.2.1]{R}) and the fact that with the natural inclusions as vertical maps, the following diagram commutes.
\[\begin{tikzcd}
	0 & {\mathcal{E}_d} & {\hat{\mathcal{A}}_{h,d}} & {\mathcal{A}_d\oplus\{0\}} & 0 \\
	0 & {\mathcal{E}_d} & {\hat{\mathcal{A}}_d} & {\mathcal{A}_d\oplus\mathcal{A}_d} & 0
	\arrow[from=1-1, to=1-2]
	\arrow["\iota", from=1-2, to=1-3]
	\arrow["{\rm id}", from=1-2, to=2-2]
	\arrow["{q_h}", from=1-3, to=1-4]
	\arrow[from=1-3, to=2-3]
	\arrow[from=1-4, to=1-5]
	\arrow[from=1-4, to=2-4]
	\arrow[from=2-1, to=2-2]
	\arrow["\iota", from=2-2, to=2-3]
	\arrow["q", from=2-3, to=2-4]
	\arrow[from=2-4, to=2-5]
\end{tikzcd}\]
Then \eqref{eq: relation between exponential maps} implies that $\partial(f_1,f_2)=\partial_h(f_1-f_2)$ for all $f_1,f_2\in K_0(\mathcal{A}_d)$ and thus reflects the well-known fact that for bulk-interface correspondences, the difference of the two bulk invariants is the relevant quantity.  
Indeed $\partial(f_1,f_2)=\partial(f_1-f_2,0)+\partial(f_2,f_2)$ and $\partial(f_2,f_2)=0$ because the *-homomorphism $\lambda$ from  part (iii) of Proposition~\ref{prop: short exact sequence bulk boundary} allows to lift the difference of orthogonal projections representing $(f_2,f_2)$ to a difference of orthogonal projections in the interface. See \cite[Proof of Theorem 4.15]{KSt} for an analogue in the translationally invariant situation.  
}
\hfill $\diamond$
\end{remark}

As outlined in the introduction, the photonic crystals considered here are given by specifying their material weights $V$, which are multiplication operators on $L^2(\mathbb{R}^d,\mathbb{C}^6)$ by suitable periodic functions for the bulk respectively asymptotically periodic functions for the interface. 
It will, in particular, be important for the argument below that these $V$ are multipliers of the respective $C^*$-algebras.  To this end, let us define
\begin{align}
\nonumber
    L_{\ap}^\infty(\mathbb{R})
 =\Bigl\{h\in L^\infty(\mathbb{R})\,:\, \exists\; h_\pm \in L^\infty (\mathbb{T}^1) & \text{ with } \lim_{a\rightarrow \infty}\esssup_{x\geq a}\big|h(x)-h_+([x])\big|=0 \\
&    \text{ and } \lim_{a\rightarrow -\infty}\esssup_{x\leq a}\big|h(x)-h_-([x])\big|=0\Bigr\},
    \label{eq: definition L_ap} 
\end{align}
and, for $d\in \mathbb{N}$, let $L_{\ap}^\infty(\mathbb{R}\times \mathbb{T}^{d-1})\subseteq L^\infty(\mathbb{R}\times \mathbb{T}^{d-1})$ be the closure of the algebraic tensor product $L_{\ap}^\infty(\mathbb{R})\otimes_aL^\infty(\mathbb{T}^{d-1})$ w.r.t. the norm $\|\cdot\|_\infty$ on $L^\infty(\mathbb{R}\times \mathbb{T}^{d-1})$.  
As in the proof of Proposition~\ref{prop: properties of C_ap}, one gets a bounded linear map
\begin{equation}
    \label{eq: asymptotic bulk map for L infty potentials}
    L_{\ap}^\infty(\mathbb{R}\times \mathbb{T}^{d-1})\ni f\mapsto (f_+,f_-) \in L^\infty(\mathbb{T}^d)\times L^\infty(\mathbb{T}^d)
\end{equation}
that extends the natural map 
\begin{equation*}
    L_{\ap}^\infty(\mathbb{R})\otimes _aL^\infty(\mathbb{T}^{d-1})\ni h\otimes g\mapsto (h_+\otimes g,h_-\otimes g)
\end{equation*}
with $h_\pm$ as in \eqref{eq: definition L_ap}.  
Throughout, for a $C^*$-algebra $\mathcal{A}$ and $n\in\mathbb{N}$, we will denote by $M_n(\mathcal{A})$ the $C^*$-algebra of $n\times n$ matrices with entries from $\mathcal{A}$ (see {\it e.g.} \cite[Section 1.3]{R}). We will also denote by $\mathcal{M}(\mathcal{A})$ the multiplier algebra of $\mathcal{A}$ (see {\it e.g.} \cite{Ped}).
\begin{lemma}
    \label{lemma: V is multiplier}
    Let $d\in \mathbb{N}$. 
    \begin{enumerate}
        \item[(i)] If $V\in M_n(L^\infty(\mathbb{T}^d))$ for some $n\in\mathbb{N}$, then the corresponding multiplication operator with $V\psi (x)=V([x])\psi(x)$ for $\psi\in L^2(\mathbb{R}^d,\mathbb{C}^n)$ is a multiplier of $M_n(\mathcal{A}_d)$.
        \item[(ii)] If $V\in M_n \bigl(L_{\ap}^\infty(\mathbb{R}\times \mathbb{T}^{d-1})\bigr)$ for some $n\in\mathbb{N}$, then the corresponding multiplication operator is both a multiplier of $M_n(\hat{\mathcal{A}}_d)$ and of $M_n(\mathcal{E}_d)$. 
    \end{enumerate}
\end{lemma}
In particular, $V\in M_n(C(\mathbb{T}^d))$ and $V\in M_n\bigl(C_{\ap}(\mathbb{R})\otimes C(\mathbb{T}^{d-1})\bigr)$ are multipliers of the bulk and the interface algebras respectively and indeed this is one of the main intuitions behind the choice of the $C^*$-algebras. 
But Lemma~\ref{lemma: V is multiplier} establishes that the multiplier algebras also contain suitable considerably less regular multiplication operators. 
For the photonic crystals considered here, this means that one cannot only model interfaces which continuously interpolate between the asymptotic bulk crystals, but for example also deal with jump discontinuities describing sharp transitions. 
\begin{proof}[Proof of Lemma~\ref{lemma: V is multiplier}]
    Since for any $C^*$-algebra $\mathcal{B}$, there is a natural identification $\mathcal{M}\bigl(M_n(\mathcal{B})\bigr)\cong M_n\bigl(\mathcal{M}(\mathcal{B})\bigr)$, it suffices to consider the case $n=1$. 

\vspace{.1cm}

    Firstly for (i), let us use the interplay between the  Bloch-Floquet representation $\pi_\mathcal{B}$ and the evaluation representation $\pi_0$ from Proposition~\ref{prop: bulk evaluation reps}, which are both faithful and non-degenerate. 
    Note that $V\in L^\infty(\mathbb{T}^d)$ implies that 
    \begin{align*}
        \mathcal{B}V\mathcal{B}^*\psi(k,x') & =\sum_{n\in\mathbb{Z}^d}e^{-2\pi ik\cdot n}(V\mathcal{B}^*\psi)(x'+n)\\
        & =\sum_{n\in\mathbb{Z}^d}e^{-2\pi ik\cdot n}V(x')\int_{\mathbb{T}^d}e^{2\pi i q\cdot (x'+n-[x'+n])}\psi(q,x')dq =V(x')\psi(k,x').
    \end{align*}
    Hence $\mathcal{B}V\mathcal{B}^*\in C\bigl(\mathbb{T}^d,B(L^2(\mathbb{T}^d))\bigr)$ where $\mathcal{B}V\mathcal{B}^*(k)$ is independent of $k$ and equal to the bounded multiplication operator $\phi\mapsto (x'\mapsto V(x')\phi(x'))$ on $L^2(\mathbb{T}^d)$.  
    But $K(L^2(\mathbb{T}^d))\subseteq B(L^2(\mathbb{T}^d))$ is a two-sided ideal and as $\mathcal{B}\pi_0(\mathcal{A}_d)\mathcal{B}^*=C\bigl(\mathbb{T}^d,K(L^2(\mathbb{T}^d))\bigr)$ by Proposition~\ref{prop: Bloch-Floquet rep}, this shows that 
    \begin{equation*}
        V\pi_0(\mathcal{A}_d)\subseteq \pi_0(\mathcal{A}_d) \quad\text{ and }\quad \pi_0(\mathcal{A}_d)V\subseteq \pi_0(\mathcal{A}_d)
    \end{equation*}
    and thus finishes the proof of (i). 
    
\vspace{.1cm}

    For (ii), let us start by showing that $V\in L_{\ap}^{\infty}(\mathbb{R}\times \mathbb{T}^{d-1})$ is a multiplier of $\hat\pi_{(0,0)}( \mathcal{E}_d)\cong \mathcal{E}_d$. 
    Since $\mathcal{M}(\hat{\pi}_{(0,0)}(\mathcal{E}_d))\subseteq B(L^2(\mathbb{R}^d))$ is closed in operator norm, it suffices to consider $V\in L^\infty_{\ap}(\mathbb{R})\otimes_aL^\infty(\mathbb{T}^{d-1})$.  
    So suppose $V=V^{(1)}\otimes V^{(2)}$ with $V^{(1)}\in L^\infty_{\ap}(\mathbb{R})$ and $V^{(2)}\in L^\infty(\mathbb{T}^{d-1})$. 
    Using Remark~\ref{rem: edge algebra as compacts times bulk d-1} then yields 
    \begin{equation*}
        V\hat{\pi}_{(0,0)}(\mathcal{E}_d)=(V^{(1)}\otimes V^{(2)})\bigl(\hat\pi_{(0,0)}(\mathcal{E}_1)\otimes \pi_0(\mathcal{A}_{d-1})\bigr)=\bigl(V^{(1)}K(L^2(\mathbb{R}))\bigr)\otimes \bigl(V^{(2)}\pi_0(\mathcal{A}_{d-1})\bigr).
    \end{equation*}
    Here, $V^{(2)}\pi_0(\mathcal{A}_{d-1})\subseteq \pi_0(\mathcal{A}_{d-1})$ by part (i) and $V^{(1)}$ is a bounded multiplication operator since $L_{\ap}^\infty(\mathbb{R})\subset L^\infty(\mathbb{R})$. 
    Thus in total $V\hat{\pi}_{(0,0)}(\mathcal{E}_d)\subseteq \hat{\pi}_{(0,0)}(\mathcal{E}_d)$ and analogously $\hat{\pi}_{(0,0)}(\mathcal{E}_d)V\subseteq \hat{\pi}_{(0,0)}(\mathcal{E}_d)$, which means that indeed $V\in \mathcal{M}(\mathcal{E}_d)$. 

\vspace{.2cm}

    To deal with the interface, for $m\in\mathbb{N}$, define
    \begin{equation}
        \label{eq: cutoff V}
        V_m^{(1)}\in L_{\ap}^\infty(\mathbb{R})\qquad \text{ with }\;\;V_m^{(1)}(x)=\begin{cases}
            V_+^{(1)}([x]), x\geq m\\
            V_-^{(1)}([x]), x\leq -m\\
            V^{(1)}(x), else
        \end{cases}
    \end{equation} 
    where $V_\pm^{(1)}\in L^\infty(\mathbb{T}^1)$ are as in \eqref{eq: definition L_ap}.  
    Then $V_m=V_m^{(1)}\otimes V^{(2)}$ converges to $V$ w.r.t. $\|\cdot\|_\infty$ for $m\rightarrow \infty$ by \eqref{eq: definition L_ap}. 
    Since $\mathcal{M}(\hat\pi_{(0,0)}(\hat{\mathcal{A}}_d))\subseteq B(L^2(\mathbb{R}^d))$ is closed in operator norm again, it suffices to show that $V_m$ is a multiplier for all $m\in \mathbb{N}$. 
    
\vspace{.1cm}

    So fix $m\in\mathbb{N}$ and choose $\chi_\pm\in C(\mathbb{R}^d,[0,1])$ which are constant in  $x_2,...,x_d$ and satisfy $\chi_+(x)=0$ for $x_1\leq m$ and $\chi_+(x)=1$ for $x_1\geq 2m$ as well as $\chi_-(x)=0$ for $x_1\geq -m$ and $\chi_-(x)=1$ for $x_1\leq -2m$.  
    Then part (iv) of Proposition~\ref{prop: short exact sequence bulk boundary} guarantees that 
    \begin{equation*}
        \hat\pi_{(0,0)}(\hat{\mathcal{A}}_d)=\chi_+\pi_0(\mathcal{A}_d)\chi_++\chi_-\pi_0(\mathcal{A}_d)\chi_-+\hat\pi_{(0,0)}(\mathcal{E}_d).
    \end{equation*}
    Now by construction, $V_m(x)\chi_\pm(x)=\chi_\pm(x)V_\pm^{(1)}\otimes V^{(2)}([x])$ for all $x\in\mathbb{R}^d$.
    Since it is already proved that $V_m$ is a multiplier of $\hat\pi_{(0,0)}(\mathcal{E}_d)$ and $V_\pm$ are multipliers of $\pi_0(\mathcal{A}_d)$, this means that 
    \begin{align*}
        V_m\hat\pi_{(0,0)}(\hat{\mathcal{A}}_d) & =\chi_+V_+\pi_0(\mathcal{A}_d)\chi_++\chi_-V_-\pi_0(\mathcal{A}_d)\chi_-+V_m\hat{\pi}_{(0,0)}(\mathcal{E}_d)\\
&        \subseteq \chi_+\pi_0(\mathcal{A}_d)\chi_++\chi_-\pi_0(\mathcal{A}_d)\chi_-+\hat{\pi}_{(0,0)}(\mathcal{E}_d)
=\hat{\pi}_{(0,0)}(\hat{\mathcal{A}}_d),
    \end{align*}
    and analogously $\hat\pi_{(0,0)}(\hat{\mathcal{A}}_d)V_m\subseteq \hat\pi_{(0,0)}(\hat{\mathcal{A}}_d)$. 
    This finishes the proof. 
\end{proof}
\begin{lemma}
    \label{lemma: q(V)}
    For some $n\in\mathbb{N}$ consider $V\in M_n\bigl(L_{\ap}^\infty(\mathbb{R}\times \mathbb{T}^{d-1})\bigr)$ with corresponding $V_\pm\in M_n\bigl(L^\infty(\mathbb{T}^d)\bigr)$ as in \eqref{eq: asymptotic bulk map for L infty potentials}. 
    Then $q(V)=(V_+,V_-)$. 
\end{lemma}
So for photonic crystals, Lemma~\ref{lemma: q(V)} establishes that the extension $q:\mathcal{M}(\hat{\mathcal{A}}_d)\rightarrow \mathcal{M}(\mathcal{A}_d)\oplus \mathcal{M}(\mathcal{A}_d)$ to the multiplier algebras maps the material weights $V$ of the interface between two photonic crystals to the pair of bulk material weights $(V_+,V_-)$ of these two photonic crystals. 
\begin{proof}[Proof of Lemma~\ref{lemma: q(V)}]
    Since both $q$ and the map $V\mapsto (V_+,V_-)$ from \eqref{eq: asymptotic bulk map for L infty potentials} are continuous and linear, it again suffices to prove this for $V=V^{(1)}\otimes V^{(2)}$ with $V^{(1)}\in L_{\ap}^\infty(\mathbb{R})$ and $V^{(2)}\in L^\infty(\mathbb{T}^{d-1})$.  
    We then define $V_m^{(1)}$ just as in \eqref{eq: cutoff V} and first consider fixed $m\in\mathbb{N}$.  
    With the same choice of $\chi_\pm$ as in the proof of Lemma~\ref{lemma: V is multiplier}, one then has $V_m\chi_\pm=\chi_\pm V_\pm$ and thus part (iv) of Proposition~\ref{prop: short exact sequence bulk boundary} guarantees that 
    \begin{equation*}
        V_m\hat{\pi}_{(0,0)}(f)=\chi_+V_+\pi_0\bigl(q_+(f)\bigr)\chi_++\chi_-V_-\pi_0\bigl(q_-(f)\bigr)\chi_-+V_m\hat\pi_{(0,0)}(e) \qquad\text{ for all } f\in\hat{\mathcal{A}}_d.
    \end{equation*}
    Here $V_m\hat\pi_{(0,0)}(f)\in \hat\pi_{(0,0)}(\hat{\mathcal{A}}_d)$, $V_m\hat{\pi}_{(0,0)}(e)\in \hat{\pi}_{(0,0)}(\mathcal{E}_d)$ and $V_\pm\pi_0\bigl(q_\pm(f)\bigr)\in\pi_0(\mathcal{A}_d)$ by Lemma~\ref{lemma: V is multiplier} and thus the bijectivity of the map $\Lambda$ from part (iv) of Proposition~\ref{prop: short exact sequence bulk boundary} already implies that
    \begin{equation*}
    q_\pm (V_mf)=V_\pm q_\pm(f) \qquad\text{ for all } f\in \hat{\mathcal{A}}_d.
    \end{equation*}
    But by definition of the extension of $q$ to the multiplier algebras, this shows that $q(V_m)=(V_+,V_-)$ (see Appendix). 
    Since that holds for all $m\in\mathbb{N}$, one also has $q(V)=\lim_{m\rightarrow\infty}q(V_m)=(V_+,V_-)$ as claimed. 
\end{proof}

The next aim is to elaborate on a suitable notion of compatibility of possibly unbounded self-adjoint operators on $L^2(\mathbb{R}^d)$ with the bulk and interface algebras $\mathcal{A}_d,\hat{\mathcal{A}}_d\subseteq B(L^2(\mathbb{R}^d))$. It will be given by the notion of affiliation in the sense of Woronowicz \cite{Wor1}. Appendix \ref{app-Affiliated} gives a brief overview of its properties.  The following sufficient condition establishes that a natural class of self-adjoint operators are affiliated with the bulk and interface algebras. 
\begin{lemma}
    \label{lemma: Zak condition affiliation}
    Consider a (possibly unbounded) self-adjoint operator $H$ on $L^2(\mathbb{R}^d, \mathbb{C}^m)$ for some $m\in \mathbb{N}$ whose Zak transform admits a direct integral decomposition
    \[
        \mathcal{Z}H\mathcal{Z}^*=\int_{[0,1]^d}^\oplus H^kdk
    \]
    with $H^k$ self-adjoint and extended equivariantly to $\mathbb{R}^d$ obeying $H^{k+n}=\mathcal{G}_n^*H^k\mathcal{G}_n$  for all $n\in \mathbb{Z}^d$ and $k\in \mathbb{R}^d$. 
    Additionally suppose that the map $\mathbb{R}^d\ni k\mapsto (H^k+i)^{-1}\in B(L^2([0,1]^d,\mathbb{C}^m)$ is strictly continuous, that is, the maps $k\mapsto B(H^k+i)^{-1}$ and $k\mapsto (H^k+i)^{-1}B$ are operator norm continuous for all $B\in K(L^2([0,1]^d,\mathbb{C}^m))$.  Then $H$ is affiliated with both $M_m(\mathcal{A}_d)$ and $M_m(\hat{\mathcal{A}}_d)$.
\end{lemma}
\begin{proof}
    Firstly, the assumptions guarantee that $\mathcal{Z}(H+i)^{-1}\mathcal{Z}^*=(k\mapsto (H^k+i)^{-1})$ satisfies 
    \[
    \mathcal{Z}(H+i)^{-1}\mathcal{Z}^*\, C_\mathcal{G}\bigl(\mathbb{R}^d, K(L^2([0,1]^d,\mathbb{C}^m))\bigr)\subseteq C_\mathcal{G}\bigl(\mathbb{R}^d, K(L^2([0,1]^d, \mathbb{C}^m )))\bigr. 
    \]
    An analogous inclusion holds for right multiplication by $\mathcal{Z}(H+i)^{-1}\mathcal{Z}^*$ and therefore $(H+i)^{-1}\in \mathcal{M}(M_m(\mathcal{A}_d))$ by Proposition \ref{prop: Bloch-Floquet rep}.  To establish that $H$ is affiliated with $M_m(\mathcal{A}_d)$, it now suffices to show that  $D_{\mathcal{A}_d}(H)=\{A\in M_m(\mathcal{A}_d)\,:\, HA\in M_m(\mathcal{A}_d)\}$ is dense in $M_m(\mathcal{A}_d)$ due to \cite[Lemma 2.6(iii)]{KSt}. Let us first claim that, for $f\in C_0(\mathbb{R})$,  
    \begin{equation}
        \label{eq: resolvents at other points are multipliers}
        f(H)\in \mathcal{M}(M_m(\mathcal{A}_d)) \text{ and } \mathbb{R}^d\ni k\mapsto f(H^k) \text{ strictly continuous and uniformly bounded}.
    \end{equation}
    Indeed $\{t\mapsto (t+i)^{-1}\}\subseteq C_0(\mathbb{R})$ is nowhere vanishing and separates points. Hence the Stone-Weierstrass theorem guarantees that for $f\in C_0(\mathbb{R})$ and $\epsilon >0$, there is $\mathfrak{f}_\epsilon \in C_0 (\mathbb{R})$ that is a polynomial in $(t\mapsto (t\pm i)^{-1})$ with $\|f-\mathfrak{f}_\epsilon\|_\infty<\epsilon$.  In particular, $f(H)=\lim_{\epsilon \rightarrow 0}\mathfrak{f}_\epsilon(H)\in \mathcal{M}(M_m(\mathcal{A}_d))$.  
    Moreover, $\|f(H^k)-\mathfrak{f}_\epsilon(H^k)\|<\epsilon $ for all $k\in\mathbb{R}^d$. Note that $\sup_{k\in \mathbb{R}^d}\|(H^k+i)^{-1}\|\leq 1<\infty$ since each $H^k$ is self-adjoint. Therefore, the strict continuity of $k\mapsto (H^k+i)^{-1}$ implies that $k\mapsto \mathfrak{f}_\epsilon(H^k)$ is strictly continuous and uniformly bounded. This shows that $k\mapsto f(H^k)$ is strictly continuous and uniformly bounded as well, showing \eqref{eq: resolvents at other points are multipliers}.
In order to check that $D_{\mathcal{A}_d}(H)$ is dense in $M_m(\mathcal{A}_d)$, let us consider the functions
    \[
    h_N:\mathbb{R}\ni t\mapsto \frac{N^2}{N^2+t^2} \quad \text{ and }\quad g_N:\mathbb{R}\ni t\mapsto t\,h_N(t) ,
    \]
for $N\in \mathbb{N}$.    They satisfy $h_N,g_N\in C_0(\mathbb{R})$ and thus $h_N(H), g_N(H)\in M_m(\mathcal{M}(\mathcal{A}_d))$ due to \eqref{eq: resolvents at other points are multipliers}. 
    Hence, if $A\in M_m(\mathcal{A}_d)$, then  
    \[
        h_N(H)A\in M_m(\mathcal{A}_d) \quad \text{ and }\quad Hh_N(H)A=g_N(H)A\in M_m(\mathcal{A}_d),
    \]
    which means that $h_N(H)A\in D_{\mathcal{A}_d}(H)$. The next claim is that, furthermore, $h_N(H)A\rightarrow A$ for $N\rightarrow \infty$ and every $A\in M_m(\mathcal{A}_d)$. 
    After Zak transforming, this follows once it is shown that the sequence of continuous periodic functions
    \[
    f_N:\mathbb{T}^d\ni  k\mapsto \big\|\bigl(\mathbb{I}-h_N(H^k)\bigr)(\mathcal{Z}A\mathcal{Z}^*)(k)\big\|^2=\big\|(\mathcal{Z}A^*\mathcal{Z}^*)(k)\bigl(\mathbb{I}-h_N(H^k)\bigr)^2(\mathcal{Z}A\mathcal{Z}^*)(k)\big\|
    \]
    converges to zero as $N\rightarrow \infty$ in the supremum norm on $\mathbb{T}^d$. 
    Note that while $[0,1]^d\ni k \mapsto (\mathbb{I}-h_N(H^k))(\mathcal{Z}A\mathcal{Z}^*)(k)$ itself is not periodic, the equivariance relation nevertheless implies that $f_N$ is periodic. The continuity of $f_N$ follows from  $(1-h_N)^2\in 1+C_0(\mathbb{R})$ and \eqref{eq: resolvents at other points are multipliers} as well as part (ii) of Proposition \ref{prop: Bloch-Floquet rep}.  Here, $((1-h_N)^2)_{N\in\NM}$ is a decreasing sequence that converges to zero uniformly on any compact subset of $\mathbb{R}$. 
    Therefore, for $k$ fixed, $(\mathbb{I}-h_N(H^k))^2$ strongly converges to $0$ as $N\rightarrow \infty$. 
    As $(\mathcal{Z}A\mathcal{Z}^*)(k)$ is compact, this means that the sequence $(f_N)_{N\in\NM}$  pointwise converges to $0$. Moreover,   $(f_N)_{N\in\NM}$ is decreasing since the sequence $ (\mathcal{Z}A^*\mathcal{Z}^*)( k)\bigl(\mathbb{I}-h_N(H^k)\bigr)^2(\mathcal{Z}A\mathcal{Z}^*)(k)$ is decreasing, and then Dini's theorem guarantees that $(f_N)_{N\in\NM}$ even uniformly converges to $0$.  This establishes that $\lim_{N\rightarrow \infty}h_N(H)A=A$ for all $A\in M_m(\mathcal{A}_d)$ and thus $D_{\mathcal{A}_d}(H)$ is dense in $M_m(\mathcal{A}_d)$.
    
\vspace{.1cm}
    
    For the affiliation with the interface algebra, let us recall that $\lambda:M_m(\mathcal{A}_d)\rightarrow M_m(\hat {\mathcal{A}}_d)$ is an isometric inclusion by Proposition \ref{prop: inclusion of bulk in interface}. On the one hand, its extension to the multiplier algebras guarantees that $\lambda((H+i)^{-1})\in \mathcal{M}(M_m(\hat{\mathcal{A}}_d))$ since $(H+i)^{-1}\in \mathcal{M}(M_m(\mathcal{A}_d))$. On the other hand, one has
    \[
        \lambda\bigl(D_{\mathcal{A}_d}(H)\bigr) M_m(\hat{\mathcal{A}}_d)\subseteq D_{\hat{\mathcal{A}}_d}(H)
    \]
    and the left hand side is dense in $M_m(\hat{\mathcal{A}}_d)$ because $\lambda(M_m(\mathcal{A}_d))M_m(\hat{\mathcal{A}}_d)\subseteq M_m(\hat{\mathcal{A}}_d)$ is dense by Proposition \ref{prop: inclusion of bulk in interface}.  By \cite[Lemma 2.6(iii)]{KSt}, this establishes that $H$ is affiliated with $M_m(\hat{\mathcal{A}}_d)$. 
\end{proof}

\section{Duality of Chern pairings for periodic media}
\label{sec: duality of Chern}
For the bulk-interface correspondence, one wants to pair elements of the $K$-groups of the $C^*$-algebras appearing in \eqref{eq: short exact bulk interface periodic} with certain cyclic cocycles (\cite[Section 3.3]{Con1}). However, the cyclic cocycles that yield physically relevant topological invariants such as Chern numbers and winding numbers will only be defined on suitable dense subalgebras of the bulk $C^*$-algebra $\mathcal{A}_d$ or the edge $C^*$-algebra $\mathcal{E}_d$ respectively.  
Let us start by constructing these cocycles and their domains similarly to the framework of \cite{SSto}. 
This involves unbounded lower semi-continuous traces, see \cite[Appendix A]{PR} or \cite[Chapter 11]{DSW} for a summary that is well-suited for the present purposes. 

\vspace{.2cm}

For a $C^*$-algebra $\mathcal{A}$, we will denote its positive cone by $\mathcal{A}_+$.  
A lower semi-continuous weight $\varphi:\mathcal{A}_+\rightarrow [0,\infty]$ is then called a lower semi-continuous trace if it satisfies 
\begin{equation*}
    \varphi(u^*xu)=\varphi(x)\qquad \text{ for all } x\in\mathcal{A}_+\text{ and all unitaries } u\text{ in the unitization of }\mathcal{A}. 
\end{equation*}
Recall from Proposition~\ref{prop: Bloch-Floquet rep}(ii) that $\mathcal{A}_d\cong C_\mathcal{G}\bigl(\mathbb{R}^d,K(L^2([0,1]^d))\bigr)$ where the latter is defined in \eqref{eq: def G equivariant cont}. 
From Remark \ref{rem: edge algebra as compacts times bulk d-1}, we also have $\mathcal{E}_d\cong K(L^2(\mathbb{R}))\otimes \mathcal{A}_{d-1} \cong C_\mathcal{G}(\mathbb{R}^{d-1}, K(L^2([0,1]^{d-1}\times \mathbb{R})))$. 
We will denote the ideal of trace class operators on a Hilbert space $\mathcal{H}$ by $\mathcal{S}^1(\mathcal{H})\subseteq K(\mathcal{H})$ where $K(\mathcal{H})$ denotes the $C^*$-algebra of compact operators on $\mathcal{H}$ as above.  
\begin{lemma}
    \label{lemma: definition of trace}
    \begin{enumerate}
        \item[]
        \item[(i)] Let $\mathrm{tr}:K(\mathcal{H})_+\rightarrow [0,\infty]$ denote the standard trace on a separable Hilbert space $\mathcal{H}$ and define         $\mathcal{T}:(\mathcal{A}_d)_+\rightarrow [0,\infty]$ by
        \begin{equation}
            \label{eq: def of tau}
            \mathcal{T}(k\mapsto A(k))=\int_{[0,1]^d}\mathrm{tr}(A(k))dk,
        \end{equation}
as well as $\hat{\mathcal{T}}:(\mathcal{E}_d)_+\rightarrow [0,\infty]$ by 
        \[
            \hat{\mathcal{T}}(k\mapsto A(k))=\int_{[0,1]^{d-1}}\mathrm{tr}(A(k))dk
        \]
        Then $\mathrm{tr}$, $\mathcal{T}$ and $\hat{\mathcal{T}}$ are lower semi-continuous (unbounded) traces. 
        \item[(ii)] $\mathcal{T}$ linearly extends to 
        \begin{equation*}
            \mathcal{A}_d^\mathcal{T}\coloneqq\bigl\{f\in \mathcal{A}_d\,:\,\mathcal{T}(|f|)<\infty \bigr\}
        \end{equation*}
        and the norm $\|f\|_\mathcal{T}\coloneqq \|f\|+\mathcal{T}(|f|)$ turns $\mathcal{A}_d^\mathcal{T}$ into a Banach *-algebra. \\
        Similarly, $\hat{\mathcal{T}}$ linearly extends to $\mathcal{E}_d^{\hat{\mathcal{T}}}=\{f\in \mathcal{E}_d|\hat{\mathcal{T}}(|f|)<\infty\}$, which is a Banach *-algebra for the norm $\|f\|_{\hat{\mathcal{T}}}=\|f\|+\hat{\mathcal{T}}(|f|)$. 
        \item[(iii)] $\mathcal{A}_d^\mathcal{T}$ is a 2-sided ideal in $\mathcal{A}_d$ and $\mathcal{E}_d^{\hat{\mathcal{T}}}$ is a 2-sided ideal in $\mathcal{E}_d$.
    \end{enumerate}
\end{lemma}
\begin{remark}
\label{rem: def of trace}
{\rm
Note that one would obtain the same $\mathcal{T}$ by integrating over $[0,1]^d+r$ for any fixed $r\in\mathbb{R}^d$ instead of $[0,1]^d$ in \eqref{eq: def of tau}.  
Indeed by \eqref{eq: def G equivariant cont}, setting $\tilde A(k)=\mathcal{G}_kA(k)\mathcal{G}_k^*$ yields $(k\mapsto \tilde A(k))\in \bigl(C(\mathbb{R}^d, K(L^2([0,1]^d)))\bigr)_+$ with $\tilde A(k+n)=\tilde A(k)$ for all $n\in\mathbb{Z}^d$.  
But then 
\begin{equation*}
    \int_{[0,1]^d+r}\mathrm{tr}\bigl(\tilde A(k)\bigr)dk=\int_{[0,1]^d}\mathrm{tr}\bigl(\tilde A(k)\bigr)dk
\end{equation*}
and $\mathrm{tr}(\tilde A(k))=\mathrm{tr}(\mathcal{G}_kA(k)\mathcal{G}_k^*)=\mathrm{tr}(A(k))$ since $\mathcal{G}_k$ is unitary.
}
\hfill $\diamond$
\end{remark}

\begin{proof}[Proof of Lemma~\ref{lemma: definition of trace}]
    For (i), let $\{v_n\,:\,n\in\mathbb{N}\}$ be an orthonormal basis of $\mathcal{H}$ and for $N\in \mathbb{N}$ let $P_N$ be the orthogonal projection onto $\mathrm{span}\{v_1,...,v_N\}$.  
    Then for each $N\in\mathbb{N}$, the map
    \begin{equation*}
        \mathrm{tr}_N:K(\mathcal{H})\ni A\mapsto \mathrm{tr}(AP_N)=\sum_{n=1}^N\langle v_n,A v_n\rangle
    \end{equation*} 
    is continuous in operator norm.  
    But $\mathrm{tr}(A)=\sup_{N\in\mathbb{N}}\mathrm{tr}_N(A)$ for $A\in \bigl(K(L^2([0,1]^d))\bigr)_+$ by definition. Hence $\mathrm{tr}$ is lower semi-continuous in operator norm as the supremum of continuous functions. 

\vspace{.2cm}

    Now if $(k\mapsto A(k))\in C_\mathcal{G}\bigl(\mathbb{R}^d,K(L^2([0,1]^d))\bigr)$ with $A(k)\geq 0$ for all $k$, then $\mathbb{R}^d\ni k\mapsto \mathrm{tr}(A(k))$ is lower semi-continuous and thus Borel-measurable.  
    Hence $\mathcal{T}$ is well-defined as a weight on the positive cone $\bigl(C_\mathcal{G}\bigl(\mathbb{R}^d,K(L^2([0,1]^d))\bigr)\bigr)_+$. 
    For lower semi-continuity of $\mathcal{T}$ suppose that $(k\mapsto A_n(k))$ converges to $(k\mapsto A(k))$ in $\bigl(C_\mathcal{G}\bigl(\mathbb{R}^d,K(L^2([0,1]^d))\bigr)\bigr)_+$.  
    Then, in particular, $\lim_{n\rightarrow\infty}A_n(k)=A(k)$ for each $k\in\mathbb{R}^d$ and thus the lower-semicontinuity of $\mathrm{tr}$ implies that 
    \begin{equation*}
        \mathrm{tr}\bigl(A(k)\bigr)\leq\liminf_{n\rightarrow\infty}\mathrm{tr}\bigl(A_n(k)\bigr) \qquad \text{ for each } k\in \mathbb{R}^d. 
    \end{equation*}
    But then Fatou's lemma also guarantees that 
    \begin{equation*}
        \mathcal{T}\bigl(k\mapsto A(k)\bigr)=\int_{[0,1]^d}\mathrm{tr}\bigl(A(k)\bigr)dk\leq\liminf_{n\rightarrow\infty}\int_{[0,1]^d}\mathrm{tr}\bigl(A_n(k)\bigr)dk=\liminf_{n\rightarrow\infty}\mathcal{T}\bigl(k\mapsto A_n(k)\bigr). 
    \end{equation*}
    An analogous argument also establishes the lower semi-continuity of $\hat{\mathcal{T}}$. 
    The other properties of lower semi-continuous traces are easy to verify for $\mathrm{tr}$ and $\mathcal{T},\hat{\mathcal{T}}$. 
   
\vspace{.1cm}

    (ii) then follows from (i) due to \cite[Propositions A1 and A4]{PR}.   

\vspace{.1cm}

For (iii), consider $A=(k\mapsto A(k))\in \mathcal{A}_d^\mathcal{T}$ and $B=(k\mapsto B(k))\in C_\mathcal{G}(\mathbb{R}^d, K(L^2([0,1]^d)))$.   Then, for every $k\in \mathbb{R}^d$,
    \[
    \mathrm{tr}\bigl(|A(k)B(k)|\bigr)=\|A(k)B(k)\|_{\mathrm{tr}}\leq \|B(k)\|\mathrm{tr}(|A(k)|),
    \]
    and thus $\mathcal{T}(|AB|)\leq \|B\|\mathcal{T}(|A|)<\infty$. 
    Analogous estimates also show that $BA\in \mathcal{A}_d^\mathcal{T}$ and the statement for $\mathcal{E}_d^{\hat{\mathcal{T}}}$ can be proved in the same way. 
\end{proof}

Recall the $\mathbb{R}^d$-action $\alpha$ on $C(\mathbb{T}^d)$ by translation which is used to define $\mathcal{A}_d=C(\mathbb{T}^d)\rtimes_\alpha\mathbb{R}^d$. 
There is a natural associated dual action $\beta:\mathbb{R}^d\rightarrow {\rm Aut}(\mathcal{A}_d)$ (see {\it e.g.} \cite{Rae}) which in the present case is densely defined by 
\begin{equation}
    \label{eq: definition of dual action}
    \beta_r(f)(s)=e^{-2\pi ir\cdot s}f(s)\qquad \text{ for }r\in \mathbb{R}^d\text{ and }f\in C_{\mbox{\rm\tiny c}}(\mathbb{R}^d,C(\mathbb{T}^d)). 
\end{equation}
One can check that
\begin{equation}
    \label{eq: dual action in Zak}
    \mathcal{Z}\pi_0\bigl(\beta_r(f)\bigr)\mathcal{Z}^*=\Bigl(k\mapsto \bigl(\mathcal{Z}\pi_0(f)\mathcal{Z}^*\big)(k+r)\Bigr)\qquad \text{ for all } f\in\mathcal{A}_d. 
\end{equation}
Hence $\beta_r$ acts by translation in the Zak representation $\mathcal{Z}\pi_0(\mathcal{A}_d)\mathcal{Z}^*=C_\mathcal{G}\bigl(\mathbb{R}^d,K(L^2([0,1]^d))\bigr)$. Furthermore, denote by $\hat\beta:\mathbb{R}^{d-1}\rightarrow \mathrm{Aut}(\mathcal{E}_d)=\mathrm{Aut}\bigl(K(L^2(\mathbb{R}))\otimes \mathcal{A}_{d-1}\bigr)$ the extension of $\beta$ that acts as the identity on $K(L^2(\mathbb{R}))$. 
\begin{lemma}
    \label{lemma: strong continuity of dual action}
    The dual action $\beta$ restricts to an $\mathbb{R}^d$-action on $\mathcal{A}_d^\mathcal{T}$ which is strongly continuous and isometric w.r.t. $\|\cdot\|_\mathcal{T}$ and $\hat\beta$ restricts to a $\mathbb{R}^{d-1}$-action on $\mathcal{E}_d^{\hat{\mathcal{T}}}$ which is strongly continuous and isometric w.r.t. $\|\cdot \|_{\hat{\mathcal{T}}}$.  
\end{lemma}
\begin{proof}
    We will deal with $\beta$; the argument for $\hat\beta$ works analogously. By \eqref{eq: dual action in Zak} and Remark~\ref{rem: def of trace}, $\mathcal{T}$ is invariant under $\beta$ and thus $\beta_r(\mathcal{A}_d^\mathcal{T})=\mathcal{A}_d^\mathcal{T}$ and $\|\beta_r(f)\|_\mathcal{T}=\|f\|_\mathcal{T}$ for all $r\in\mathbb{R}^d$ and $f\in\mathcal{A}_d^\mathcal{T}$.  
    For the strong continuity w.r.t. $\|\cdot\|_\mathcal{T}$ let $(k\mapsto A(k))\in \mathcal{A}_d^\mathcal{T}$ and  let $(P_N)_{N\in\NM}$ be a sequence of finite rank orthogonal projections on $L^2([0,1]^d)$ which strongly converges to the identity. For $k\in \mathbb{R}^d$ also set $P_N(k)=\mathcal{G}_k^*P_N\mathcal{G}_k$. Then $(k\mapsto P_N(k)) \in C_\mathcal{G}(\mathbb{R}^d, K(L^2([0,1]^d)))$ for each $N\in \mathbb{N}$. 
    For each $k$ and $r$, one has $\mathrm{rk}\bigl(P_N(k)(A(k+r)-A(k))\bigr)\leq \mathrm{rk}(P_N)$ and thus 
        \begin{align}
        \label{eq: strong continuity estimate}
        \|\beta_r(k & \mapsto A(k)) -(k\mapsto A(k))\|_\mathcal{T}
        \nonumber
        \\
        =\;& \|k\mapsto A(k+r)-A(k)\|+\mathcal{T}\bigl(k\mapsto |A(k+r)-A(k)|\bigr)
        \nonumber
        \\
        \leq \; & \|k\mapsto A(k+r)-A(k)\|+\mathcal{T}\bigl(k\mapsto |A(k+r)-P_N(k+r)A(k+r)|\bigr)
        \nonumber
        \\
        &+\mathcal{T}\bigl(k\mapsto |P_N(k)(A(k+r)-A(k))|\bigr)+\mathcal{T}\bigl(k\mapsto |P_N(k)A(k)-A(k)|\bigr)
        \nonumber
        \\
        &+\mathcal{T}\bigl(k\mapsto |(P_N(k+r)-P_N(k))A(k+r)|\bigr)
        \nonumber
        \\
       \leq\;  &(\mathrm{rk}(P_N)+1)\|k\mapsto A(k+r)-A(k)\|+2\,\mathcal{T}\bigl(k\mapsto \big|(\mathbb{I}-P_N(k))A(k)\big|\bigr)
        \nonumber 
        \\
        &+\int_{[0,1]^d}\|P_N(k+r)-P_N(k)\|\,\mathrm{tr}(|A(k+r)|)dk.
        \end{align}
    Here, $\mathrm{tr}\bigl(|(\mathbb{I}-P_N(k))A(k)|\bigr)\rightarrow 0$ for $N\rightarrow \infty$ and almost all $k$ by construction.   But then dominated convergence guarantees that 
    \begin{equation*}
        \mathcal{T}(k\mapsto |(\mathbb{I}-P_N(k))A(k)|)=\int_{[0,1]^d}\mathrm{tr}\bigl(|(\mathbb{I}-P_N(k))A(k)|\bigr)dk\,\rightarrow \,0 \qquad \mbox{ as } N\rightarrow \infty . 
    \end{equation*}
    In particular, given $\epsilon >0$, one can choose $N\in \mathbb{N}$ such that $\mathcal{T}(k\mapsto |(\mathbb{I}-P_N(k))A(k)|)\leq \epsilon $.    Secondly, $\|P_N(k+r)-P_N(k)\|=\|\mathcal{G}_r^*P_N\mathcal{G}_r-P_N\|$ for all $k$, 
    and thus 
    \[
        \int_{[0,1]^d}\|P_N(k+r)-P_N(k)\|\,\mathrm{tr}(|A(k+r)|)\,dk=\|\mathcal{G}_r^*P_N\mathcal{G}_r-P_N\|\cdot \mathcal{T}(k\mapsto |A(k)|).
    \]
    The right hand side is independent of $k$ and converges to zero for $r\rightarrow 0$ since $r\mapsto \mathcal{G}_r$ is continuous in operator norm.     As the dual action $\beta$ is strongly continuous w.r.t $\|\cdot\|$ on general grounds \cite{Rae}, the  right hand side of \eqref{eq: strong continuity estimate} is now upper bounded by $3\epsilon $ for $|r|$ small enough. This finishes the proof.  
\end{proof}

Let $(e_j)_{\{j=1,\ldots,d\}}$ be the standard basis of $\mathbb{R}^d$. 
On general grounds (see {\it e.g.} \cite{B}), Lemma~\ref{lemma: strong continuity of dual action} implies that for $j\in\{1,...,d\}$, the infinitesimal generator of $\mathbb{R}\ni t\mapsto \beta_{te_j}$ defines a closed (unbounded) *-derivation $\nabla_j$ on $\mathcal{A}_d^\mathcal{T}$.  
Also by \cite[Section 2.2]{B}, 
\begin{equation*}
    C^1(\mathcal{A}_d^\mathcal{T})\coloneqq \bigl\{f\in \mathcal{A}_d^\mathcal{T}\,:\, f\in D(\nabla_j) \;\forall \;j\in \{1,...,d\}\bigr\}
\end{equation*}
is a Banach algebra in the norm 
\begin{equation*}
    \|f\|_{C^1}\coloneqq \|f\|_\mathcal{T}+\sum_{j=1}^d\|\nabla_jf\|_\mathcal{T}.
\end{equation*}
Analogously, we obtain *-derivations $\hat \nabla_j$, $j\in\{2,...,d\}$ on $\mathcal{E}_d^{\hat{\mathcal{T}}}$ and $C^1(\mathcal{E}_d^{\hat{\mathcal{T}}})\coloneqq \bigl\{f\in \mathcal{E}_d^{\hat{\mathcal{T}}}\,:\, f\in D(\hat\nabla_j) \;\forall j\in \{2,...,d\}\bigr\}$ is a Banach algebra with the corresponding norm. 
\begin{lemma}
    \label{lemma: suffient condition for C^1(A)}
    Consider $j\in \{1,...,d\}$ and $f\in C_\mathcal{G}\bigl(\mathbb{R}^d,K(L^2([0,1]^d))\bigr)$ such that for each $k\in \mathbb{R}^d$, the partial derivatives $\partial_jf(k)$ and $\partial_j^2f(k)$ exist w.r.t. the operator norm of $K(L^2([0,1]^d))$ and the maps $\mathbb{R}^d \ni k\mapsto \partial_jf(k)$ and $\mathbb{R}^d \ni k\mapsto \partial_j^2f(k)$ are continuous in operator norm.  
    If there is $r\in\mathbb{N}$ such that $\mathrm{rank}(f(k))\leq r$ for all $k\in \mathbb{R}^d$, then $f\in D(\nabla _j)$ and $\nabla_jf(k)=\partial_jf(k)$. An analogous statement holds for $\hat \nabla_j$.
\end{lemma}
\begin{proof}
    By definition of the infinitesimal generator of the strongly continuous action $\beta$, one needs to show that $\lim_{t\rightarrow 0}\frac{1}{t}(\beta_{te_j}(f)-f)$ exists w.r.t. $\|\cdot\|_\mathcal{T}$ and is given by $k\mapsto \partial_jf(k)$.  
    First note that for $(k\mapsto A(k))\in C_\mathcal{G}(\mathbb{R}^d,K(L^2([0,1]^d)))$, 
    \begin{equation*}
        \|A\|=\sup_{k\in \mathbb{R}^d}\|A(k)\|=\sup_{k\in [0,1]^d}\|A(k)\|
    \end{equation*}
    since for $n\in\mathbb{Z}^d$, \eqref{eq: def G equivariant cont} implies that $\|A(k+n)\|=\|\mathcal{G}_n^*A(k)\mathcal{G}_n\|=\|A(k)\|$ as $\mathcal{G}_n$ is unitary.  
    Using this and \eqref{eq: dual action in Zak} yields 
    \begin{align}
        \Big\|\frac{1}{t}& \bigl(\beta_{te_j}(f)-f\bigr)-\partial_jf\Big\|_\mathcal{T}
        \nonumber
        \\
        &
        = \sup_{k\in [0,1]^d}\Big\|\frac{1}{t}\bigl(f(k+te_j)-f(k)\bigr)-\partial_jf(k)\Big\|+\int_{[0,1]^d}\mathrm{tr}\Bigl|\frac{1}{t}\bigl(f(k+te_j)-f(k)\bigr)-\partial_jf(k)\Bigr|dk
        \nonumber
        \\
        & \leq \sup_{k\in [0,1]^d}\Big\|\frac{1}{t}\bigl(f(k+te_j)-f(k)\bigr)-\partial_jf(k)\Big\|+\int_{[0,1]^d}4r\Big\|\frac{1}{t}\bigl(f(k+te_j)-f(k)\bigr)-\partial_jf(k)\Big\|dk
        \nonumber
        \\
        & \leq (1+4r)\sup_{k\in [0,1]^d}\Big\|\frac{1}{t}\bigl(f(k+te_j)-f(k)\bigr)-\partial_jf(k)\Big\|,
        \label{eq: derivative estimate}
    \end{align}
    where it was used that $\mathrm{rank}\bigl(\frac{1}{t}\bigl(f(k+te_j)-f(k)\bigr)\bigr)\leq 2r$ for all $t\ne 0$ and thus $\mathrm{rank}\bigl(\partial_jf(k)\bigr)\leq 2r$ as well as $\mathrm{rank}\bigl(\frac{1}{t}(f(k+te_j)-f(k))-\partial_jf(k)\bigr)\leq 4r$. 

\vspace{.1cm}

    Now $t\mapsto f(k+te_j)\in K(L^2([0,1]^d))$ is a Banach space valued $C^2$ function by assumption and thus Taylor's theorem with remainder guarantees that for each $k\in [0,1]^d$, one has
    \begin{equation*}
        \Big\|\frac{1}{t}\bigl(f(k+te_j)-f(k)\bigr)-\partial_jf(k)\Big\|\leq \frac{|t|}{2}\sup_{k'\in [0,1]^d}\|\partial_j^2f(k')\|. 
    \end{equation*}
    The supremum on the right hand side is finite because $\mathbb{R}^d\ni k'\mapsto \partial_j^2f(k')$ is continuous by assumption. 
    Combining this with \eqref{eq: derivative estimate} then shows that indeed 
    \begin{equation*}
        \lim_{t\rightarrow 0}\Big\|\frac{1}{t}\bigl(\beta_{te_j}(f)-f\bigr)-\partial_jf\Big\|_\mathcal{T}=0,
    \end{equation*}
    {\it i.e.} $f\in D(\nabla_j)$ and $\nabla_jf(k)=\partial_jf(k)$. 
\end{proof}
In particular, Lemma~\ref{lemma: suffient condition for C^1(A)} establishes that $C^1(\mathcal{A}_d^\mathcal{T})$ is dense in $\mathcal{A}_d$. The next lemma shows that the unitization of $C^1(\mathcal{A}_d^\mathcal{T})$ is a spectrally invariant unital Banach subalgebra of the unitization of $\mathcal{A}_d$. 
This entails by \cite[Lemma 1.2]{Schw} that it is closed under the holomorphic functional calculus of the unitization of $\mathcal{A}_d$ and thus \cite[VI.3]{Con81} or \cite[Appendix C to Chapter 3]{Con1} guarantee that the continuous inclusion $C^1(\mathcal{A}_d^\mathcal{T})\subseteq \mathcal{A}_d$ induces an isomorphism of $K$-groups:
\begin{equation*}
    K_*\bigl(C^1(\mathcal{A}_d^\mathcal{T})\bigr)\cong K_*(\mathcal{A}_d).
\end{equation*}
Therefore, cyclic cocycles on $C^1(\mathcal{A}_d^\mathcal{T})$ pair with the respective $K$-groups of $\mathcal{A}_d$ in the usual way.  Analogous statements again also hold for the edge algebra.
\begin{lemma}
    If $A\in C^1(\mathcal{A}_d^\mathcal{T})$ such that $\mathbb{I}+A$ is invertible in the unitization of $\mathcal{A}_d$, then $(\mathbb{I}+A)^{-1}$ lies in the unitization of $ C^1(\mathcal{A}_d^\mathcal{T})$. 
    Similarly, if $\mathbb{I}+A$ is invertible in the unitization of $\mathcal{E}_d$ for some $A\in C^1(\mathcal{E}_d^{\hat{\mathcal{T}}})$, then $(\mathbb{I}+A)^{-1}$ lies in the unitization of $C^1(\mathcal{E}_d^{\hat{\mathcal{T}}})$. 
\end{lemma}
\begin{proof}
We will focus on $A\in C^1(\mathcal{A}_d^\mathcal{T})$ and show that $B=(\mathbb{I}+A)^{-1}-\mathbb{I}\in C^1(\mathcal{A}_d^\mathcal{T})$. 
    Firstly note that $B=-(\mathbb{I}+A)^{-1}A$ and thus $B\in \mathcal{A}_d^\mathcal{T}$ due to part (iii) of Lemma \ref{lemma: definition of trace}.     Moreover, for $r\in \mathbb{R}\setminus\{0\}$ and $j\in \{1,...,d\}$, one has 
    \begin{align*}
        \Big\|\frac{1}{r}(\beta_{re_j}(B)-B)&+(\mathbb{I}+A)^{-1}\nabla_jA(\mathbb{I}+A)^{-1}\Big\|_\mathcal{T}\\
        &\leq \Big\|(\mathbb{I}+(A))^{-1}\Bigl(\frac{1}{r}\bigl(\beta_{re_j}(A)-A\bigr)-\nabla_jA\Bigr)(\mathbb{I}+A)^{-1}\Big\|_\mathcal{T}\\
        &+\Big\|\Bigl(\beta_{re_j}\bigl((\mathbb{I}+A)^{-1}\bigr)-(\mathbb{I}+A)^{-1}\Bigr)\frac{1}{r}\bigl(\beta_{re_j}(A)-A\bigr)(\mathbb{I}+A)^{-1}\Big\|_\mathcal{T}\\
        &\leq \Big\|\frac{1}{r}\bigl(\beta_{re_j}(A)-A\bigr)-\nabla_jA\Big\|_\mathcal{T}\big\|(\mathbb{I}+A)^{-1}\big\|^2\\
        &+\big\|\beta_{re_j}\bigl((\mathbb{I}+A)^{-1}\bigr)-(\mathbb{I}+A)^{-1}\big\|\Big\|\frac{1}{r}\bigl(\beta_{re_j}(A)-A\bigr)\Big\|_\mathcal{T}\|(\mathbb{I}+A)^{-1}\|.
    \end{align*}
    As $A\in C^1(\mathcal{A}_d^\mathcal{T})$ and $\beta$ is strongly continuous, the right hand side converges to $0$ for $r\rightarrow 0$.     This shows that $B\in C^1(\mathcal{A}_d^\mathcal{T})$ with $\nabla_jB=-(\mathbb{I}+A)^{-1}\nabla_jA(\mathbb{I}+A)^{-1}$.
\end{proof}
For an ordered subset $J=\{j_1,...,j_n\}\subseteq \{1,...,d\}$, setting 
\begin{equation}
    \label{eq: definition Chern cocycle}
    \mathrm{Ch}_J^{\mathcal{A}_d}(a_0,...,a_n)\coloneqq c_n\sum_{\sigma\in S_n}\mathrm{sgn}(\sigma)\mathcal{T}\bigl(a_0\nabla_{j_{\sigma(1)}}a_1...\nabla_{j_{\sigma(n)}}a_n\bigr), \qquad a_0,...,a_n\in C^1(\mathcal{A}_d^\mathcal{T})
\end{equation}
defines a cyclic $n$-cocycle on $C^1(\mathcal{A}_d^\mathcal{T})$ which is typically called a Chern character (here $S_n$ denotes the symmetric group of $\{1,...,n\}$). The normalization constants $c_n$ are chosen as 
\begin{equation*}
    c_n=\begin{cases}
        \frac{(2\pi i)^k}{k!}(2\pi )^{-n}, & n=2k,\\
        \frac{i(\pi i)^k}{(2k+1)!!}(2\pi )^{-n},& n=2k+1.
    \end{cases}
\end{equation*}
This agrees with the choice in \cite{PS,SSto} up to the additional factor $(2\pi )^{-n}$ that compensates the additional $2\pi$ factor in the definition of the dual action \eqref{eq: definition of dual action}. 
Note that $\mathrm{Ch}_J^{\mathcal{A}_d}$ is well-defined by construction of $C^1(\mathcal{A}_d^\mathcal{T})$. The algebraic properties can then be checked as in \cite[Section 4.3]{SSto}. 

\vspace{.2cm}

In particular, if $d\geq 2$, $i,j\in \{1,...,d\}$ with $i\ne j$ and $\bigl(k\mapsto p(k)\bigr)\in C^1(\mathcal{A}_d^\mathcal{T})$ is an orthogonal projection, then the pairing between $\mathrm{Ch}^{\mathcal{A}_d}_{\{i,j\}}$ and $[(k\mapsto p(k))]_0$ \cite{Con1} is given by 
\begin{equation}
    \label{eq: chern number pairing}
    \langle\mathrm{Ch}^{\mathcal{A}_d}_{\{i,j\}},[(k\mapsto p(k))]_0\rangle=\frac{i}{2\pi} \int_{[0,1]^d}\mathrm{tr}\Bigl(p(k)\bigl(\nabla_ip(k)\nabla_jp(k)-\nabla_jp(k)\nabla_ip(k)\bigr)\Bigr)dk.
\end{equation}
If $k\mapsto p(k)$ is a smooth finite rank vector bundle over the Brillouin torus, then Lemma~\ref{lemma: suffient condition for C^1(A)} implies that \eqref{eq: chern number pairing} agrees with the usual formula for the bulk $\{i,j\}$-Chern number; see {\it e.g.} \cite{dNL3}.  Similarly, for an ordered subset $J=\{j_1,...,j_n\}\subseteq \{2,...,d\}$, the corresponding edge Chern cocycle is defined by 
\begin{equation}
    \label{eq: definition of edge Chern}
    \mathrm{Ch}_J^{\mathcal{E}_d}(a_0,...,a_n)\coloneqq 
    c_n\sum_{\sigma\in S_n}\mathrm{sgn}(\sigma)\hat {\mathcal{T}}\bigl(a_0\hat \nabla_{j_{\sigma(1)}}a_1...\hat \nabla_{j_{\sigma(n)}}a_n\bigr), \qquad a_0,...,a_n\in C^1(\mathcal{E}_d^{\hat {\mathcal{T}}}).
\end{equation}
On general grounds, $K_*(\mathcal{E}_d)=K_*\bigl(K(L^2(\mathbb{R}))\otimes \mathcal{A}_{d-1}\bigr)=K_*(\mathcal{A}_{d-1})$ and the matrix algebras $M_\infty(\mathbb{C})\otimes C^1(\mathcal{A}_{d-1}^\mathcal{T})$ lie in $C^1(\mathcal{E}_d^{\hat {\mathcal{T}}})$. 
Moreover, it follows from the definition that the restriction of $\mathrm{Ch}_J^{\mathcal{E}_d}$ to $M_\infty(\mathbb{C})\otimes C^1(\mathcal{A}_{d-1}^\mathcal{T})$ agrees with the usual extension $\mathrm{tr}\,\#\,\mathrm{Ch}_J^{\mathcal{A}_{d-1}}$ of $\mathrm{Ch}_J^{\mathcal{A}_{d-1}}$ to $M_\infty(\mathbb{C})\otimes C^1(\mathcal{A}_{d-1}^\mathcal{{T}})$ (see \cite[Section 3.1$\alpha$]{Con1}).
Therefore, $\mathrm{Ch}_J^{\mathcal{E}_d}$ and $\mathrm{Ch}_J^{\mathcal{A}_{d-1}}$ yield the same pairing with $K_{|J|\mathrm{mod}2}(\mathcal{E}_d)$. 

\vspace{.2cm}

In particular, if $d\geq 2$, $i\in \{2,...,d\}$ and 
$(k\mapsto u(k))$ is a unitary in the unitization of $C^1(\mathcal{E}_{d}^{\hat{\mathcal{T}}})$, 
then the pairing between $\mathrm{Ch}_{\{i\}}^{\mathcal{E}_d}$ and $[(k\mapsto u(k))]_1$ is given by 
\begin{equation}
    \label{eq: winding number pairing}
    \langle\mathrm{Ch}_{\{i\}}^{\mathcal{E}_d},[(k\mapsto u(k))]_1\rangle=\frac{i}{2\pi}\int_{[0,1]^{d-1}}\mathrm{tr}\bigl((u(k)^*-\mathbb{I})\hat{\nabla}_iu(k)\bigr)dk,
\end{equation}
where the trace is now over $L^2(\mathbb{R}\times [0,1]^{d-1})$. 

\begin{remark}
{\rm
    The physics literature also often uses the analogue of \eqref{eq: chern number pairing} and \eqref{eq: winding number pairing} in the Bloch-Floquet instead of the Zak representation. 
    In the construction, this corresponds to replacing the dual action $\beta$ by a group action that acts by translation in the Bloch-Floquet representation instead of the Zak representation.  
    This is set up in Appendix~\ref{app-BlochFlo} which also shows that, while it leads to a different group action that induces different Chern cocycles, it eventually yields the same pairing with $K$-theory and thus the same topological invariants. 
}
\hfill $\diamond$
\end{remark}

Now the duality result for the Chern pairings can be  formulated which is the key element in the proof of  the bulk-interface correspondence. 

\begin{theorem}
    \label{th: duality of chern pairings}  
    For $d\geq 2$ consider an ordered set $J=\{j_1,...,j_{|J|}\}\subseteq \{2,...,d\}$ with $|J|$ odd and form the ordered set $J\cup\{1\}\coloneqq \{j_1,...,j_{|J|},1\}$. Then the exponential map $\partial_h$ of \eqref{eq: short exact halfspace} satisfies
    \begin{equation*}
        \big\langle\mathrm{Ch}_J^{\mathcal{E}_d},\partial_h(g)\big\rangle=\big\langle\mathrm{Ch}^{\mathcal{A}_d}_{J\cup\{1\} },g\big\rangle\qquad\text{ for all } g\in K_0(\mathcal{A}_d).
    \end{equation*}
\end{theorem}
Analogous duality results have been obtained for short exact sequences describing bulk-boundary correspondence in different situations (for example \cite[Section 5.5]{PS} for tight-binding models, \cite{KS} for translationally invariant continuum models; compare also \cite{SSto}). The latter crucially makes use of properties of the Wiener-Hopf extension introduced in \cite{Rie} and this will also be an important ingredient in the proof. 
\begin{proof}
    Let us begin by considering the following suspension short exact sequence of $C^*$-algebras: 
    \begin{equation*}
        0\rightarrow C_0(\mathbb{R},\mathcal{A}_{d-1})\rightarrow C_0\bigl((-\infty,\infty],\mathcal{A}_{d-1}\bigr)\xrightarrow{\ev_\infty'}\mathcal{A}_{d-1}\rightarrow0.
    \end{equation*}
    Here, $\evB_\infty':C_0\bigl((-\infty,\infty],\mathcal{A}_{d-1}\bigr)\ni f\mapsto f(\infty)$ is the evaluation at $\infty$. 
    $C_0(\mathbb{R},\mathcal{A}_{d-1})$ and $C_0\bigl((-\infty,\infty],\mathcal{A}_{d-1}\bigr)$ can be equipped with a strongly continuous $\mathbb{R}$-action given by left translation (with fixed point $+\infty$ in the second case) which we will denote by $lt$.  
    Then the inclusion $C_0(\mathbb{R},\mathcal{A}_{d-1})\rightarrow C_0\bigl((-\infty,\infty],\mathcal{A}_{d-1}\bigr)$ is $(lt,lt)$-equivariant and 
     $\evB_\infty':C_0\bigl((-\infty,\infty],\mathcal{A}_{d-1}\bigr)\to \mathcal{A}_{d-1}$
defined by $\evB_\infty'(f)=f(\infty)$
  is a  $(lt,\idB)$-equivariant *-homomorphism. Hence, \cite[Theorem 3.19]{Wil} guarantees that one also gets an induced short exact sequence
    \begin{equation*}
        0\rightarrow C_0(\mathbb{R},\mathcal{A}_{d-1})\rtimes_{lt}\mathbb{R}\rightarrow C_0\bigl((-\infty,\infty],\mathcal{A}_{d-1}\bigr)\rtimes_{lt}\mathbb{R}\xrightarrow{\ev_\infty}\mathcal{A}_{d-1}\rtimes_{\id}\mathbb{R}\rightarrow0  .
    \end{equation*}
    This is a Wiener-Hopf extension as introduced in \cite{Rie}.  
    Recall the $\mathbb{R}$-actions $\alpha$ on $C(\mathbb{T}^1)$ and $\hat\alpha^h$ on $C_{\ap,0}(\mathbb{R})$ by left translation used to construct $\mathcal{A}_1$ and $\hat{\mathcal{A}}_{h,1}$ respectively. Then the *-homomorphism $\phi':\mathcal{A}_{d-1}\rightarrow C(\mathbb{T}^1)\otimes\mathcal{A}_{d-1}$ defined by
    \begin{equation*}
        \phi'(f)= 1\otimes f
    \end{equation*}
    is $(\idB,\alpha\otimes\idB )$-equivariant and thus there is an induced *-homomorphism 
    \begin{equation*}
    \phi:\mathcal{A}_{d-1}\rtimes_{\id}\mathbb{R}\rightarrow \bigl(C(\mathbb{T}^1)\otimes\mathcal{A}_{d-1}\bigr)\rtimes_{\alpha\otimes \id}\mathbb{R}=\mathcal{A}_d.
    \end{equation*}
    Similarly, with $C_{\ap,0}(\mathbb{R})$ and $\hat\alpha^h$ as introduced in Remark~\ref{rem: half version of short exact sequence}, the inclusion 
    \begin{equation*}
        \hat\phi':C_0\bigl((-\infty,\infty],\mathcal{A}_{d-1}\bigr)\cong C_0\bigl((-\infty,\infty]\bigr)\otimes \mathcal{A}_{d-1}\rightarrow C_{\ap,0}(\mathbb{R})\otimes \mathcal{A}_{d-1} 
    \end{equation*}
    is $(lt\otimes \idB,\hat\alpha^h\otimes\idB )$-equivariant and hence induces an inclusion 
    \begin{equation*}
        \hat\phi:C_0\bigl((-\infty,\infty],\mathcal{A}_{d-1}\bigr)\rtimes_{lt\otimes \id}\mathbb{R}\rightarrow \bigl(C_{\ap,0}(\mathbb{R})\otimes \mathcal{A}_{d-1}\bigr)\rtimes_{\hat\alpha^h\otimes \id}\mathbb{R}=\hat{\mathcal{A}}_{h,d}.
    \end{equation*}
    There is also a natural isomorphism $C_0(\mathbb{R},\mathcal{A}_{d-1})\rtimes_{lt}\mathbb{R}\cong K\bigl(L^2(\mathbb{R})\bigr)\otimes \mathcal{A}_{d-1}\cong \mathcal{E}_d$. 
    It then follows from the definitions here and in Remark~\ref{rem: half version of short exact sequence} that the following diagram is commutative and the rows are exact. 
    \begin{equation}
    \label{diag: 1}
    \begin{tikzcd}
	0 & {K(L^2(\mathbb{R}))\otimes \mathcal{A}_{d-1}} & {C_0\bigl((-\infty,\infty],\mathcal{A}_{d-1}\bigr)\rtimes_{lt\otimes \id}\mathbb{R}} & {\mathcal{A}_{d-1}\rtimes_{\id}\mathbb{R}} & 0 \\
	0 & \mathcal{E}_d & \hat{\mathcal{A}}_{h,d}& \mathcal{A}_d & 0 \\
	\arrow[from=1-1, to=1-2]
	\arrow[from=1-2, to=1-3]
	\arrow["{\id}", from=1-2, to=2-2]
	\arrow["{\ev_\infty}", from=1-3, to=1-4]
	\arrow["\hat\phi", from=1-3, to=2-3]
	\arrow[from=1-4, to=1-5]
	\arrow["\phi", from=1-4, to=2-4]
	\arrow[from=2-1, to=2-2]
	\arrow["{\iota}",from=2-2, to=2-3]
	\arrow["{q_h}", from=2-3, to=2-4]
	\arrow[from=2-4, to=2-5]
\end{tikzcd}
\end{equation}
    As the first row in \eqref{diag: 1} is a Wiener-Hopf extension, the exponential map 
    \begin{equation*}
    \partial_{\WH}:K_0(\mathcal{A}_{d-1}\rtimes_{\id}\mathbb{R})\rightarrow K_1\bigl(K(L^2(\mathbb{R}))\otimes \mathcal{A}_{d-1}\bigr)
    \end{equation*}
    associated with it is an isomorphism \cite{Rie}. 
    Moreover, the naturality of the exponential map of $K$-theory  yields 
    \begin{equation}
        \label{eq: exp WH inclusion}
        \partial_{\WH}=\partial_h\circ K_0(\phi):K_0(\mathcal{A}_{d-1}\rtimes_{\id}\mathbb{R})\rightarrow K_1(\mathcal{E}_d).
    \end{equation}
    Let us now apply the duality result \cite[Theorem 4.5.2]{SSto} for Chern pairings for the Wiener-Hopf extension (see also \cite{KS} for a similar statement) to the first row in \eqref{diag: 1} and the cocycle $\mathrm{Ch}_J^{\mathcal{A}_{d-1}}$.  
    Note that indeed the dual action $\beta:\mathbb{R}^{d-1}\rightarrow {\rm Aut}(\mathcal{A}_{d-1})$ from \eqref{eq: definition of dual action} and the $\mathbb{R}$ action $\idB$ commute and they both leave the lower semi-continuous trace $\mathcal{T}$ from Lemma~\ref{lemma: definition of trace} invariant. Hence \cite[Theorem 4.5.2]{SSto} guarantees that 
    \begin{equation}
        \label{eq: Wiener Hopf duality result}
        \big\langle \mathrm{Ch}_J^{\mathcal{A}_{d-1}},\partial_{\WH}(g)\big\rangle=\langle\tilde{\mathrm{Ch}}, g\rangle\qquad \text{ for all } g\in K_0(\mathcal{A}_{d-1}\rtimes_{\id}\mathbb{R}),
    \end{equation}
    where the $(|J|+1)$-cocycle $\tilde{\mathrm{Ch}}$ is densely defined on $\mathcal{A}_{d-1}\rtimes_{\id}\mathbb{R}$ (\cite[Sections 4.3 and 4.4, Lemma 4.5.1]{SSto}). 
    In the present case, the construction reduces to $\tilde{\mathrm{Ch}}$ being densely defined by the requirement
    \begin{equation*}
        \tilde{\mathrm{Ch}}(a_0,...,a_{|J|+1})=\mathrm{Ch}_{J\cup \{1\}}^{\mathcal{A}_d}\bigl(\phi(a_0),...,\phi(a_{|J|+1})\bigr)\qquad \text{ for }a_j\in \phi^{-1}\bigl(C^1(\mathcal{A}_d^\mathcal{T})\bigr).
    \end{equation*}
    Therefore, combining \eqref{eq: Wiener Hopf duality result}, \eqref{eq: exp WH inclusion} and \eqref{eq: definition of edge Chern} yields 
    \begin{equation}
        \label{eq: duality on subalgebra}
        \langle\mathrm{Ch}_J^{\mathcal{E}_d},\partial_h(g)\rangle=\langle\mathrm{Ch}_J^{\mathcal{A}_{d-1}},\partial_h(g)\rangle=\langle\mathrm{Ch}_{J\cup \{1\}}^{\mathcal{A}_d},g\rangle\qquad\text{ for all }g\in \mathrm{ran}\bigl(K_0(\phi)\bigr)\subseteq K_0(\mathcal{A}_d). 
    \end{equation}
    To extend this equality to all $g\in K_0(\mathcal{A}_d)$, one needs to show that 
    \begin{equation}
        \label{eq: inclusion kernel exp}
        \mathrm{ker}(\partial_h)\subseteq \ker\bigl(\mathrm{Ch}_{J\cup \{1\}}^{\mathcal{A}_d}\bigr).
    \end{equation}
    Indeed if $g\in K_0(\mathcal{A}_d)$, then by \eqref{eq: exp WH inclusion}, there is $h\in K_0(\mathcal{A}_{d-1}\rtimes_{\id}\mathbb{R})$ with $\partial_h g=\partial_h\bigl(K_0(\phi)(h)\bigr)$. 
    Then $g_0\coloneqq g-K_0(\phi)(h)\in \ker(\partial_h)$ and $g=g_0+K_0(\phi)(h)$. 
    Hence \eqref{eq: inclusion kernel exp} and \eqref{eq: duality on subalgebra} guarantee that 
    \begin{equation*}
        \big\langle\mathrm{Ch}_J^{\mathcal{E}_d},\partial_h(g)\big\rangle=\big\langle\mathrm{Ch}_J^{\mathcal{E}_d},\partial_h\bigl(K_0(\phi)(h)\bigr)\big\rangle=\big\langle\mathrm{Ch}_{J\cup \{1\}}^{\mathcal{A}_d},K_0(\phi)(h)\big\rangle=\langle\mathrm{Ch}_{J\cup \{1\}}^{\mathcal{A}_d},g\rangle.
    \end{equation*}
    To prove \eqref{eq: inclusion kernel exp},
    note that the short exact sequence has a tensor product structure 
    \begin{equation*}
        0\rightarrow K\bigl(L^2(\mathbb{R})\bigr)\otimes \mathcal{A}_{d-1}\rightarrow\hat{\mathcal{A}}^h_1\otimes \mathcal{A}_{d-1}\xrightarrow{q_h=q_h^{(d=1)}\otimes \id}\mathcal{A}_1\otimes \mathcal{A}_{d-1}\rightarrow0,
    \end{equation*}
    where $q_h^{(d=1)}$ is the surjection in the $d=1$ version of this short exact sequence.  
    As $K_1(K(L^2(\mathbb{R})))=\{0\}$, the map $K_0(q_h^{(d=1)}):K_0(\hat{\mathcal{A}}_1^h)\rightarrow K_0(\mathcal{A}_1)$ is surjective, and this guarantees that
    \begin{equation}
        \label{eq: ker exp 1}
        \big\{[p_1\otimes p_2]_0\,:\,p_1\in P_\infty(\mathcal{A}_1), p_2\in P_\infty(\mathcal{A}_{d-1})\big\}\subseteq \mathrm{ran}(K_0(q_h))=\ker (\partial_h).    
    \end{equation}
    As $C(\mathbb{T}^1)$ and $ C(\mathbb{T}^{d-1})$ are nuclear unital $C^*$-algebras with torsion-free $K$-groups, it is part of the K\"unneth formula (see \cite{Scho}, also \cite[Theorem 23.1.2]{Bla}) that the map
    \begin{equation*}
        K_0\bigl(C(\mathbb{T}^1)\bigr)\otimes K_0\bigl(C(\mathbb{T}^{d-1})\bigr)\rightarrow K_0\bigl(C(\mathbb{T}^d)\bigr), 
        \qquad [p_1]_0\otimes [p_2]_0\mapsto [p_1\otimes p_2]_0
    \end{equation*}
    is an injective homomorphism.  
    In particular, if $[p_1]_0\in K_0(C(\mathbb{T}^1))\setminus\{0\}= K_0(\mathcal{A}_1)\setminus\{0\}$, then the subgroup $G$ of $K_0(\mathcal{A}_d)=K_0(C(\mathbb{T}^d))$
    generated by $\big\{[p_1\otimes p_2]_0\,:\,[p_2]_0\in K_0(\mathcal{A}_{d-1})\big\}$ has rank $\mathrm{rk}(K_0(\mathcal{A}_{d-1}))={2^{d-2}}$.  
    Moreover, by \eqref{eq: ker exp 1}, $G$ is actually a subgroup of $\ker(\partial_h)$. 
    But by \eqref{eq: exp WH inclusion}, 
    \begin{equation*}
    \partial_h:\mathbb{Z}^{2^{d-1}}\cong K_0(\mathcal{A}_d)\rightarrow K_1(\mathcal{E}_d)=K_1(\mathcal{A}_{d-1})\cong \mathbb{Z}^{2^{d-2}}
    \end{equation*}
    is a surjective group homomorphism. Thus $\mathrm{rk}(G)=\mathrm{rk}(\ker(\partial_h))$ and therefore, for $g\in \ker(\partial_h)$, there is $N\in \mathbb{Z}$ with $Ng\in G$ because $\mathbb{Z}^m$ is a free abelian group for all $m\in\mathbb{N}$.  \\
    Hence it suffices to check that $G\subseteq \ker \bigl(\mathrm{Ch}_{J\cup \{1\}}^{\mathcal{A}_d}\bigr)$ to prove \eqref{eq: inclusion kernel exp}. \\
    
    Now note that one can choose $p_1=(\mathbb{R}\ni k_1\mapsto \mathcal{G}_{k_1}^*P\mathcal{G}_{k_1})$ where $P\in K(L^2([0,1]))$ is any rank 1 projection. Indeed then $p_1\in C^1(\mathcal{A}_{1}^\mathcal{T})$ with $\mathcal{T}(p_1)=1\ne 0$. This shows that the pairing between $[p_1]_0$ and the $0$-cocycle  $\mathcal{T}$ on $C^1(\mathcal{A}_1^\mathcal{T})$ does not vanish, which establishes that $[p_1]_0\ne0$.  
    Now consider an orthogonal projection $p_2\in M_\infty(C^1(\mathcal{A}_{d-1}^\mathcal{T}))$ and $g=[p_1\otimes p_2]_0\in G$.  
    To show that $\langle\mathrm{Ch}_{J\cup \{1\}}^{\mathcal{A}_d},g\rangle=\mathrm{Ch}_{J\cup \{1\}}^{\mathcal{A}_d}(p_1\otimes p_2,...,p_1\otimes p_2)=0$, set $n=1+|J|$ and enumerate $ J\cup \{1\}=\{j_1,...j_n\}$. For $\sigma\in S_n$, there then is a unique $l\in \{1,...,n\}$ with $j_{\sigma(l)}=1$ and by construction, 
        \begin{align*}
        &\mathcal{T}\bigl(p_1\otimes p_2\nabla_{j_{\sigma(1)}}p_1\otimes p_2...\nabla_{j_{\sigma(n)}}p_1\otimes p_2\bigr)\\
        &=\int_{[0,1]^d}\mathrm{tr}_{L^2([0,1]^d)}\bigl(p_1\otimes p_2(k)(\nabla_{j_{\sigma(1)}}p_1\otimes p_2)(k)...(\nabla_{j_{\sigma(n)}}p_1\otimes p_2)(k)\bigr)dk\\&=
        \int_{[0,1]}\mathrm{tr}_{L^2([0,1])}\Bigl(p_1(k_1)\frac{\partial}{\partial k_1}p_1(k_1)\Bigr)dk_1\\&\;\;\;\;\cdot\!\int_{[0,1]^{d-1}}\mathrm{tr}_{L^2([0,1]^{d-1})}\Bigl(p_2(\bar k)\frac{\partial}{\partial k_{j_{\sigma(1)}}}p_2(\bar k)...\frac{\partial}{\partial k_{j_{\sigma(l-1)}}}p_2(\bar k)p_2(\bar k)\frac{\partial}{\partial k_{j_{\sigma(l+1)}}}p_2(\bar k)...\frac{\partial}{\partial k_{j_{\sigma(n)}}}p_2(\bar k)\Bigr)d\bar k.
        \end{align*}
    An explicit computation now shows that 
    \begin{equation*}
        \int_{[0,1]}\mathrm{tr}_{L^2([0,1])}\Bigl(p_1(k_1)\frac{\partial}{\partial k_1}p_1(k_1)\Bigr)dk_1=0
    \end{equation*}
    and thus indeed $\mathrm{Ch}^{\mathcal{A}_d}_{J\cup \{1\}}(p_1\otimes p_2,...,p_1\otimes p_2)=0$ by \eqref{eq: definition Chern cocycle}.
    This establishes \eqref{eq: inclusion kernel exp} and thus finishes the proof. 
\end{proof}
The following corollary follows from the proof of Theorem~\ref{th: duality of chern pairings}.
\begin{corollary}
    For all $d\in\mathbb{N}$, the exponential map $\partial_h:K_0(\mathcal{A}_d)\rightarrow K_1(\mathcal{E}_d)$ and the index map $\Ind_h:K_1(\mathcal{A}_d)\rightarrow K_0(\mathcal{E}_d)$ of the short exact sequence \eqref{eq: short exact halfspace} as well as the exponential map $\partial:K_0(\mathcal{A}_d\oplus\mathcal{A}_d)\rightarrow K_1(\mathcal{E}_d)$ and the index map $\Ind:K_1(\mathcal{A}_d\oplus\mathcal{A}_d)\rightarrow K_0(\mathcal{E}_d)$ of \eqref{eq: short exact bulk interface periodic} are surjective, but for $d\geq 2$, they are not injective. 
\end{corollary}
\begin{proof}
    \eqref{eq: exp WH inclusion} also works for $d=1$ with the convention $\mathcal{A}_0=\mathbb{C}$.   Since $\partial_{\WH}$ is an isomorphism, \eqref{eq: exp WH inclusion} implies that $\partial_h$ is surjective, which then also means that $\partial$ is surjective.  
    Applying the naturality of the index map to \eqref{diag: 1} also yields that $\Ind_{\WH}=\Ind_h\circ K_1(\phi)$ where the index map $\Ind_{\WH}$ of the Wiener-Hopf extension is also an isomorphism. Hence $\Ind_h$ and $\Ind$ are surjective as well.  
    Lastly, for $d\geq 2$, none of these maps can be injective due to the ranks of the $K$-groups that are involved (see Proposition~\ref{prop: properties of the bulk} and Remark~\ref{rem: edge algebra as compacts times bulk d-1}). 
\end{proof}

\section{Setup for photonic crystals}
\label{sec: setup}
To describe $2d$ photonic crystals, let us consider the $1$-parameter family of densely defined operators on $L^2(\mathbb{R}^2,\mathbb{C}^6)$ given by
\begin{equation}
    \label{eq: def perturbed Maxwell}
    H^{[2]}_\mathbb{I}(s)=\begin{pmatrix}
        0&-i\,\mathrm{rot}^{[2]}\\
        i\,\mathrm{rot}^{[2]}&0
    \end{pmatrix}+2\pi s\begin{pmatrix}
        0&E_3\\
        -E_3&0
    \end{pmatrix} \qquad \text{ for }s\in\mathbb{C}
\end{equation}
on its natural domain that makes it unitarily equivalent to a multiplication operator under the Fourier transform. 
Here 
\begin{equation*}
    \mathrm{rot}^{[2]}=\begin{pmatrix}
        0&0&\partial_2\\
        0&0&-\partial_1\\
        -\partial_2&\partial_1&0
    \end{pmatrix}\quad \text{ and }\quad E_3=\begin{pmatrix}
        0&-1&0\\
        1&0&0\\
        0&0&0
    \end{pmatrix}.
\end{equation*}
Then $H^{[2]}_\mathbb{I}(0)$ is the free Maxwell operator in spatial dimension $d=2$ and $H^{[2]}_\mathbb{I}(s)$ is a bounded regularization of $H^{[2]}_\mathbb{I}(0)$ which is self-adjoint on the same domain $D(H^{[2]}_\mathbb{I}(s))=D(H^{[2]}_\mathbb{I}(0))\subset L^2(\mathbb{R}^2,\mathbb{C}^6)$ for every $s\in\mathbb{R}$. 
Similarly, the free $3d$ Maxwell Hamiltonian is the self-adjoint operator 
\begin{equation*}
    H_\mathbb{I}^{[3]}=\begin{pmatrix}
        0&-i\,\mathrm{rot}^{[3]}\\
        i\,\mathrm{rot}^{[3]}&0
    \end{pmatrix}\quad \text{ with }\quad
    \mathrm{rot}^{[3]}=\begin{pmatrix}
        0&-\partial_3&\partial_2\\
        \partial_3&0&-\partial_1\\
        -\partial_2&\partial_1&0
    \end{pmatrix}
\end{equation*}
on $L^2(\mathbb{R}^3,\mathbb{C}^6)$ for which no regularization is considered, see the discussion in Section~\ref{sec: 3D photonic crystals}. 

\vspace{.2cm}

As summarized in the introduction, we will be interested in operators of the form
\begin{equation}
    \label{eq: definition of H_V}
    H^{[2]}_V(s)=V^{-\frac{1}{2}}H^{[2]}_\mathbb{I}(s)V^{-\frac{1}{2}}
    \quad \text{ respectively }\quad H_V^{[3]}=V^{-\frac{1}{2}}H_\mathbb{I}^{[3]}V^{-\frac{1}{2}}
\end{equation}
for multiplication operators $V$ on $L^2(\mathbb{R}^d,\mathbb{C}^6)$ with either $V\in M_6(L^\infty(\mathbb{T}^d))$ for bulk photonic crystals or $V\in M_6\bigl(L^\infty_{\ap}(\mathbb{R}\times \mathbb{T}^{d-1}))$, see \eqref{eq: definition L_ap}, for the interface and which satisfy the following assumption. 
\begin{assumption}
\label{as: assumptions on V}
$V$ is bounded, self-adjoint and block-diagonal of the form $V=\begin{pmatrix} \mu&0\\ 0&\epsilon \end{pmatrix}$ such that $V\geq c\mathbb{I}$ for a uniform  constant $c>0$. 
\end{assumption}
For such potentials $V$ and $s\in\mathbb{R}$, \eqref{eq: definition of H_V} defines a self-adjoint operator $H^{[d]}_V(s)$  with domain $D(H^{[d]}_V(s))=V^{\frac{1}{2}}D(H^{[d]}_\mathbb{I}(0))$. We will refer to $H^{[d]}_V(0)$ as the Maxwell Hamiltonian with material weights $V$.  
One can directly read off that $\mathbb{C}\ni s\mapsto H^{[d]}_V(s)$ is a self-adjoint holomorphic family of type A in the sense of Kato (\cite[Chapter VII]{Kat}).  
Moreover, the self-adjoint unitary
\begin{equation}
    \label{eq: chiral symmetry of Maxwell}
    J=\begin{pmatrix}
        \mathbb{I}_3&0\\
        0&-\mathbb{I}_3
    \end{pmatrix}
\end{equation}
has the property that both $JH^{[2]}_V(s)J=-H^{[2]}_V(s)$ and $JH_V^{[3]}J=-H_V^{[3]}$ for all $V$ that satisfy Assumption~\ref{as: assumptions on V} and $s\in\mathbb{R}$. One says that $J$ implements a chiral symmetry of $H^{[2]}_V(s)$ and of $H_V^{[3]}$. As a consequence, for any $s\in\mathbb{R}$, the spectra satisfy
\begin{equation*}
    \sigma\bigl(H^{[2]}_V(s)\bigr)=-\sigma\bigl(H^{[2]}_V(s)\bigr)\qquad \text{ and }\qquad \sigma\bigl(H_V^{[3]}\bigr)=-\sigma\bigl(H_V^{[3]}\bigr). 
\end{equation*}
As the Maxwell Hamiltonian and its perturbations are unbounded, they do not lie in the bulk algebra $M_6(\mathcal{A}_d)$ respectively the interface algebra $M_6(\hat{\mathcal{A}}_d)$. 
However, they are affiliated with these algebras in the sense of Woronowicz \cite{Wor1}. Appendix~\ref{app-Affiliated} gives a brief summary of this notion of affiliation with $C^*$-algebras and some of its properties. 
\begin{lemma}
    \label{lemma: Maxwell operators are affiliated}
    Suppose that $V$ satisfies Assumption~\ref{as: assumptions on V}. 
    \begin{enumerate}
    \item[(i)] If $V\in M_6(L^\infty(\mathbb{T}^2))$, then $H^{[2]}_V(s)$ is affiliated with $M_6(\mathcal{A}_2)$ for every $s\in\mathbb{R}$.  
    If $V\in M_6(L^\infty(\mathbb{T}^3))$, then $H_V^{[3]}$ is affiliated with $M_6(\mathcal{A}_3)$. 
    \item[(ii)] If $V\in M_6(L^\infty_{\ap}(\mathbb{R}\times \mathbb{T}^{1}))$, then $H^{[2]}_V(s)$ is affiliated with both $M_6(\hat{\mathcal{A}}_2)$ and $M_6(\mathcal{E}_2)$ for every $s\in\mathbb{R}$.  
    If $V\in M_6(L^\infty_{\ap}(\mathbb{R}\times \mathbb{T}^{2}))$, then $H_V^{[3]}$ is affiliated with both $M_6(\hat{\mathcal{A}}_3)$ and $M_6(\mathcal{E}_3)$.
    \end{enumerate}
\end{lemma}
One could prove this with Lemma \ref{lemma: Zak condition affiliation}, but we will take a more direct route using the Fourier transform here. 
\begin{proof}
    Let us use \cite[Lemma 2.6(iii)]{KSt} according to which for the first part of (i), it is enough to show that $(H^{[2]}_V(s)+i)^{-1}\in M_6\bigl(\mathcal{M}(\mathcal{A}_2)\bigr)$ and that $D_{M_6(\mathcal{A}_2)}(H^{[2]}_V(s))\coloneqq\{f\in M_6(\mathcal{A}_2): H^{[2]}_V(s)f\in M_6(\mathcal{A}_2)\}$ is a dense subset of $M_6(\mathcal{A}_2)$.      Let us begin by checking that the resolvent is a multiplier.  
    Firstly, with the unitary $L^2$ Fourier transform $\mathcal{F}$, one has $\mathcal{F}\mathcal{A}_2^t\mathcal{F}^*=C_0(\mathbb{R}^2)$ by Remark~\ref{rem: translationally invariant algebra}. One can then check that $\mathcal{F}(H^{[2]}_\mathbb{I}(s)+i)^{-1}\mathcal{F}^*$ is a multiplication operator that lies in 
    \begin{equation*}
        M_6\bigl(C_b(\mathbb{R}^2)\bigr)=M_6\bigl(\mathcal{M}(C_0(\mathbb{R}^2))\bigr)=M_6\bigl(\mathcal{M}(\mathcal{F}\mathcal{A}_2^t\mathcal{F}^*)\bigr)=\mathcal{F}M_6\bigl(\mathcal{M}(\mathcal{A}_2^t)\bigr)\mathcal{F}^*.
    \end{equation*}
    Hence $(H^{[2]}_\mathbb{I}(s)+i)^{-1}\in M_6\bigl(\mathcal{M}(\mathcal{A}_2^t)\bigr)$. Proposition~\ref{prop: inclusion of translationally invariant} and part (ii) of Proposition~\ref{prop: inclusion of bulk in interface} then guarantee that also $(H^{[2]}_\mathbb{I}(s)+i)^{-1}\in M_6\bigl(\mathcal{M}(\mathcal{A}_2)\bigr)\subseteq M_6\bigl(\mathcal{M}(\hat{\mathcal{A}}_2)\bigr)$.  
    To deal with $V\ne\mathbb{I}$, let us rewrite the resolvent as follows:
    \begin{align}
        (H^{[2]}_V(s)+i)^{-1}
        & =(V^{-\frac{1}{2}}H^{[2]}_\mathbb{I}(s)V^{-\frac{1}{2}}+i)^{-1}
        \nonumber
        \\
        &
        =V^{\frac{1}{2}}\bigl(H^{[2]}_\mathbb{I}(s)+i+i(V-\mathbb{I})\bigr)^{-1}V^{\frac{1}{2}}
        \nonumber
        \\
        & =V^{\frac{1}{2}}\bigl(\mathbb{I}+i(H^{[2]}_\mathbb{I}(s)+i)^{-1}(V-\mathbb{I})\bigr)^{-1}(H^{[2]}_\mathbb{I}(s)+i)^{-1}V^{\frac{1}{2}}.
        \label{eq: multiplicative expression for resolvent}
    \end{align}
    This expression for $(H^{[2]}_V(s)+i)^{-1}$ was already used in \cite[(4.23)]{Sjö}. 
    Now Lemma~\ref{lemma: V is multiplier} guarantees that if $V\in M_6(L^\infty(\mathbb{T}^2))$, then $V\in M_6\bigl(\mathcal{M}(\mathcal{A}_2)\bigr)$ and it was shown in the beginning of the proof that $(H^{[2]}_\mathbb{I}(s)+i)^{-1}\in M_6\bigl(\mathcal{M}(\mathcal{A}_2)\bigr)$. Hence the right hand side of \eqref{eq: multiplicative expression for resolvent} is a multiplier of $M_6(\mathcal{A}_2)$, which means that indeed $(H^{[2]}_V(s)+i)^{-1}\in M_6\bigl(\mathcal{M}(\mathcal{A}_2)\bigr)$. 

\vspace{.1cm}

    To show that $D_{M_6(\mathcal{A}_2)}(H^{[2]}_V(s))\subseteq M_6(\mathcal{A}_2)$ is dense, let us again start with the case $V=\mathbb{I}$. For a related result in a more general framework see for example \cite[Proposition 4.1]{KSt}, but for the concrete setting, one can also check this explicitly. Next
    $C^\infty_{\mbox{\rm\tiny c}}(\mathbb{R}^2\times\mathbb{T}^2)$ is dense in $C_{\mbox{\rm\tiny c}}(\mathbb{R}^2,C(\mathbb{T}^2))$ in $L^1$-norm and thus it is also dense in $\mathcal{A}_2$ in the crossed product norm. 
    Recall the evaluation representation $\pi_0$ of $\mathcal{A}_2$ from Proposition~\ref{prop: bulk evaluation reps}. If $f\in C^\infty_{\mbox{\rm\tiny c}}(\mathbb{R}^2\times\mathbb{T}^2)$, then 
    \begin{equation}
        \label{eq: derivative bulk rep}
        \partial_{x_j}\pi_0(f)\psi(x)=\partial_{x_j}\int_{\mathbb{R}^2}f(x-s, [x])\psi(s)ds=\int_{\mathbb{R}^2}\tilde{f}(x-s,[x])\psi(s)ds=\pi_0(\tilde{f})\psi(x),
    \end{equation}
    where $\tilde{f}\in C_{\mbox{\rm\tiny c}}^\infty(\mathbb{R}^2\times\mathbb{T}^2)$.  
    Now if $g\in M_6(C^\infty_{\mbox{\rm\tiny c}}(\mathbb{R}^2\times \mathbb{T}^2))$, then the components of $H^{[2]}_\mathbb{I}(s)\pi_0(g)$ involve derivative expressions like \eqref{eq: derivative bulk rep} and thus this establishes that $H^{[2]}_\mathbb{I}(s)\pi _0(g)\in M_6(\mathcal{A}_2)$. 
    Therefore, $D_{M_6(\mathcal{A}_2)}(H^{[2]}_\mathbb{I}(s))$ contains $M_6(C^\infty_{\mbox{\rm\tiny c}}(\mathbb{R}^2\times \mathbb{T}^2))$ which is dense in $M_6(\mathcal{A}_2)$.  

\vspace{.1cm}
    
    Lastly for $V\ne \mathbb{I}$, note that $V^{\frac{1}{2}}D_{M_6(\mathcal{A}_2)}(H^{[2]}_\mathbb{I}(s))\subseteq D_{M_6(\mathcal{A}_2)}(H^{[2]}_V(s))$ because $V^{\pm\frac{1}{2}}$ is an invertible multiplier of $M_6(\mathcal{A}_2)$. But this means that $D_{M_6(\mathcal{A}_2)}(H^{[2]}_V(s))$ is dense in $M_6(\mathcal{A}_2)$ because $D_{M_6(\mathcal{A}_2)}(H^{[2]}_\mathbb{I}(s))$ is.  
    For the $3d$ case, one can use a similar explicit Fourier transform computation to check that $\mathcal{F}(H_\mathbb{I}^{[3]}+i)^{-1}\mathcal{F}^*$ lies in $\mathcal{F}M_6(\mathcal{M}(\mathcal{A}_3^t))\mathcal{F}^*$ and the same argument to check the density of the domain $D_{M_6(\mathcal{A}_3)}(H_V^{[3]})$.

\vspace{.1cm}
    
    The proof of (ii) is analogous after noting that for $V\in M_6\bigl( L^\infty_{\ap}(\mathbb{R}\times \mathbb{T}^{d-1})\bigr)$, Lemma~\ref{lemma: V is multiplier} guarantees that $V$ is a multiplier of the interface algebra $M_6(\hat{\mathcal{A}}_d)$ and the edge algebra $M_6(\mathcal{E}_d)$. 
    One also has $\mathcal{M}(\hat{\mathcal{A}}_d)\subseteq \mathcal{M}(\mathcal{E}_d)$ since both $C^*$-algebras are faithfully and non-degenerately represented on $L^2(\mathbb{R}^d)$ by $\hat{\pi}_{(0,0)}$ and thus if $x\in \mathcal{M}(\hat{\mathcal{A}}_d)\subseteq B(L^2(\mathbb{R}^d))$ and $f\in \mathcal{E}_d\subseteq \hat{\mathcal{A}}_d$, then $xf\in\hat{\mathcal{A}}_d$ and $q(xf)=q(x)q(f)=0$ since $q(f)=0$. But by exactness of \eqref{eq: short exact bulk interface periodic}, that means $xf\in \mathcal{E}_d$.   
    This then yields that the relevant resolvents are also multipliers of the edge algebra. 
\end{proof}
Recall the surjection $q:\hat{\mathcal{A}}_d\rightarrow \mathcal{A}_d\oplus\mathcal{A}_d$ from the short exact sequence \eqref{eq: short exact bulk interface periodic}. As summarized in Proposition~\ref{prop: facts affiliated}, it has an extension to affiliated self-adjoint operators  also denoted by $q$. 
\begin{lemma}
    \label{lemma: q(H_V^{[d]})}
    Suppose $V\in M_6\bigl(L^\infty_{\ap}(\mathbb{R}\times \mathbb{T }^{d-1})\bigr)$ satisfies Assumption~\ref{as: assumptions on V} and set $(V_+,V_-)\coloneqq q(V)\in M_6\bigl(L^\infty(\mathbb{T}^d)\bigr)\oplus M_6\bigl(L^\infty(\mathbb{T}^d)\bigr)$.  
    If $d=2$, then $q\bigl(H^{[2]}_V(s)\bigr)=\bigl(H^{[2]}_{V_+}(s), H^{[2]}_{V_-}(s)\bigr)$ for every $s\in\mathbb{R}$.  
    If $d=3$, then $q\bigl(H_V^{[3]}\bigr)=\bigl(H_{V_+}^{[3]}, H_{V_-}^{[3]}\bigr)$.
\end{lemma}
Hence $q$ maps the interface Maxwell Hamiltonian to the direct sum of the two associated bulk Maxwell Hamiltonians. 
\begin{proof}
    We will deal with the $2d$ case; the $3d$ case is analogous. 
    Since a self-adjoint operator on $L^2(\mathbb{R}^2,\mathbb{C}^6)$ is determined by its resolvent and part (ii) of Proposition~\ref{prop: facts affiliated} guarantees that $q\bigl((H^{[2]}_V(s)+i)^{-1}\bigr)=\bigl(q(H^{[2]}_V(s))+i\bigr)^{-1}$,  it suffices to prove
    \begin{equation*}
        q\bigl((H^{[2]}_V(s)+i)^{-1}\bigr)=\bigl((H^{[2]}_{V_+}(s)+i)^{-1},(H^{[2]}_{V_-}(s)+i)^{-1}\bigr).
    \end{equation*}
    Note that by Lemma~\ref{lemma: Maxwell operators are affiliated}, $H^{[2]}_\mathbb{I}(s)$ is affiliated with $M_6(\mathcal{A}_2)$ and thus $(H^{[2]}_\mathbb{I}(s)+i)^{-1}\in M_6\bigl(\mathcal{M}(\mathcal{A}_2)\bigr)$. 
    But then $q\bigl((H^{[2]}_\mathbb{I}(s)+i)^{-1}\bigr)=\bigl((H^{[2]}_\mathbb{I}(s)+i)^{-1}, (H^{[2]}_\mathbb{I}(s)+i)^{-1}\bigr)$ due to part (iii) of Proposition~\ref{prop: short exact sequence bulk boundary}.  
    One can now combine this with \eqref{eq: multiplicative expression for resolvent} to obtain
        \begin{align*}
            q\bigl((H^{[2]}_V(s)+i)^{-1}\bigr)&=q\Bigl(V^{\frac{1}{2}}\bigl(\mathbb{I}+i(H^{[2]}_\mathbb{I}(s)+i)^{-1}(V-\mathbb{I})\bigr)^{-1}(H^{[2]}_\mathbb{I}(s)+i)^{-1}V^{\frac{1}{2}}\Bigr)\\
            &=(q(V))^{\frac{1}{2}}\bigl(\mathbb{I}+iq((H^{[2]}_\mathbb{I}(s)+i)^{-1})(q(V)-\mathbb{I})\bigr)^{-1}q((H^{[2]}_\mathbb{I}(s)+i)^{-1})(q(V))^{\frac{1}{2}}\\
            &=\Bigl(V^{\frac{1}{2}}_+\bigl(\mathbb{I}+i(H^{[2]}_\mathbb{I}(s)+i)^{-1}(V_+-\mathbb{I})\bigr)^{-1}(H^{[2]}_\mathbb{I}(s)+i)^{-1}V_+^{\frac{1}{2}},\\ 
            &\;\;\;\;\;\;\;V_-^{\frac{1}{2}}\bigl(\mathbb{I}+i(H^{[2]}_\mathbb{I}(s)+i)^{-1}(V_--\mathbb{I})\bigr)^{-1}(H^{[2]}_\mathbb{I}(s)+i)^{-1}V_-^{\frac{1}{2}}\Bigr)\\
            &=\bigl((H^{[2]}_{V_+}(s)+i)^{-1}, (H^{[2]}_{V_-}(s)+i)^{-1}\bigr).
        \end{align*}
    This uses that on the multiplier algebras, $q:M_6\bigl(\mathcal{M}(\hat{\mathcal{A}}_2)\bigr)\rightarrow M_6\bigl(\mathcal{M}(\mathcal{A}_2\oplus\mathcal{A}_2)\bigr)$ is a unital *-homomorphism and that $V\in M_6\bigl(\mathcal{M}(\hat{\mathcal{A}}_2)\bigr)$ by Lemma~\ref{lemma: V is multiplier}.  
    This finishes the proof. 
\end{proof}

\section{Bulk-interface correspondence for $2d$ photonic crystals}
\label{sec: 2D photonic crystals}
Now  the main result about the bulk-interface correspondence for 2-dimensional photonic crystals can be formulated.
\begin{theorem}
    \label{th: bulk interface correspondence for Maxwell}
     Suppose that $V\in M_6\bigl(L^\infty_{\ap}(\mathbb{R}\times \mathbb{T}^{1})\bigr)$  satisfies Assumption~\ref{as: assumptions on V}. Set $(V_+,V_-)\coloneqq q(V)$ as in  Lemma~\ref{lemma: q(V)}, and recall the exponential map $\partial:K_0(\mathcal{A}_2)\oplus K_0(\mathcal{A}_2)\rightarrow K_1(\mathcal{E}_2)$ associated with the short exact sequence \eqref{eq: short exact bulk interface periodic} and $\partial_h:K_0(\mathcal{A}_2)\rightarrow K_1(\mathcal{E}_2)$ of \eqref{eq: short exact halfspace}. 
     \begin{enumerate}
         \item[(i)] Suppose that there is $\omega\ne0$ such that $\omega\in \rho\bigl(H^{[2]}_{V_+}(0)\bigr)\cap\rho\bigl(H^{[2]}_{V_-}(0)\bigr)$ is in the joint resolvent set.  
         Then there is an $S_\omega >0$ such that the following holds. 
         \begin{enumerate}
             \item[(a)] There are $\omega_-<\omega<\omega_+$ such that $(\omega_-,\omega_+)\subseteq \rho\bigl(H^{[2]}_{V_+}(s)\bigr)\cap\rho\bigl(H^{[2]}_{V_-}(s)\bigr)$ for all $s\in (-S_\omega,S_\omega)$.
             \item[(b)] Pick $\theta_\omega\in C(\mathbb{R}, \mathbb{R})$ such that $\theta_\omega(t)=0$ for $t\leq\omega_-$ and $\theta_\omega(t)=1$ for $t\geq\omega_+$.  
         Then for each $s\in (-S_\omega,S_\omega)$, the operator $e^{2\pi i\theta_\omega(H^{[2]}_V(s))}$ is a unitary element of $ M_6\bigl(\mathcal{E}^\sim_2 \bigr)$ and the $K_1$-class
         \begin{equation*}
             \bigl[E_\omega(H^{[2]}_V(s))\bigr]_1\coloneqq\bigl[e^{2\pi i\theta_\omega(H^{[2]}_V(s))}\bigr]_1\in K_1(\mathcal{E}_2)
         \end{equation*}
         is independent of the choice of $\theta_\omega$. 
         
         \item[(c)] For all $s\in (-S_\omega ,S_\omega)$,
         \begin{equation*}
             \bigl[E_\omega(H^{[2]}_V(s))\bigr]_1=\bigl[E_\omega(H^{[2]}_V(0))\bigr]_1.
         \end{equation*}
         We will call $\bigl[E_\omega(H^{[2]}_V(0))\bigr]_1$ the edge  invariant of the Maxwell Hamiltonian $H^{[2]}_V(0)$ associated with the bulk gap $\omega$.  
         The integer $\#_{\omega} \coloneqq \big\langle\mathrm{Ch}_{\{2\}}^{\mathcal{E}_2},[E_\omega(H^{[2]}_V(0))]_1\big\rangle$ will be called the number of edge  modes in the bulk gap $\omega$. \end{enumerate}
         
         \item[(ii)] Suppose there is $\omega>0$ such that $\omega\in \rho\bigl(H^{[2]}_{V_+}(0)\bigr)\cap\rho\bigl(H^{[2]}_{V_-}(0)\bigr)$ and let $S_\omega >0$ be as in (i).  
         Then for every $s\in (-S_\omega, S_\omega)\setminus\{0\}$, the operators $P_{(0,\omega)}(H^{[2]}_{V_\pm}(s))$ are orthogonal projections in $M_6(\mathcal{A}_2)$ and
         \begin{align*}
             \big[E_\omega (H^{[2]}_V(0))\big]_1
              &=\partial\bigl([P_{(0,\omega)}(H^{[2]}_{V_+}(s))]_0,[P_{(0,\omega)}(H^{[2]}_{V_-}(s))]_0\bigr)\\
             &=\partial_h\bigl([P_{(0,\omega)}(H^{[2]}_{V_+}(s))]_0-[P_{(0,\omega)}(H^{[2]}_{V_-}(s))]_0\bigr).
         \end{align*}
 The number of edge modes $\#_{\omega}$ is determined by
         \begin{align}
             \#_{\omega}=
             \big\langle\mathrm{Ch}^{\mathcal{A}_2}_{\{2,1\}}, \bigl[P_{(0,\omega)}(H^{[2]}_{V_+}(s))\bigr]_0\big\rangle
             \;\; -\big\langle\mathrm{Ch}^{\mathcal{A}_2}_{\{2,1\}}, \bigl[P_{(0,\omega)}(H^{[2]}_{V_-}(s))\bigr]_0\big\rangle.
            \label{eq: edge mode formula 1}
         \end{align}
         \item[(iii)] Suppose that there exist $0<\omega_1<\omega_2$ such that $\omega_1,\omega_2\in \rho(H^{[2]}_{V_+}(0))\cap\rho(H^{[2]}_{V_-}(0))$.  Then $P_{(\omega_1,\omega_2)}(H^{[2]}_{V_\pm}(0))\in M_6(\mathcal{A}_2)$ and 
         \begin{equation*}
             \partial\bigl([P_{(\omega_1,\omega_2)}(H^{[2]}_{V_+}(0))]_0,[P_{(\omega_1,\omega_2)}(H^{[2]}_{V_-}(0))]_0\bigr)=\bigl[E_{\omega_2}(H^{[2]}_V(0))\bigr]_1-\bigl[E_{\omega_1}(H^{[2]}_V(0))\bigr]_1.
         \end{equation*}
         Therefore
         \begin{equation}
            \label{eq: edge mode formula 2}
             \#_{\omega_2}-\#_{\omega_1}=\big\langle\mathrm{Ch}^{\mathcal{A}_2}_{\{2,1\}}, [P_{(\omega_1,\omega_2)}(H^{[2]}_{V_+}(0))]_0\big\rangle-\big\langle\mathrm{Ch}^{\mathcal{A}_2}_{\{2,1\}}, [P_{(\omega_1,\omega_2)}(H^{[2]}_{V_-}(0))]_0\big\rangle.
         \end{equation}
     \end{enumerate}
\end{theorem}
Item (i)(a) first establishes that if the unperturbed bulk Maxwell Hamiltonians $H^{[2]}_{V_\pm}(0)$ have a common gap, then this remains open for sufficiently small perturbation parameter $s\ne 0$. 
For each such $s$, item (i)(b) then defines the edge invariant of the interface Hamiltonian $H^{[2]}_V(s)$ in the bulk gap. This is analogous to how the boundary invariants are defined for tight-binding models (see for example \cite[Section 5]{PS}). However, here, the claim that the unitary $e^{2\pi i\theta_\omega (H^{[2]}_V(s))}$ lies in the unitization of the edge algebra is more subtle. Item (i)(c) then shows that for sufficiently small $s$, the edge  invariant is independent of $s$, which, in particular, means that one can use the perturbed Maxwell Hamiltonians to compute the edge  invariant of the unperturbed ones.  Then the $K_1$-class $\bigl[E_\omega(H^{[2]}_V(0))\bigr]_1$ is paired with the Chern 1-cocycles $\mathrm{Ch}_{\{2\}}^{\mathcal{E}_2}$ as in \eqref{eq: winding number pairing} to obtain the numerical invariant $\#_{\omega}\in\mathbb{Z}$, which is interpreted as the number of edge  modes parallel to the interface in analogy to the tight-binding situation for the integer quantum Hall effect (see \cite[Example 5.3.3]{PS}).

\vspace{.2cm}

Item (ii) then establishes a bulk-interface correspondence. On the level of $K$-theory, it shows that the edge  invariant  $[E_\omega(H^{[2]}_V(0))]_1$ of the unperturbed Maxwell Hamiltonian is determined by the $K_0$-classes of suitable orthogonal projections in the bulk algebra through the exponential map of the short exact sequence \eqref{eq: short exact bulk interface periodic}. This is subtle for the Maxwell Hamiltonians as the natural candidates for these projections typically do not lie in the bulk algebra $M_6(\mathcal{A}_2)$ or its unitization.  Indeed, as $V_\pm\in M_6(L^\infty(\mathbb{T}^2))$, the Bloch-Floquet transform of the bulk Hamiltonians $H^{[2]}_{V_\pm}(s)$ admits a direct integral decomposition 
\begin{equation*}
    \mathcal{B}H^{[2]}_{V_\pm}(s)\mathcal{B}^*=\int_{\mathbb{T}^2}^\oplus H^{[2],k}_{V_\pm}(s)dk
\end{equation*}
and thus by Proposition~\ref{prop: Bloch-Floquet rep}, $P_{(-\omega,\omega)}(H^{[2]}_{V_\pm}(s))\in M_6(\mathcal{A}_2)$ if and only if 
\begin{equation*}
    \big(\mathbb{T}^2\ni k\mapsto P_{(-\omega,\omega)}(H^{[2],k}_{V_\pm}(s))\big)\in C\bigl(\mathbb{T}^2,K(L^2([0,1]^2,\mathbb{C}^6))\bigr).
\end{equation*}
Now one can check explicitly (analogously to \cite{dNL1} where this is done for a version of the Bloch-Floquet transform called the Zak transform) that for every $k\in \mathbb{T}^2$, $\ker(H^{[2],k}_{V_\pm}(s))$ is infinite dimensional. But then $P_{(-\omega,\omega)}(H^{[2],k}_{V_\pm}(s))$ is not compact for any $k$. 

\vspace{.2cm}

The natural first idea to fix this is to just subtract the kernel and consider $P_{(-\omega,\omega)}(H^{[2]}_{V_\pm}(0))-P_{\{0\}}(H^{[2]}_{V_\pm}(0))$ or $P_{(0,\omega)}(H_{V_\pm}^{[2]}(0))$ instead. However, \cite{dNL3} already noted that this creates a discontinuity at $k=0$, namely neither $k\mapsto P_{(-\omega,\omega)}(H^{[2],k}_{V_\pm}(0))-P_{\{0\}}(H^{[2],k}_{V_\pm}(0))$ nor $k\mapsto P_{(0,\omega)}(H^{[2],k}_{V_\pm}(0))$ lie in $C(\mathbb{T}^2, K(L^2([0,1]^2,\mathbb{C}^6)))$.  
The main point of considering the regularization of the Maxwell Hamiltonian \eqref{eq: def perturbed Maxwell} is that for $s\in (-S_\omega,S_\omega)\setminus\{0\}$, the orthogonal projections $P_{(-\omega,\omega)}(H^{[2]}_{V_\pm}(s))-P_{\{0\}}(H^{[2]}_{V_\pm}(s))$ and also $P_{(0,\omega)}(H^{[2]}_{V_\pm}(s))$ now do lie in the bulk algebra and can therefore be used as representatives of $K_0$-classes. 
Applying the result on the duality of Chern pairings, Theorem~\ref{th: duality of chern pairings}, to this $K$-theoretic bulk-interface correspondence then yields an expression for how the number of edge  modes $\#_{\omega}$ is determined by the Chern number of these bulk $K_0$-classes. 

\vspace{.2cm}

Lastly (iii) states that if there are two positive bulk gaps $0<\omega_1<\omega_2$, then the $K_0$-classes of the orthogonal projections $P_{(\omega_1,\omega_2)}(H^{[2]}_{V_\pm}(0))$ onto the bands of $H^{[2]}_{V_\pm}(0)$ between these two gaps determine the difference between the edge  invariants $\bigl[E_{\omega_1}(H^{[2]}_V(0))\bigr]_1$ and $\bigl[E_{\omega_2}(H^{[2]}_V(0))\bigr]_1$. Note that since $0\notin(\omega_1,\omega_2)$, the spectral projections $P_{(\omega_1,\omega_2)}(H^{[2]}_{V_\pm}(0))$ of the unperturbed Maxwell Hamiltonian already lie in the bulk algebra and can directly be used to represent $K_0$-classes.  The regularization \eqref{eq: definition of H_V} of the Maxwell Hamiltonian is only needed to define the topological invariant of the lowest bulk band. 

\vspace{.2cm}

Theorem~\ref{th: bulk interface correspondence for Maxwell} confirms the seminal result of Haldane and Raghu \cite{HR}.  If the topological invariant of the lowest band is defined suitably, one recovers, in particular, the formula for the number of edge modes given in \cite{HR}, and stated in \eqref{eq-2dIDIntro} in the introduction.
\begin{corollary}[Haldane's and Raghu's formula for the number of edge modes]
    \label{cor: Haldane formula}
    Suppose $V\in M_6(L^\infty_{\ap}(\mathbb{R}\times \mathbb{T}^1))$ satisfies Assumption~\ref{as: assumptions on V} and set $(V_+,V_-)\coloneqq q(V)$. Moreover, suppose that $0<\omega_1<\omega_2<...$ and $\omega_n\in \rho(H^{[2]}_{V_+}(0))\cap \rho (H^{[2]}_{V_-}(0))$ for all $n$ and let $S_{\omega_1}>0$ be as in part (i) of Theorem~\ref{th: bulk interface correspondence for Maxwell}. 
    Pick $s\in (-S_{\omega_1},S_{\omega_1})\setminus\{0\}$ to define
    \begin{align*}
\delta    \mathrm{Ch}_0\coloneqq  \big\langle\mathrm{Ch}^{\mathcal{A}_2}_{\{2,1\}}, \bigl[P_{(0,\omega_1)}(H^{[2]}_{V_+}(s))\bigr]_0\big\rangle -\big\langle\mathrm{Ch}^{\mathcal{A}_2}_{\{2,1\}}, \bigl[P_{(0,\omega_1)}(H^{[2]}_{V_-}(s))\bigr]_0\big\rangle\in\mathbb{Z}
    \end{align*} 
    and for $n\geq 1$, set 
    \begin{equation*}
\delta \mathrm{Ch}_n\coloneqq \big\langle\mathrm{Ch}^{\mathcal{A}_2}_{\{2,1\}}, [P_{(\omega_{n},\omega_{n+1})}(H^{[2]}_{V_+}(0))]_0\big\rangle-\big\langle\mathrm{Ch}^{\mathcal{A}_2}_{\{2,1\}}, [P_{(\omega_n,\omega_{n+1})}(H^{[2]}_{V_-}(0))]_0\big\rangle\in \mathbb{Z}.
    \end{equation*}
    Then the number of edge modes of the unperturbed interface Maxwell Hamiltonian $H^{[2]}_V(0)$ in the bulk gap $\omega_N$ is given by 
    \begin{equation*}
    \#_{\omega_N}=\sum_{n=0}^{N-1}\delta\mathrm{Ch}_n  \qquad \text{ for every } N\geq 1. 
    \end{equation*}
\end{corollary}
Let us stress here that just naively constructing the projection onto the lowest band using functional calculus of the unperturbed Maxwell Hamiltonian alone would not work in the present framework, as neither $P_{(-\omega_1,\omega_1)}(H^{[2]}_{V_\pm}(0))$ nor $P_{[0,\omega_1)}(H^{[2]}_{V_\pm}(0))$ nor $P_{(0,\omega_1)}(H^{[2]}_{V_\pm}(0))$ lie in the bulk algebra $M_6(\mathcal{A}_2)$ (see the discussion following Theorem~\ref{th: bulk interface correspondence for Maxwell}).  

\vspace{.2cm}

To obtain the Chern numbers and the numbers of edge modes in Theorem~\ref{th: bulk interface correspondence for Maxwell}, one pairs suitable elements of $K_0(\mathcal{A}_2)$ or of $K_1(\mathcal{E}_2)$ with the Chern character $\mathrm{Ch}_{\{2,1\}}^{\mathcal{A}_2}$ or $\mathrm{Ch}_{\{2\}}^{\mathcal{E}_2}$ defined in Section~\ref{sec: duality of Chern}. An orthogonal projection $p\in M_\infty(\mathcal{A}_2)$ need not necessarily lie in the domain $M_\infty(C^1(\mathcal{A}_2^\mathcal{T}))$ of $\mathrm{Ch}_{\{2,1\}}^{\mathcal{A}_2}$. However, as explained in Section~\ref{sec: duality of Chern}, there is an orthogonal projection $p'\in M_\infty(C^1(\mathcal{A}_2^\mathcal{T}))$ with $[p]_0=[p']_0$ under the isomorphism $K_0(\mathcal{A}_2)\cong K_0\bigl(C^1(\mathcal{A}_2^{\mathcal{T}})\bigr)$ and the pairing $\langle\mathrm{Ch}_{\{2,1\}}, [p]_0\rangle$ is then evaluated by plugging $p'$ into \eqref{eq: chern number pairing}. An analogous statement holds for the pairing of $\mathrm{Ch}_{\{2\}}^{\mathcal{E}_2}$ with $K_1(\mathcal{E}_2)$. 

\vspace{.2cm}

To actually compute the pairings appearing in Theorem~\ref{th: bulk interface correspondence for Maxwell}, it is nevertheless of interest whether the representatives of the $K_0$ and $K_1$-classes constructed from the Maxwell Hamiltonian automatically lie in the domain of the relevant Chern characters. 
\begin{proposition}
    \label{prop: representatives in differentiabl subalgebra}
    Consider the setting of Theorem~\ref{th: bulk interface correspondence for Maxwell}. 
    \begin{enumerate}
        \item[(i)] Suppose $0<\omega_-<\omega<\omega_+$ such that $(\omega_-,\omega_+)\subseteq \rho(H^{[2]}_{V_+}(s))\cap\rho(H^{[2]}_{V_-}(s))$ for all $s\in (-S_\omega,S_\omega)$. Pick $\tilde\omega_-\in (\omega_-,\omega)$, $\tilde\omega_+\in (\omega,\omega_+)$ as well as $\theta_\omega\in C^2(\mathbb{R},\mathbb{R})$ with $\theta_\omega(t)=0$ for $t\leq \tilde\omega_-$ and $\theta_\omega(t)=1$ for $t\geq \tilde\omega_+$.  
        Then $u_{\omega,s}-\mathbb{I}\coloneqq e^{2\pi i\theta_\omega(H^{[2]}_V(s))}-\mathbb{I}\in M_6(C^1(\mathcal{E}_{2}^{\hat{\mathcal{T}}}))$ and thus $u_{\omega,s}$ can be plugged into \eqref{eq: winding number pairing} to compute $\#_{\omega}=\bigl\langle\mathrm{Ch}_{\{2\}}^{\mathcal{E}_2},\bigl[u_{\omega,s}\bigr]_1\bigr\rangle$ for every $s\in (-S_\omega,S_\omega)$.
        \item[(ii)] Suppose $\omega>0$ satisfies $\omega\in \rho\bigl(H^{[2]}_{V_+}(0)\bigr)\cap\rho\bigl(H^{[2]}_{V_-}(0)\bigr)$ with the corresponding $S_\omega >0$ as in Theorem~\ref{th: bulk interface correspondence for Maxwell}. 
        Then 
        \begin{equation*}
        P_{(0,\omega)}\bigl(H^{[2]}_{V_\pm}(s)\bigr)\in M_6\bigl(C^1(\mathcal{A}_2^\mathcal{T})\bigr)
        \end{equation*}
        for every $s\in (-S_\omega,S_\omega)\setminus\{0\}$
        and thus $P_{(0,\omega)}(H^{[2]}_{V_\pm}(s))$ can be plugged into \eqref{eq: chern number pairing} to compute $\bigl\langle\mathrm{Ch}_{\{2,1\}}^{\mathcal{A}_2}, [P_{(0,\omega)}(H^{[2]}_{V_\pm}(s))]_0\bigr\rangle$. 
        \item[(iii)] Suppose that there are $0<\omega_1<\omega_2$ such that $\omega_1,\omega_2\in \rho(H^{[2]}_{V_+}(0))\cap\rho(H^{[2]}_{V_-}(0))$.  
        Then 
        \begin{equation*}
        P_{(\omega_1,\omega_2)}(H^{[2]}_{V_\pm}(0))\in M_6\bigl(C^1(\mathcal{A}_2^\mathcal{T})\bigr)
        \end{equation*}
        and thus $P_{(\omega_1,\omega_2)}(H^{[2]}_{V_\pm}(0))$ can be plugged into \eqref{eq: chern number pairing} to compute $\bigl\langle\mathrm{Ch}_{\{2,1\}}^{\mathcal{A}_2}, [P_{(\omega_1,\omega_2)}(H^{[2]}_{V_\pm}(0))]_0\bigr\rangle$. 
    \end{enumerate}
 \end{proposition}
Lemma III.10 in \cite{dNL3} contains a version of (iii) for the $3d$ Maxwell operator and one can prove the $2d$ case in the same way.  
\subsection{Proof of Theorem~\ref{th: bulk interface correspondence for Maxwell} and Proposition~\ref{prop: representatives in differentiabl subalgebra}}
\label{sec: proof of bulk interface}

As usual for $K$-theoretic bulk-interface correspondence results, the central part of Theorem~\ref{th: bulk interface correspondence for Maxwell} is an equality between $K$-classes whose representatives are constructed from the Maxwell Hamiltonians. This equality involves the exponential map of $K$-theory associated with the short exact sequence \eqref{eq: short exact bulk interface periodic} and therefore, the main obstacle in the proof of Theorem~\ref{th: bulk interface correspondence for Maxwell} is to guarantee that these representatives actually lie in the relevant algebras and not just in their respective multiplier algebras. As explained in the discussion following Theorem~\ref{th: bulk interface correspondence for Maxwell}, this is a subtle point for the Maxwell Hamiltonians. 
The next lemma shows that considering the perturbed Maxwell Hamiltonian $H^{[2]}_\mathbb{I}(s)$ for $s\in \mathbb{R}\setminus\{0\}$ is helpful in this regard. 
\begin{lemma}
    \label{lemma: properties of H_I}
    Consider the perturbed Maxwell Hamiltonian $H^{[2]}_\mathbb{I}(s)$ from \eqref{eq: def perturbed Maxwell}. 
    \begin{enumerate}
        \item[(i)] For $s\in\mathbb{R}$, one has $\sigma\bigl(H^{[2]}_\mathbb{I}(s)\bigr)=(-\infty,-2\pi|s|]\cup\{0\}\cup[2\pi|s|,\infty)$.  Hence, for $s\ne0$, the kernel of $H^{[2]}_\mathbb{I}(s)$ is isolated from the rest of the spectrum.
        \item[(ii)] If $f\in C_0(\mathbb{R}\setminus\{0\})$, then $f\bigl(H^{[2]}_\mathbb{I}(s)\bigr)\in M_6(\mathcal{A}_2^t)\subseteq M_6(\mathcal{A}_2)\subseteq M_6(\hat{\mathcal{A}}_2)$ for all $s\in\mathbb{R}$. 
    \end{enumerate}
\end{lemma}
\begin{proof}
    If $\mathcal{F}$ denotes the $L^2$-Fourier transform, then one can read off from \eqref{eq: def perturbed Maxwell} that $\mathcal{F}H^{[2]}_\mathbb{I}(s)\mathcal{F}^*$ is the multiplication operator by the function 
    \begin{equation*}
        \mathbb{R}^2\ni (k_1,k_2)\mapsto M_s(k)=2\pi\begin{pmatrix}
            0&0&0&0&-s&k_2\\
            0&0&0&s&0&-k_1\\
            0&0&0&-k_2&k_1&0\\
            0&s&-k_2&0&0&0\\
            -s&0&k_1&0&0&0\\
            k_2&-k_1&0&0&0&0
        \end{pmatrix}
    \end{equation*}
    and an explicit computation shows that $\sigma\bigl(M_s(k)\bigr)=\bigl\{\pm 2\pi\sqrt{k_1^2+k_2^2+s^2},0\bigr\}$. This is (i). 

\vspace{.1cm}

    For (ii), first note that for $s\in\mathbb{R}$ and $C>0$, $\mathcal{F}\bigl(H^{[2]}_\mathbb{I}(s)+Ci\bigr)^{-1}\mathcal{F}^*+\mathcal{F}\bigl(H^{[2]}_\mathbb{I}(s)-Ci\bigl)^{-1}\mathcal{F}^*$ is the multiplication operator by $k\mapsto (M_s(k)+Ci)^{-1}+(M_s(k)-Ci)^{-1}$ and one can explicitly check that this function lies in $M_6(C_0(\mathbb{R}^2))=M_6(\mathcal{F}\mathcal{A}_2^t\mathcal{F}^*)$.  
    But by Remark~\ref{rem: translationally invariant algebra}, Proposition~\ref{prop: inclusion of translationally invariant} and Proposition~\ref{prop: inclusion of bulk in interface}, this shows that
    \begin{equation}
        \label{eq: free Maxwell claim1}
        \bigl(H^{[2]}_\mathbb{I}(s)+Ci\bigr)^{-1}+\bigl(H^{[2]}_\mathbb{I}(s)-Ci\bigl)^{-1}\in M_6(\mathcal{A}_2^t)\subseteq M_6(\mathcal{A}_2)\subseteq M_6(\hat{\mathcal{A}}_2).
    \end{equation}
    Note that this, in particular, also works for $s=0$. Now for every $C>0$, the function 
    \begin{equation}
        \label{eq: def of f_C}
    t\mapsto f_C(t)=(t+iC)^{-1}+(t-iC)^{-1}=\frac{2t}{t^2+C^2}
    \end{equation}
    lies in $C_0(\mathbb{R}\setminus\{0\})$. 
    Moreover, for $0<C_1<C_2$, the set $\{f_{C_1},f_{C_2}\}$ is nowhere vanishing and separates points in $\mathbb{R}\setminus\{0\}$. 
    Therefore, the Stone-Weierstrass theorem guarantees that for given $f\in C_0(\mathbb{R}\setminus\{0\})$, there is a sequence of $\mathfrak{f}_n\in C_0(\mathbb{R}\setminus\{0\})$ which are polynomials in $f_{C_{1}}, f_{C_2}$ with $\lim_{n\rightarrow\infty}\|\mathfrak{f}_n-f\|_\infty =0$. 
    But then also $f\bigl(H^{[2]}_\mathbb{I}(s)\bigr)=\lim_{n\rightarrow\infty}\mathfrak{f}_n\bigl(H^{[2]}_\mathbb{I}(s)\bigr)\in M_6(\mathcal{A}_2^t)$. 
\end{proof}

Lemma~\ref{lemma: properties of H_I} uses the Fourier transform to characterize the range of a suitable functional calculus of the free (perturbed) Maxwell Hamiltonian $H^{[2]}_\mathbb{I}(s)$. 
For photonic crystals, one is, however, interested in material weights $V\ne \mathbb{I}$ which are not translationally invariant, and then the Fourier transform is not helpful.  
The main strategy of the proof will therefore be to reduce the case of general potentials $V$ satisfying Assumption~\ref{as: assumptions on V} to the special case $V=\mathbb{I}$ by using that such potentials are multipliers of the respective algebras.

\begin{lemma}
    \label{lemma: functional calc for Maxwell zero at zero}
    Let $f\in C_0(\mathbb{R}\setminus\{0\})$. 
    \begin{enumerate}
        \item[(i)] If $V\in M_6\bigl(L^\infty(\mathbb{T}^2)\bigr)$ satisfies Assumption~\ref{as: assumptions on V}, then $f\bigl(H^{[2]}_V(s)\bigr)\in M_6(\mathcal{A}_2)$ for every $s\in\mathbb{R}$.  
        Moreover, there is a neighborhood of $s=0$ where $s\mapsto f\bigl(H^{[2]}_V(s)\bigr)$ is continuous in operator norm. 
        \item[(ii)] If $V\in M_6\bigl(L^\infty_{\ap}(\mathbb{R}\times \mathbb{T }^{1})\bigr)$ satisfies Assumption~\ref{as: assumptions on V}, then $f\bigl(H^{[2]}_V(s)\bigr)\in M_6(\hat{\mathcal{A}}_2)$ for every $s\in\mathbb{R}$.  
        Moreover, there is a neighborhood of $s=0$ where $s\mapsto f\bigl(H^{[2]}_V(s)\bigr)$ is continuous in operator norm. 
    \end{enumerate}
\end{lemma}
This is the generalization of part (ii) of Lemma~\ref{lemma: properties of H_I} to $V\ne \mathbb{I}$.
\begin{proof}
    Let us fix $s\in\mathbb{R}$ and start with (i). 
    For $C>0$ again consider the function $f_C\in C_0(\mathbb{R}\setminus\{0\})$ from \eqref{eq: def of f_C}. The next claim is that, for $0<C<\|V\|^{-1}$, 
    \begin{equation}
        \label{eq: claim functional calc zero at zero}
        f_C\bigl(H^{[2]}_V(s)\bigr)\in M_6(\mathcal{A}_2).
    \end{equation}
    First note that 
    \begin{align*}
        f_C\bigl(H^{[2]}_V(s)\bigr) & =\bigl(V^{-\frac{1}{2}}H^{[2]}_\mathbb{I}(s)V^{-\frac{1}{2}}+iC\bigr)^{-1}+\bigl(V^{-\frac{1}{2}}H^{[2]}_\mathbb{I}(s)V^{-\frac{1}{2}}-iC\bigr)^{-1}\\
         & =C^{-1}\bigl((CV)^{-\frac{1}{2}}H^{[2]}_\mathbb{I}(s)(CV)^{-\frac{1}{2}}+i\bigr)^{-1}+C^{-1}\bigl((CV)^{-\frac{1}{2}}H^{[2]}_\mathbb{I}(s)(CV)^{-\frac{1}{2}}-i\bigr)^{-1}. 
    \end{align*}
    Here $CV\in M_6(L^\infty(\mathbb{T}^2))$ and $0<C<\|V\|^{-1}$ and $V\geq c\mathbb{I}$ (due to Assumption~\ref{as: assumptions on V}) guarantee that $\|CV-\mathbb{I}\|<1$.  
    Hence, after replacing $V$ by $CV$, it suffices to show 
    \begin{equation*}
        \bigl(H^{[2]}_V(s)+i\bigr)^{-1}+\bigl(H^{[2]}_V(s)-i\bigr)^{-1}\in M_6(\mathcal{A}_2). 
    \end{equation*}
    Now \eqref{eq: multiplicative expression for resolvent} yields 
    \begin{align}
        (H^{[2]}_V& (s)+i)^{-1}+(H^{[2]}_V(s)-i)^{-1}
        \nonumber
        \\
        =\;& V^{\frac{1}{2}}\bigl(\mathbb{I}+i(H^{[2]}_\mathbb{I}(s)+i)^{-1}(V-\mathbb{I})\bigr)^{-1}(H^{[2]}_\mathbb{I}(s)+i)^{-1}V^{\frac{1}{2}}
        \nonumber
        \\
        &
        +V^{\frac{1}{2}}\bigl(\mathbb{I}-i(H^{[2]}_\mathbb{I}(s)-i)^{-1}(V-\mathbb{I})\bigr)^{-1}(H^{[2]}_\mathbb{I}(s)-i)^{-1}V^{\frac{1}{2}}
        \nonumber
        \\
        =\;& V^{\frac{1}{2}}\bigl(\mathbb{I}+i(H^{[2]}_\mathbb{I}(s)+i)^{-1}(V-\mathbb{I})\bigr)^{-1}\bigl((H^{[2]}_\mathbb{I}(s)+i)^{-1}+(H^{[2]}_\mathbb{I}(s)-i)^{-1}\bigr)V^{\frac{1}{2}}
    \label{eq: step func calc}
        \\
        &
        +V^{\frac{1}{2}}\Bigl(\bigl(\mathbb{I}-i(H^{[2]}_\mathbb{I}(s)-i)^{-1}(V-\mathbb{I})\bigr)^{-1}-\bigl(\mathbb{I}+i(H^{[2]}_\mathbb{I}(s)+i)^{-1}(V-\mathbb{I})\bigr)^{-1}\Bigr)(H^{[2]}_\mathbb{I}(s)-i)^{-1}V^{\frac{1}{2}}.
        \nonumber
    \end{align}
    Here, $(H^{[2]}_\mathbb{I}(s)+i)^{-1}+(H^{[2]}_\mathbb{I}(s)-i)^{-1}\in M_6(\mathcal{A}_2)$ by Lemma~\ref{lemma: properties of H_I} and $V\in M_6(\mathcal{M}(\mathcal{A}_2))$ by Lemma~\ref{lemma: V is multiplier} and $\bigl(\mathbb{I}+i(H^{[2]}_\mathbb{I}(s)+i)^{-1}(V-\mathbb{I})\bigr)^{-1}$ is also a multiplier because $H^{[2]}_\mathbb{I}(s)$ is affiliated with $M_6(\mathcal{A}_2)$ due to Lemma~\ref{lemma: Maxwell operators are affiliated}. 
    In total, the term in  \eqref{eq: step func calc} lies in $M_6(\mathcal{A}_2)$. 
    Following analogous reasoning, the claim \eqref{eq: claim functional calc zero at zero} is a consequence of 
    \begin{equation}
        \label{eq: claim func calc zero at zero 2}
        \bigl(\mathbb{I}-i(H^{[2]}_\mathbb{I}(s)-i)^{-1}(V-\mathbb{I})\bigr)^{-1}-\bigl(\mathbb{I}+i(H^{[2]}_\mathbb{I}(s)+i)^{-1}(V-\mathbb{I})\bigr)^{-1}\in M_6(\mathcal{A}_2). 
    \end{equation}
    By construction $\|V-\mathbb{I}\|<1$ and thus a Neumann series allows to rewrite this expression as 
    \begin{align*}
        \bigl(\mathbb{I}-i(H^{[2]}_\mathbb{I}(s)-i)^{-1}& (V-\mathbb{I})\bigr)^{-1}-\bigl(\mathbb{I}+i(H^{[2]}_\mathbb{I}(s)+i)^{-1}(V-\mathbb{I})\bigr)^{-1}\\
        & =\sum_{m=1}^\infty i^m\Bigl(\bigl((H^{[2]}_\mathbb{I}(s)-i)^{-1}(V-\mathbb{I})\bigr)^m-(-1)^m\bigl((H^{[2]}_\mathbb{I}(s)+i)^{-1}(V-\mathbb{I})\bigr)^m\Bigr).
    \end{align*}
    It will be proved by induction that 
    \begin{equation*}
        \bigl((H^{[2]}_\mathbb{I}(s)-i)^{-1}(V-\mathbb{I})\bigr)^m-(-1)^m\bigl((H^{[2]}_\mathbb{I}(s)+i)^{-1}(V-\mathbb{I})\bigr)^m\in M_6(\mathcal{A}_2)\qquad \text{ for all }m\in\mathbb{N}.
    \end{equation*}
    Indeed Lemma~\ref{lemma: properties of H_I} provides the case $m=1$ and 
        \begin{align*}
        &\bigl((H^{[2]}_\mathbb{I}(s)-i)^{-1}(V-\mathbb{I})\bigr)^{m+1}-(-1)^{m+1}\bigl((H^{[2]}_\mathbb{I}(s)+i)^{-1}(V-\mathbb{I})\bigr)^{m+1}\\
        &=\bigl((H^{[2]}_\mathbb{I}(s)-i)^{-1}(V-\mathbb{I})\bigr)^m\bigl((H^{[2]}_\mathbb{I}(s)-i)^{-1}+(H^{[2]}_\mathbb{I}(s)+i)^{-1}\bigr)(V-\mathbb{I})\\
        &-\Bigl(\bigl((H^{[2]}_\mathbb{I}(s)-i)^{-1}(V-\mathbb{I})\bigr)^m-(-1)^{m}\bigl((H^{[2]}_\mathbb{I}(s)+i)^{-1}(V-\mathbb{I})\bigr)^m\Bigr)(H^{[2]}_\mathbb{I}(s)+i)^{-1}(V-\mathbb{I}),
        \end{align*}
    where again $V, (H^{[2]}_\mathbb{I}(s)\pm i)^{-1}$ are multipliers.  
    This proves \eqref{eq: claim func calc zero at zero 2} and thus \eqref{eq: claim functional calc zero at zero}.  
    Now one  can use the same Stone-Weierstrass argument as in the proof of part (ii) of Lemma~\ref{lemma: properties of H_I} to show that \eqref{eq: claim functional calc zero at zero} already implies $f(H^{[2]}_V(s))\in M_6(\mathcal{A}_2)$ for every $f\in C_0(\mathbb{R}\setminus\{0\})$. 

\vspace{.1cm}

    Next, it was already noted in Section~\ref{sec: setup} that $s\mapsto H^{[2]}_V(s)$ is a self-adjoint holomorphic family of type A in the sense of Kato \cite[Chapter VII]{Kat}.  
    As $\pm i, \pm 2i\in \rho(H^{[2]}_V(0))$, \cite[Section VII.1.2 Theorem 1.3]{Kat} guarantees that there is a neighborhood $\mathcal{S}\subseteq \mathbb{R}$ of $s=0$ on which the maps $s\mapsto (H^{[2]}_V(s)\pm i)^{-1}$ and $s\mapsto (H^{[2]}_V(s)\pm 2i)^{-1}$ are, in particular, continuous in operator norm.  
    But then also $s\mapsto f_{C=1}(H^{[2]}_V(s))$ and $s\mapsto f_{C=2}(H^{[2]}_V(s))$ are continuous on $\mathcal{S}$. 
    For general $f\in C_0(\mathbb{R}\setminus\{0\})$, the above Stone-Weierstrass argument guarantees that for $\epsilon >0$, there is $\mathfrak{f}_\epsilon \in C_0 (\mathbb{R}\setminus\{0\})$ that is a polynomial in $f_{C=1}, f_{C=2}$ with $\|f-\mathfrak{f}_\epsilon\|_\infty<\epsilon$. But then $\|f(H^{[2]}_V(s))-\mathfrak{f}_\epsilon(H^{[2]}_V(s))\|<\epsilon $ for all $s\in\mathbb{R}$, and since $s\mapsto \mathfrak{f}_\epsilon(H^{[2]}_V(s))$ is continuous on $\mathcal{S}$, this shows that $s\mapsto f(H^{[2]}_V(s))$ is continuous on $\mathcal{S}$ as well. 

\vspace{.2cm}

    The proof of (ii) is analogous after noting that for $V\in M_6(L_{\ap}^{\infty}(\mathbb{R}\times \mathbb{T}^1))$, Lemma~\ref{lemma: V is multiplier} guarantees that $V$ is a multiplier of $M_6(\hat{\mathcal{A}}_2)$.  
\end{proof}
\begin{lemma}
    \label{lemma: gap also with material weights}
If $V$ lies either in $M_6\bigl(L^\infty(\mathbb{T}^2)\bigr)$ or in $M_6(L_{\ap}^\infty(\mathbb{R}\times \mathbb{T}^1))$ and satisfies Assumption~\ref{as: assumptions on V}, then the spectrum of $H_V^{[2]}(s)$ satisfies for all $s\in \mathbb{R}\setminus\{0\}$
        \[
            \sigma\bigl(H_V^{[2]}(s)\bigr)\subseteq \bigl(-\infty,-2\pi |s|\|V^{\frac{1}{2}}\|^{-2}\bigr]\,\cup\,\{0\}\,\cup \,\bigl[2\pi |s|\|V^{\frac{1}{2}}\|^{-2},\infty\bigr).
        \]
\end{lemma}
\begin{proof}
    Fix $s\in \mathbb{R}\setminus\{0\}$. Then $\sigma(H_\mathbb{I}^{[2]}(s))\subseteq(-\infty,-2\pi |s|]\cup \{0\}\cup [2\pi |s|,\infty)$ by Lemma \ref{lemma: properties of H_I}. 
    As $\ker(H_\mathbb{I}^{[2]}(s))$ is closed, this implies that
    \begin{equation*}
        \|H_\mathbb{I}^{[2]}(s)\psi\|\geq 2\pi |s|\,\mathrm{dist}\bigl(\psi, \ker(H_\mathbb{I}^{[2]}(s))\bigr), 
    \end{equation*}
for all $\psi \in D(H_\mathbb{I}^{[2]}(s))$.
    Indeed, $\mathrm{dist}\bigl(\psi, \ker(H_\mathbb{I}^{[2]}(s))\bigr)=\|(1-P_{\{0\}}(H_\mathbb{I}^{[2]}(s)))\psi\|$. 
    Combining this with $\|V^{-\frac{1}{2}}\psi\|\geq \|V^{\frac{1}{2}}\|^{-1}\|\psi\|$ for $\psi \in L^2(\mathbb{R}^2,\mathbb{C}^6)$ then yields, for all $\psi \in D(H_V^{[2]}(s))=V^{\frac{1}{2}}D(H_\mathbb{I}^{[2]}(s))$,
    \begin{align*}
        \|H_V^{[2]}(s)\psi\|&=\|V^{-\frac{1}{2}}H_\mathbb{I}^{[2]}(s)V^{-\frac{1}{2}}\psi\|\geq \|V^{\frac{1}{2}}\|^{-1}\|H_\mathbb{I}^{[2]}(s)V^{-\frac{1}{2}}\psi\|\\
        &\geq \|V^{\frac{1}{2}}\|^{-1}\,2\pi |s|\,\mathrm{dist}\bigl(V^{-\frac{1}{2}}\psi, \ker(H_\mathbb{I}^{[2]}(s))\bigr)\\
        &=\|V^{\frac{1}{2}}\|^{-1}\,2\pi |s|\inf_{\phi \in \ker(H_\mathbb{I}^{[2]}(s))}\|V^{-\frac{1}{2}}\psi-\phi \|\\
        &=\|V^{\frac{1}{2}}\|^{-1}\,2\pi |s|\inf_{\phi \in \ker(H_V^{[2]}(s))}\|V^{-\frac{1}{2}}(\psi-\phi)\| \\
        &\geq \|V^{\frac{1}{2}}\|^{-2}\,2\pi |s|\,\mathrm{dist}(\psi, \ker(H_V^{[2]}(s))).
    \end{align*} 
    The second to last step used that $V^{-\frac{1}{2}}$ bijectively maps $\ker(H_V^{[2]}(s))$ onto $\ker(H_\mathbb{I}^{[2]}(s))$. 
    This shows that 
    \[
    \|H_V^{[2]}(s)\psi\|\geq 2\pi |s|\|V^{\frac{1}{2}}\|^{-2}\|\psi \|
    \]
 for all $\psi \in D(H_V^{[2]}(s))\cap \bigl(\ker(H_V^{[2]}(s))\bigr) ^\perp$    and thus establishes the claim. 
\end{proof}
Note that the arguments in Lemmata \ref{lemma: functional calc for Maxwell zero at zero} and \ref{lemma: gap also with material weights} can be used to prove the following more general statement which will be helpful for treating the $3d$ case in Section \ref{sec: 3D photonic crystals}. 
\begin{lemma}
    \label{lemma: general version of argument}
    Let $\mathcal{H}$ be a separable Hilbert space, $\mathcal{A}\subseteq B(\mathcal{H})$ a non-degenerate $C^*$-algebra and $A$ a self-adjoint operator on $\mathcal{H}$ that is affiliated with $\mathcal{A}$.  
    Also consider $V\in \mathcal{M}(\mathcal{A})$ positive and invertible with $V\geq c\mathbb{I_\mathcal{H}}$ for some $c>0$ and the self-adjoint operator $A_V=V^{-\frac{1}{2}}AV^{-\frac{1}{2}}$.
    \begin{enumerate}
        \item[(i)] If $(A+iC)^{-1}+(A-iC)^{-1}\in \mathcal{A}$ for every $C>0$, then $f(A_V)\in \mathcal{A}$ for all $f\in C_0(\mathbb{R}\setminus\{0\})$. 
        \item[(ii)] If there is $m>0$ with $\sigma(A)\subseteq (-\infty,-m]\cup\{0\}\cup[m,\infty)$, then   
        \[
        \sigma(A_V)\subseteq \bigl(-\infty,-m\|V^{\frac{1}{2}}\|^{-2}\bigr]\cup\{0\}\cup\bigl[m\|V^{\frac{1}{2}}\|^{-2},\infty\bigr).
        \]
    \end{enumerate}
\end{lemma}

\begin{proof}[Proof of Theorem~\ref{th: bulk interface correspondence for Maxwell}]
Let us start with (i). 
Lemma~\ref{lemma: functional calc for Maxwell zero at zero} establishes that there is $S_\omega >0$ such that for every $f\in C_0(\mathbb{R}\setminus\{0\})$, the maps $s\mapsto f(H^{[2]}_V(s))$, $s\mapsto f(H^{[2]}_{V_+}(s))$ and $s\mapsto f(H^{[2]}_{V_-}(s))$ are continuous on $(-S_\omega,S_\omega)$.  
Moreover, as explained in Section~\ref{sec: setup}, $H^{[2]}_{V_\pm}(s)$ has a chiral symmetry for each $s\in\mathbb{R}$ and thus $\omega \in \rho(H^{[2]}_{V_+}(0))\cap\rho(H^{[2]}_{V_-}(0))$ also implies $-\omega \in \rho(H^{[2]}_{V_+}(0))\cap\rho(H^{[2]}_{V_-}(0))$. 
But $s\mapsto H^{[2]}_{V_\pm}(s)$ is a self-adjoint holomorphic family. Therefore, the discussion in \cite[Section VII.3.1]{Kat} guarantees that there are $\omega_-<\omega<\omega_+$ such that after potentially choosing a smaller $S_\omega>0$, $(\omega_-,\omega_+)\subseteq \rho(H^{[2]}_{V_+}(s))\cap\rho(H^{[2]}_{V_-}(s))$ for all $s\in (-S_\omega,S_\omega)$. 

\vspace{.2cm}

Since $\theta_\omega(x)\notin\{0,1\}$ can only happen for $x\in (\omega_-,\omega_+)$ and $0\notin(\omega_-,\omega_+)$, one has
\begin{equation*}
    h\coloneqq e^{2\pi i \theta_\omega}-1\in C_0(\mathbb{R}\setminus\{0\}).
\end{equation*}
Hence Lemma~\ref{lemma: functional calc for Maxwell zero at zero} guarantees that $h(H^{[2]}_V(s))=e^{2\pi i\theta_\omega(H^{[2]}_V(s))}-\mathbb{I}\in M_6(\hat{\mathcal{A}}_2)$ for every $s$.  
Moreover, as $H^{[2]}_V(s)$ is self-adjoint and affiliated with $M_6(\hat{\mathcal{A}}_2)$ by Lemma~\ref{lemma: Maxwell operators are affiliated}, one can use part (ii) of Proposition~\ref{prop: facts affiliated} and Lemma~\ref{lemma: q(H_V^{[d]})} to see
\begin{equation*}
    q\bigl(h(H^{[2]}_V(s))\bigr)=h\bigl(q(H^{[2]}_V(s))\bigr)=\bigl(h(H^{[2]}_{V_+}(s)), h(H^{[2]}_{V_-}(s))\bigr)=0\qquad \text{ for all }s\in (-S_\omega,S_\omega),
\end{equation*}
because $e^{2\pi i\theta_\omega(t)}-1=0$ for all $t\in \sigma(H^{[2]}_{V_\pm}(s))$ by construction.  
But since \eqref{eq: short exact bulk interface periodic} is short exact, this means that $h(H^{[2]}_V(s))\in M_6(\mathcal{E}_2)$, {\it i.e.} $e^{2\pi i \theta_\omega(H^{[2]}_V(s))}\in M_6(\mathcal{E}_2^\sim)$ for every $s\in (-S_\omega,S_\omega)$.

\vspace{.2cm}

To show that for fixed $s\in (-S_\omega,S_\omega)$, $\bigl[e^{2\pi i\theta_\omega(H^{[2]}_V(s))}\bigr]_1$ is independent of the choice of $\theta_\omega$ suppose that $\theta'_\omega\in C(\mathbb{R},\mathbb{R})$ is another function with $\theta_\omega'(x)=0$ for $x\leq \omega_-$ and $\theta_\omega'(x)=1$ for $x\geq \omega_+$.  
For $t\in [0,1]$, we set $\theta_\omega^{(t)}\coloneqq t\theta_\omega+(1-t)\theta_\omega'$. Then also $\theta_\omega^{(t)}\in C(\mathbb{R},\mathbb{R})$ with $\theta_\omega^{(t)}(x)=0$ for $x\leq \omega_-$ and $\theta_\omega^{(t)}(x)=1$ for $x\geq \omega_+$.  
Therefore, 
\begin{equation*}
    [0,1]\ni t\mapsto e^{2\pi i\theta_\omega ^{(t)}\bigl(H^{[2]}_V(s)\bigr)} 
\end{equation*}
defines a continuous path in $M_6(\mathcal{E}^\sim_2)$ that connects $e^{2\pi i\theta_\omega(H^{[2]}_V(s))}$ and $e^{2\pi i\theta_\omega'(H^{[2]}_V(s))}$. But by definition of the $K_1$-groups of a $C^*$-algebra, this means that $\bigl[e^{2\pi i\theta_\omega(H^{[2]}_V(s))}\bigr]_1=\bigl[e^{2\pi i\theta_\omega'(H^{[2]}_V(s))}\bigr]_1$ as claimed. 

\vspace{.2cm}

For (i)(c), note that by choice of $S_\omega$ and Lemma~\ref{lemma: functional calc for Maxwell zero at zero}, $s\mapsto h(H^{[2]}_V(s))$ is continuous in operator norm on $(-S_\omega,S_\omega)$. 
But for every $s\in (-S_\omega,S_\omega)$, this provides a homotopy of unitary elements of $M_6(\mathcal{E}_2^\sim)$ connecting $e^{2\pi i\theta_\omega(H^{[2]}_V(s))}$ and $e^{2\pi i\theta_\omega(H^{[2]}_V(0))}$ so that indeed 
\begin{equation*}
    \bigl[E_\omega(H^{[2]}_V(s))\bigr]_1=\bigl[E_\omega(H^{[2]}_V(0))\bigr]_1.
\end{equation*}
This finishes the proof of (i).

\vspace{.1cm}

For (ii), fix $s\in (-S_\omega,S_\omega)\setminus\{0\}$ and recall the $0<\omega_-<\omega<\omega_+$ from (i)(a). 
By Lemma \ref{lemma: gap also with material weights}, there is $m>0$ with $(-m,m)\setminus\{0\}\subseteq \rho (H_V^{[2]}(s))$ and $(-m,m)\setminus\{0\}\subseteq \rho(H_{V_\pm}^{[2]}(s))$. \\
Pick $f\in C_0(\mathbb{R}\setminus\{0\},\mathbb{R})$ with $f(0)=0$, $f(x)=0$ for $|x|>\omega_+$ and $f(x)=1$ for $|x|\in [m,\omega_-)$.
Then 
\begin{equation*}
f\bigl(H^{[2]}_{V_\pm}(s)\bigr)=P_{(-\omega,\omega)}\bigl(H^{[2]}_{V_\pm}(s)\bigr)-P_{\{0\}}\bigl(H_{V_\pm}^{[2]}(s)\bigr)=P_{(-\omega,0)}\bigl(H^{[2]}_{V_\pm}(s)\bigr)+P_{(0,\omega)}\bigl(H^{[2]}_{V_\pm}(s)\bigr)
\end{equation*}
is an orthogonal projection in $M_6(\mathcal{A}_2)$ by Lemma \ref{lemma: functional calc for Maxwell zero at zero}. \\
Next, part (ii) of Proposition~\ref{prop: facts affiliated} and Lemma~\ref{lemma: q(H_V^{[d]})} imply that 
\begin{equation*}
    q\bigl(f(H^{[2]}_V(s))\bigr)=f\bigl(q(H_V^{[2]}(s))\bigr)=\bigl(f(H^{[2]}_{V_+}(s)),f(H^{[2]}_{V_-}(s))\bigr). 
\end{equation*}
Since $f(H^{[2]}_V(s))\in M_6(\hat{\mathcal{A}}_2)$ due to Lemma~\ref{lemma: functional calc for Maxwell zero at zero}, this shows that $f(H^{[2]}_V(s))$ is a lift for \\$\bigl(P_{(-\omega,0)}(H^{[2]}_{V_+}(s))+P_{(0,\omega)}(H^{[2]}_{V_+}(s)),P_{(-\omega,0)}(H^{[2]}_{V_-}(s))+P_{(0,\omega)}(H^{[2]}_{V_-}(s))\bigr)$ in $M_6(\hat{\mathcal{A}}_2)$ and thus 
\begin{equation*}
    \partial\bigl([P_{(-\omega,0)}(H^{[2]}_{V_+}(s))+P_{(0,\omega)}(H^{[2]}_{V_+}(s))]_0,[P_{(-\omega,0)}(H^{[2]}_{V_-}(s))+P_{(0,\omega)}(H^{[2]}_{V_-}(s))]_0\bigr)=\big[e^{-2\pi i(f(H^{[2]}_V(s)))}\big]_1
\end{equation*}
by the standard picture of the exponential map of $K$-theory (see {\it e.g.} \cite{WO}).  
By construction, $f(H^{[2]}_V(s))$ and $P_{\{0\}}(H_V^{[2]}(s))$ commute and therefore
\begin{equation*}
    \big[e^{-2\pi if(H^{[2]}_V(s))}\big]_1=\big[e^{-2\pi if(H^{[2]}_V(s))}e^{-2\pi iP_{\{0\}}(H_V^{[2]}(s))}\big]_1=\big[e^{-2\pi i\bigl(f(H^{[2]}_V(s))+P_{\{0\}}(H_V^{[2]}(s))\bigr)}\bigr]_1,
\end{equation*}
where the first step uses that $e^{-2\pi iP_{\{0\}}(H_V^{[2]}(s))}=\mathbb{I}$ because $P_{\{0\}}(H_V^{[2]}(s))$ is an orthogonal projection.  
Next, we will show that 
\begin{equation}
    \label{eq: relation boundary invariant}
    \big[e^{-2\pi i\bigl( f(H^{[2]}_V(s))+P_{\{0\}}(H_V^{[2]}(s))\bigr)}\bigr]_1=2\bigl[E_\omega(H^{[2]}_V(s))\bigr]_1=2\bigl[E_\omega(H^{[2]}_V(0))\bigr]_1. 
\end{equation}
The last equality follows from part (i)(c). 

\vspace{.1cm}

For the first equality, recall the functions $\theta_{\pm\omega}$ from part (i)(b) and note that a possible choice of $f$ with the necessary properties satisfies 
\begin{equation*}
    f\bigl(H_V^{[2]}(s)\bigr)+P_{\{0\}}(H_V^{[2]}(s))=\theta_{-\omega}\bigl(H_V^{[2]}(s)\bigr)-\theta_\omega\bigl(H_V^{[2]}(s)\bigr).
\end{equation*}
As $\theta_{-\omega}(H^{[2]}_V(s))$ and $\theta_\omega(H^{[2]}_V(s))$ commute, one can thus rewrite 
    \begin{align}
    \big[e^{-2\pi i\bigl(f(H^{[2]}_V(s))+P_{\{0\}}(H_V^{[2]}(s))\bigr)}\bigr]_1&=\big[e^{-2\pi i\theta_{-\omega}(H^{[2]}_V(s))}e^{2\pi i\theta_\omega(H^{[2]}_V(s))}\bigr]_1
    \nonumber 
    \\
    & =\big[e^{-2\pi i\theta_{-\omega}(H^{[2]}_V(s))}\bigr]_1-\big[e^{-2\pi i\theta_\omega(H^{[2]}_V(s))}\bigr]_1
    \nonumber
    \\
    &=-\big[E_{-\omega}(H^{[2]}_V(s))\bigr]_1+\big[E_\omega(H^{[2]}_V(s))\bigr]_1.
    \label{eq: step boundary invariants}
    \end{align}
Lastly let us use the chiral symmetry $J=\mathrm{diag}(\mathbb{I}_3,-\mathbb{I}_3)$ of $H^{[2]}_V(s)$.  
Note that a possible choice for $\theta_{-\omega}$ is
\begin{equation*}
    \theta_{-\omega}(t)=1-\theta_\omega(-t)
\end{equation*}
and with this $JH_V^{[2]}(s)J=-H_V^{[2]}(s)$ implies that $\theta_{-\omega}(H_V^{[2]}(s))=\mathbb{I}-J\theta_\omega(H_V^{[2]}(s))J$.  
Now $J$ is homotopic to $\mathbb{I}_6$ in the unitaries of $M_6(\mathcal{E}_2^\sim)$ because $J=\exp{\bigl(i\pi \mathrm{diag}(0_3,\mathbb{I}_3)\bigr)}$ and therefore
\begin{align*}
    \bigl[e^{-2\pi i\theta_{-\omega}(H^{[2]}_V(s))}\bigr]_1 & =\bigl[e^{-2\pi i(\mathbb{I}-J\theta_{\omega}(H^{[2]}_V(s))J)}\bigr]_1=\bigl[Je^{2\pi i\theta_{\omega}(H^{[2]}_V(s))}J\bigr]_1
    \\
    &
    =\bigl[e^{2\pi i\theta_{\omega}(H^{[2]}_V(s))}\bigr]_1=\bigl[E_\omega(H^{[2]}_V(s))\bigr]_1.
\end{align*}
Inserting this into \eqref{eq: step boundary invariants} yields \eqref{eq: relation boundary invariant}. \\
Moreover, $P_{(-\omega,0)}(H_{V_+}^{[2]}(s))$ and $P_{(0,\omega)}(H_{V_+}^{[2]}(s))$ are commuting orthogonal projections in $M_6(\mathcal{A}_2)$ by Lemmata \ref{lemma: functional calc for Maxwell zero at zero} and \ref{lemma: gap also with material weights} and using the chiral symmetry yields 
\[
P_{(-\omega,0)}(H_{V_+}^{[2]}(s))=P_{(0,\omega)}(-H_{V_+}^{[2]}(s))=JP_{(0,\omega)}(H_{V_+}^{[2]}(s))J^*.
\]
Proceeding analogously with $V_-$ then shows that
\[
    [P_{(-\omega,0)}(H^{[2]}_{V_\pm}(s))+P_{(0,\omega)}(H^{[2]}_{V_\pm}(s))]_0=2[P_{(0,\omega)}(H^{[2]}_{V_\pm}(s))]_0.
\]
Combining this with \eqref{eq: relation boundary invariant} establishes the $K$-theoretic bulk-interface correspondence 
\begin{align*}
    &\partial\bigl([P_{(-\omega,\omega)}(H^{[2]}_{V_+}(s))-P_{\{0\}}(H_{V_+}^{[2]}(s))]_0,[P_{(-\omega,\omega)}(H^{[2]}_{V_-}(s))-P_{\{0\}}(H_{V_-}^{[2]}(s))]_0\bigr)\\
    &=2\partial \bigl(\bigl[P_{(0,\omega)}(H_{V_+}^{[2]}(s))\bigr]_0, \bigl[P_{(0,\omega)}(H_{V_-}^{[2]}(s))\bigr]_0\bigr)=2\big[E_\omega(H^{[2]}_V(0))\big]_1. 
\end{align*}
The expression involving $\partial_h$ follows from Remark~\ref{rem: half version of short exact sequence}. 
Combining this with Theorem~\ref{th: duality of chern pairings} then yields \eqref{eq: edge mode formula 1} and concludes the proof of (ii).

\vspace{.1cm}

Lastly for (iii), let us pick $f\in C_0(\mathbb{R},\mathbb{R})$ with $f(t)=0$ for $t\in (-\infty, \omega_1)\cap\bigl(\sigma(H^{[2]}_{V_+}(0))\cup\sigma(H^{[2]}_{V_-}(0))\bigr)$ or $t\in ( \omega_2,\infty)\cap\bigl(\sigma(H^{[2]}_{V_+}(0))\cup\sigma(H^{[2]}_{V_-}(0))\bigr)$ and $f(t)=1$ for $t\in (\omega_1,\omega_2)\cap \bigl(\sigma(H^{[2]}_{V_+}(0))\cup \sigma(H^{[2]}_{V_-}(0))\bigr)$. 
Then 
\begin{equation*}
f\bigl(H^{[2]}_{V_\pm}(0)\bigr)=P_{(\omega_1,\omega_2)}\bigl(H^{[2]}_{V_\pm}(0)\bigr)
\end{equation*}
and since $f(0)=0$, Lemma~\ref{lemma: functional calc for Maxwell zero at zero} guarantees that $f(H^{[2]}_{V_{\pm}}(0))\in M_6(\mathcal{A}_2)$ and that $f(H^{[2]}_V(0))\in M_6(\hat{\mathcal{A}}_2)$.  
Again $q\bigl(f(H^{[2]}_V(0))\bigr)=f\bigl(q(H^{[2]}_V(0))\bigr)=\bigl(f(H^{[2]}_{V_+}(0)),f(H^{[2]}_{V_-}(0))\bigr)$ due to Proposition \ref{prop: facts affiliated}(ii) and Lemma~\ref{lemma: q(H_V^{[d]})}. Hence 
    \begin{align*}
        \partial\bigl(\bigl[P_{(\omega_1,\omega_2)}(H^{[2]}_{V_+}(0))\bigr]_0,\bigl[P_{(\omega_1,\omega_2)}(H^{[2]}_{V_-}(0))\bigr]_0\bigr)&=\bigl[e^{-2\pi if(H^{[2]}_V(0))}\bigr]_1
        \\
        & =\bigl[e^{-2\pi i\theta_{\omega_1}(H^{[2]}_V(0))}\bigr]_1-\bigl[e^{-2\pi i\theta_{\omega_2}(H^{[2]}_V(0))}\bigr]_1\\
        & =-\bigl[E_{\omega_1}(H^{[2]}_V(0))\bigr]_1+\bigl[E_{\omega_2}(H^{[2]}_V(0))\bigr]_1.
    \end{align*}
This uses that a possible choice for $f$ is $f(t)=\theta_{\omega_1}(t)-\theta_{\omega_2}(t)$. 
Lastly, \eqref{eq: edge mode formula 2} again follows from this $K$-theoretic bulk interface correspondence by applying Remark~\ref{rem: half version of short exact sequence} and Theorem~\ref{th: duality of chern pairings}. 
\end{proof}

\begin{proof}[Proof of Proposition~\ref{prop: representatives in differentiabl subalgebra}]
Let us begin with (iii). Since $V_\pm\in M_6(L^\infty(\mathbb{T}^2))$, $\mathcal{Z}H^{[2]}_{V_\pm}(0)\mathcal{Z^*}$ admits a direct integral decomposition 
\begin{equation*}
    \mathcal{Z}H^{[2]}_{V_\pm}(0)\mathcal{Z}^*=\int_{[0,1]^2}^\oplus \bigl(H^{[2],k}_{V_\pm}(0)\bigr)dk,
\end{equation*}
see {\it e.g.} \cite{dNL1} for the analogous statement about the $3d$ Maxwell operator.  
Under the isomorphism $\mathcal{A}_2\cong C_\mathcal{G}\bigl(\mathbb{R}^2,K(L^2([0,1]^2))\bigr)$ induced by the Zak transform as in part (ii) of Proposition~\ref{prop: Bloch-Floquet rep}, $P_{(\omega_1,\omega_2)}(H^{[2]}_{V_\pm}(0))$ is mapped to $\bigl(k\mapsto P_{(\omega_1,\omega_2)}(H^{[2],k}_{V_\pm}(0))\bigr)$.  
One can use the same Cauchy integral argument that \cite[Lemma III.10 (1)]{dNL3} employs to deal with the $3d$ Maxwell Hamiltonians to see that the maps 
\begin{equation*}
    \mathbb{R}^2\ni k\mapsto P_{(\omega_1,\omega_2)}\bigl(\bigl(H^{[2],k}_{V_\pm}(0)\bigr)\bigr)
\end{equation*}
are analytic in $k$ and that the projections $P_{(\omega_1,\omega_2)}\bigl(\bigl(H^{[2],k}_{V_\pm}(0)\bigr)\bigr)$ have constant finite rank.  
But then, Lemma~\ref{lemma: suffient condition for C^1(A)} already implies that $P_{(\omega_1,\omega_2)}((H^{[2]}_{V_\pm}(0)))\in M_6(C^1(\mathcal{A}_2^\mathcal{T}))$ as claimed. 

\vspace{.1cm}

The same Cauchy integral formula argument also yields analyticity of $k\mapsto P_{(0,\omega)}(H^{[2],k}_{V_\pm}(s))$ and therefore shows (ii).  

\vspace{.1cm}

(i) will essentially follow from Kato's theory of analytic families of operators \cite{Kat}. Let us fix $s\in (-S_\omega,S_\omega)$.  Let
\begin{equation*}
    \idB\otimes \mathcal{Z}:L^2(\mathbb{R})\otimes L^2(\mathbb{R})\rightarrow L^2(\mathbb{R})\otimes L_{\mathcal{G}}^2
\end{equation*}
be the unitary given by Zak transforming only in the direction parallel to the interface. 
As $V\in M_6(L^\infty_{\ap}(\mathbb{R}\times \mathbb{T }^{1}))$, one then gets a direct integral decomposition 
\begin{equation}
    \label{eq: direct integral interface Hamiltonian}
    (\idB \otimes \mathcal{Z})H^{[2]}_V(s)(\idB \otimes \mathcal{Z})^*=\int_{[0,1]}^\oplus H^{[2],k_2}_V(s)\,dk_2.
\end{equation}
Here, \eqref{eq: definition of H_V} yields  
$$
    H^{[2],k_2}_V(s)=V^{-\frac{1}{2}}\begin{pmatrix}
        0&0&0&0 & -2\pi s& -i\partial_2+2\pi k_2\\
        0&0&0& 2\pi s&0 &i\partial_1\\
        0&0&0& i\partial_2-2\pi k_2& -i\partial_1 &0 \\
        0& 2\pi s & i\partial_2-2\pi k_2& 0& 0&0\\
        -2\pi s& 0& -i\partial_1& 0& 0& 0\\
        -i\partial_2+2\pi k_2& i\partial_1& 0& 0& 0& 0
    \end{pmatrix}V^{-\frac{1}{2}}.
$$
For $k_2\in \mathbb{R}$, $H^{[2],k_2}_V(s)$ is a self-adjoint operator whose domain does not depend on $k_2$ and the expression also makes sense and defines a closed operator for $k_2\in\mathbb{C}$. One can thus readily read off that $\mathbb{C}\ni k_2\mapsto H^{[2],k_2}_V(s)$ is a self-adjoint holomorphic family of type (A) in the sense of \cite[Sections VII.2 and VII.3]{Kat}. 

\vspace{.1cm}

Moreover, 
\begin{equation}
\label{eq: edge Bloch Floquet}
    \mathcal{E}_2\cong K(L^2(\mathbb{R}))\otimes C_{\mathcal{G}}\bigl(\mathbb{R},K(L^2([0,1]))\bigr)\subseteq C\bigl(\mathbb{R},K(L^2(\mathbb{R}\times [0,1]))\bigr),
\end{equation}
where the isomorphism is induced by $\idB\otimes\mathcal{Z}$ by Proposition~\ref{prop: Bloch-Floquet rep}. 

\vspace{.1cm}

The first claim is that for every $\epsilon>0$ and $k_2\in\mathbb{R}$, the intersection 
\begin{equation*}
\sigma \bigl(H^{[2],k_2}_V(s)\bigr)\cap (\omega_-+\epsilon, \omega_+-\epsilon )
\end{equation*}
is purely discrete spectrum of finite cardinality.  
Indeed, in the proof of part (i) of Theorem~\ref{th: bulk interface correspondence for Maxwell}, it was shown that $g(H^{[2]}_V(s))\in M_6(\mathcal{E}_2)$ for all $g\in C_{\mbox{\rm\tiny c}}(\mathbb{R},\mathbb{R})$ with $\mathrm{supp}(g)\subseteq [\omega_-,\omega_+]$. 
By \eqref{eq: direct integral interface Hamiltonian} and \eqref{eq: edge Bloch Floquet}, this implies that for such $g$, 
\begin{equation}
    \label{eq: discrte interface spectrum in gap}
    g\bigl(H^{[2],k_2}_V(s)\bigr)\in K\bigl(L^2(\mathbb{R}\times [0,1],\mathbb{C}^6)\bigr)\qquad \text{ for all }k_2\in\mathbb{R}.
\end{equation}
But if $\sigma \bigl(H^{[2],k_2}_V(s)\bigr)\cap (\omega_-+\epsilon, \omega_+-\epsilon )$ was not purely discrete spectrum of finite cardinality, one could choose a $g\in C_{\mbox{\rm\tiny c}}(\mathbb{R},\mathbb{R})$ supported in $[\omega_-,\omega_+]$ that would violate \eqref{eq: discrte interface spectrum in gap}. 

\vspace{.1cm}

With $\theta_\omega$ as in the statement of Proposition~\ref{prop: representatives in differentiabl subalgebra}, one has
\begin{equation*}
    f\coloneqq e^{2\pi i \theta_\omega }-1\in C^2(\mathbb{R}) \qquad \text{ with }\mathrm{supp}(f)\subseteq [\tilde\omega_-,\tilde\omega_+]
\end{equation*}
and $u_{\omega,s}-\mathbb{I}=f(H^{[2]}_V(s))$. We will thus prove (i) by applying Lemma~\ref{lemma: suffient condition for C^1(A)} to $k_2\mapsto f\bigl( H^{[2],k_2}_V(s)\bigr)$.

\vspace{.1cm}

Fix $k'_2\in\mathbb{R}$. Then there are $\tilde\omega_-(k'_2)\in (\omega_-,\tilde\omega_-]$ and $\tilde\omega_+(k'_2)\in [\tilde\omega_+,\omega_+)$ such that $\tilde\omega_\pm(k'_2)\in \rho\bigl(H^{[2],k_2'}_V(s)\bigr)$.  
In particular, $\Sigma\coloneqq(\tilde{\omega}_-(k'_2),\tilde\omega_+(k'_2))\cap \sigma\bigl(H^{[2],k_2'}_V(s)\bigr)$ is an isolated finite system of eigenvalues in the sense of \cite{Kat} and thus \cite[Section VII.3]{Kat} guarantees that in an open neighborhood of $k'_2$, the eigenvalues in the finite system determined by $\Sigma$ and corresponding eigenprojections depend analytically on $k_2$.  
As $f\in C^2(\mathbb{R})$ is supported in $[\tilde\omega_-,\tilde\omega_+]$, this implies that locally around $k'_2$, the map $k_2\mapsto f\bigl(H^{[2],k_2}_V(s)\bigr)$ is $C^2$ in operator norm.  
Moreover, locally around $k'_2$, the multiplicity of the finite eigenvalue system is a finite upper bound for $\mathrm{rank}\bigl(f\bigl(H^{[2],k_2}_V(s)\bigr)\bigr)$.
But $(k_2\mapsto f(H^{[2],k_2}_V(s)))\in (\idB \otimes \mathcal{Z})M_6(\mathcal{E}_2)(\idB \otimes \mathcal{Z}^*)$ and thus $f(H^{[2],k_2'+n}_V(s))$ and $f(H^{[2],k_2'}_V(s))$ are unitarily equivalent for all $n\in\mathbb{Z}$. A compactness argument then yields a finite global upper bound on $\mathrm{rank}\bigl(f\bigl(H^{[2],k_2}_V(s)\bigr)\bigr)$ for all $k_2\in\mathbb{R}$.  
Then Lemma~\ref{lemma: suffient condition for C^1(A)} applies to finish the proof.  
\end{proof}

\section{Bulk-interface correspondence for $3d$ photonic crystals}
\label{sec: 3D photonic crystals}

Let us first note that parts (i) and (iii) of Theorem~\ref{th: bulk interface correspondence for Maxwell} work analogously for $3d$ as these do not require the regularization which was used in the $2d$ case to  deal with the lowest energy band. 
\begin{theorem}
    \label{th: bulk interface 3D}
    Suppose that $V\in M_6\bigl(L^\infty_{\ap}(\mathbb{R}\times \mathbb{T}^{2})\bigr)$ (see \eqref{eq: definition L_ap}) satisfies Assumption~\ref{as: assumptions on V}. Set $(V_+,V_-)\coloneqq q(V)$ as in Lemma~\ref{lemma: q(V)}, and recall the exponential map $\partial:K_0(\mathcal{A}_3)\oplus K_0(\mathcal{A}_3)\rightarrow K_1(\mathcal{E}_3)$ associated with the short exact sequence \eqref{eq: short exact bulk interface periodic} and $\partial_h:K_0(\mathcal{A}_3)\rightarrow K_1(\mathcal{E}_3)$ of \eqref{eq: short exact halfspace}. 
     \begin{enumerate}
         \item[(i)] Suppose that there is $\omega_-<\omega<\omega_+$ such that $(\omega_-,\omega_+)\subseteq \rho\bigl(H^{[3]}_{V_+}\bigr)\cap\rho\bigl(H^{[3]}_{V_-}\bigr)$.  
         Pick $\theta_\omega\in C(\mathbb{R}, \mathbb{R})$ such that $\theta_\omega(t)=0$ for $t\leq\omega_-$ and $\theta_\omega(t)=1$ for $t\geq\omega_+$.  
         Then the operator $e^{2\pi i\theta_\omega(H^{[3]}_V)}$ is a unitary element of $ M_6\bigl(\mathcal{E}_3^\sim\bigr)$ and the $K_1$-class
         \begin{equation*}
             \bigl[E_\omega(H_V^{[3]})\bigr]_1\coloneqq\bigl[e^{2\pi i\theta_\omega(H_V^{[3]})}\bigr]_1\in K_1(\mathcal{E}_3)
         \end{equation*}
         is independent of the choice of $\theta_\omega$.  
         We will call $\bigl[E_\omega(H_V^{[3]})\bigr]_1$ the interface invariant of the Maxwell Hamiltonian $H_V^{[3]}$ associated with the bulk gap $\omega$.  
         For $j\in \{2,3\}$, the integer $\#_{\omega,j} \coloneqq \big\langle\mathrm{Ch}_{\{j\}}^{\mathcal{E}_3},[E_\omega(H_V^{[3]})]_1\big\rangle$ will be called the number of edge  modes in the $x_j$-direction in the bulk gap $\omega$.  
         If additionally $\theta_\omega \in C^2(\mathbb{R},\mathbb{R})$ and the derivative $\theta_\omega'$ is supported on a strict compact subset of $(\omega_-,\omega_+)$, then $e^{2\pi i\theta_\omega(H_V^{[3]})}-\mathbb{I}\in  M_6(C^1(\mathcal{E}_3^{\hat{\mathcal{T}}}))$ and can thus directly be used to compute the Chern pairing. 
         \item[(ii)] Suppose that there are $0<\omega_1<\omega_2$ such that $\omega_1,\omega_2\in \rho(H_{V_+}^{[3]})\cap\rho(H_{V_-}^{[3]})$.  
         Then one has $P_{(\omega_1,\omega_2)}(H_{V_\pm}^{[3]})\in M_6(C^1(\mathcal{A}_3^\mathcal{T}))\subseteq  M_6(\mathcal{A}_3)$ and 
         \begin{equation*}
             \partial\bigl([P_{(\omega_1,\omega_2)}(H_{V_+}^{[3]})]_0,[P_{(\omega_1,\omega_2)}(H_{V_-}^{[3]})]_0\bigr)=\bigl[E_{\omega_2}(H_V^{[3]})\bigr]_1-\bigl[E_{\omega_1}(H_V^{[3]})\bigr]_1.
         \end{equation*}
         Therefore
         \begin{equation*}
             \#_{\omega_2,j}-\#_{\omega_1,j}=\big\langle\mathrm{Ch}^{\mathcal{A}_3}_{\{j,1\}}, [P_{(\omega_1,\omega_2)}(H_{V_+}^{[3]})]_0\big\rangle-\big\langle\mathrm{Ch}^{\mathcal{A}_3}_{\{j,1\}}, [P_{(\omega_1,\omega_2)}(H_{V_-}^{[3]})]_0\big\rangle.
         \end{equation*}
     \end{enumerate}
\end{theorem}
For $3d$ photonic crystals, there are the two directions $x_2,x_3$ parallel to the interface and correspondingly for each bulk gap $\omega$, let us define the number of edge  modes $\#_{\omega,2}$ in the $x_2$-direction and the number of edge  modes $\#_{\omega,3}$ in the $x_3$-direction by pairing the corresponding Chern cocycles $\mathrm{Ch}_{\{j\}}^{\mathcal{E}_3}$ with the edge  invariant $[E_\omega(H_V)]_1$.  
Part (ii) then expresses the difference between the edge  invariants of positive bulk gaps $\omega_1,\omega_2$ by the bulk invariants of the energy band between $\omega_1$ and $\omega_2$ analogously to the $2d$ case.  
This agrees with the results in the physics literature \cite{Dev1,Dev2,Liu}. 
\begin{proof}[Proof of Theorem~\ref{th: bulk interface 3D}]
    The proof is analogous to the one of Theorem~\ref{th: bulk interface correspondence for Maxwell}.  
    As in Lemma~\ref{lemma: properties of H_I}, one can check explicitly using the Fourier transform that $(H_\mathbb{I}^{[3]}+Ci)^{-1}+(H_\mathbb{I}^{[3]}-Ci)^{-1}\in M_6(\mathcal{A}_3^t)$ for all $C>0$.  
    Part (i) of Lemma~\ref{lemma: general version of argument} then establishes that $f(H_V^{[3]})\in M_6(\hat{\mathcal{A}}_3)$ and $f(H^{[3]}_{V_\pm})\in M_6(\mathcal{A}_3)$ for all $f\in C_0(\mathbb{R}\setminus\{0\})$.  
    This is enough to deal with the edge  invariants and the bulk invariants of all bulk bands except for the lowest one that touches zero.  
    Lastly one can use the same argument as in Proposition~\ref{prop: representatives in differentiabl subalgebra} to prove that both the edge  invariants and the bulk invariants lie in the respective domains of the relevant Chern characters.  
    In particular, for the interface invariant, note that by Lemma~\ref{lemma: suffient condition for C^1(A)}, it is enough to check partial differentiability in $k_2, k_3$ and joint continuity of these partial derivatives. 
\end{proof}

For a complete description of bulk-interface correspondence in the $3d$ case, one still needs to determine the edge  invariant in one bulk gap $\omega>0$. Part (ii) of Theorem~\ref{th: bulk interface 3D} can then be used to obtain all other edge  invariants. The problem is again to deal with the lowest bulk energy bands and in $3d$, we do not know of a suitable regularization of the Maxwell operator.  
Instead, in the remainder of this section, a layer stacking argument will be used (see {\it e.g.} \cite{Oo} for numerical results following a similar strategy) to express the numbers of edge  modes $\#_{\omega,j}$ by suitable Chern numbers, but unlike the $2d$ case, we do not define a $K_0$-class for the lowest energy band and therefore do not get a $K$-theoretic bulk-interface correspondence for this part.  

\vspace{.2cm}

Analogously to the $2d$ case, the Zak transform of $H_\mathbb{I}^{[3]}$ admits a direct integral decomposition
\begin{equation}
    \label{eq: Zak decomp 3D Maxwell}
    \mathcal{Z}H_\mathbb{I}^{[3]} \mathcal{Z}^*=\int_{[0,1]^3}^\oplus H_\mathbb{I}^{[3],k}dk,
\end{equation}
where for $k\in \mathbb{R}^3$, $H_\mathbb{I}^{[3],k}$ given by
\begin{equation*}
\begin{pmatrix}
        0&0&0& 0&i\partial_3-2\pi k_3 &-i\partial_2+2\pi k_2\\
        0&0&0& -i\partial_3+2\pi k_3& 0&i\partial_1-2\pi k_1\\
        0&0&0& i\partial_2-2\pi k_2& -i\partial_1+2\pi k_1&0\\
        0& -i\partial_3+2\pi k_3 & i\partial_2-2\pi k_2&0&0&0\\
        i\partial_3-2\pi k_3& 0& -i\partial_1+2\pi k_1&0&0&0\\
        -i\partial_2+2\pi k_2& i\partial_1-2\pi k_1& 0& 0& 0& 0
    \end{pmatrix}
\end{equation*}
is self-adjoint with a core given by the smooth functions on $[0,1]^3$ with periodic boundary conditions. 
With the unitaries $\mathcal{G}_n$ introduced in \eqref{eq: def of G}, one has (see {\it e.g.} \cite[Section 3.1]{dNL1})
\begin{equation}
    \label{eq: covariance usual 3D Maxwell}
    \mathcal{G}_n^*H_\mathbb{I}^{[3],k}\mathcal{G}_n=H_\mathbb{I}^{[3],k+n} \qquad \text{ for all } n\in\mathbb{Z}^3 \text{ and }k\in\mathbb{R}^3.
\end{equation}

For $k_3\in\mathbb{R}$ fixed, let us now set $\bigl(\tilde H_\mathbb{I}^{[3]}(k_3)\bigr)^{\tilde k}=\mathcal{G}_{(0,0,\tilde k_3)}^* H_\mathbb{I}^{[3],(\tilde k_1,\tilde k_2,k_3)}\mathcal{G}_{(0,0,\tilde k_3)}$ and consider the operator $\tilde H_\mathbb{I}^{[3]}(k_3)$ defined by
\begin{equation}
    \label{eq: def of H tilde}
    \mathcal{Z}\tilde{H}_\mathbb{I}^{[3]}(k_3)\mathcal{Z}^*
    =\int_{[0,1]^3}^\oplus \mathcal{G}_{(0,0,\tilde k_3)}^* H_\mathbb{I}^{[3],(\tilde k_1,\tilde k_2,k_3)}\mathcal{G}_{(0,0,\tilde k_3)}d\tilde k=\int_{[0,1]^3}^\oplus \bigl(\tilde H_\mathbb{I}^{[3]}(k_3)\bigr)^{\tilde k}d\tilde k.
\end{equation}
Note that due to \eqref{eq: covariance usual 3D Maxwell} and the explicit appearance of $\mathcal{G}_{(0,0,\tilde k_3)}$, this new operator also satisfies the equivariance relation
\begin{equation}
    \label{eq: covariance tilde Maxwell}
    \mathcal{G}_n^*\bigl(\tilde{H}_\mathbb{I}^{[3]}(k_3)\bigr)^{\tilde k}\mathcal{G}_n=\mathcal{G}_n^*\mathcal{G}_{(0,0,\tilde k_3)}^*H_\mathbb{I}^{[3],(\tilde k_1,\tilde k_2,k_3)}\mathcal{G}_{(0,0,\tilde k_3)}\mathcal{G}_n=\bigl(\tilde{H}_\mathbb{I}^{[3]}(k_3)\bigr)^{\tilde k+n}
\end{equation}
for all $n\in\mathbb{Z}^3$ and $\tilde k\in\mathbb{R}^3$.  
Therefore, $\tilde H_\mathbb{I}^{[3]}(k_3)$ is self-adjoint on $L^2(\mathbb{R}^3,\mathbb{C}^6)$ since it is unitarily equivalent to a direct integral of the self-adjoint operators $\mathcal{G}_{(0,0,\tilde k_3)}^* H_\mathbb{I}^{[3],(\tilde k_1,\tilde k_2,k_3)}\mathcal{G}_{(0,0,\tilde k_3)}$.  
For $V\in M_6(L^\infty(\mathbb{T}^3))$ resp. $V\in M_6(L^\infty_{\ap}(\mathbb{R}\times \mathbb{T}^2))$ satisfying Assumption~\ref{as: assumptions on V}, we will also again set
\begin{equation*}
    \tilde H_V^{[3]}(k_3)=V^{-\frac{1}{2}}\tilde H_\mathbb{I}^{[3]}(k_3)V^{-\frac{1}{2}}.
\end{equation*}
$\tilde H_V^{[3]}(k_3)$ is then again chiral with the unitary 
$J$ from \eqref{eq: chiral symmetry of Maxwell}. 

\vspace{.2cm}

The operator $\tilde H_V^{[3]}(k_3)$ corresponds to fixing the value of $k_3$ in the Zak decomposition of the usual $3d$ Maxwell operator $H_V^{[3]}$ and thus describes the layer with fixed $k_3$. By exchanging the role of the $x_2$ and $x_3$ direction (both of which are parallel to the interface), an analogous construction yields operators $\tilde H_V^{[3]}(k_2)$ corresponding to layers of fixed $k_2$. 
\begin{theorem}
    \label{th: bulk interface 3D lowest band}
    Suppose that $V\in M_6\bigl(L^\infty_{\ap}(\mathbb{R}\times \mathbb{T}^{2})\bigr)$  satisfies Assumption~\ref{as: assumptions on V}, set $(V_+,V_-)\coloneqq q(V)$ as in Lemma~\ref{lemma: q(V)},
    and let $\omega \in \rho(H_{V_+})\cap \rho(H_{V_-})$ with $\omega >0$.
    Then for $j\in\{2,3\}$,
    \begin{equation*}
    P_{(0,\omega)}\bigl(\tilde H_{V_\pm}(k_j)\bigr)\in M_6(\mathcal{A}_3) \qquad \text{ for all }k_j\in\mathbb{R}\setminus\mathbb{Z}
    \end{equation*}
    and $(0,1)\ni k_j\mapsto \bigl[P_{(0,\omega)}\bigl(\tilde H_{V_\pm}(k_j)\bigr)\bigr]_0\in K_0(\mathcal{A}_3)$ is constant.  
    Moreover, the number of edge  modes $\#_{\omega,2}$ defined in Theorem~\ref{th: bulk interface 3D} is equal to 
    \begin{equation}
        \label{eq: formula 3D number of interface modes}
        \bigl\langle\mathrm{Ch}_{\{2,1\}}^{\mathcal{A}_3},\bigl[P_{(0,\omega)}\bigl(\tilde H_{V_+}(k_3)\bigr)\bigr]_0\bigr\rangle-\bigl\langle\mathrm{Ch}_{\{2,1\}}^{\mathcal{A}_3}, \bigl[P_{(0,\omega)}\bigl(\tilde H_{V_-}(k_3)\bigr)\bigr]_0\bigr\rangle
    \end{equation}
    for every $k_3\in (0,1)$ and analogously $\#_{\omega,3}$ is equal to
    \begin{equation*}
\bigl\langle\mathrm{Ch}_{\{3,1\}}^{\mathcal{A}_3},\bigl[P_{(0,\omega)}\bigl(\tilde H_{V_+}(k_2)\bigr)\bigr]_0\bigr\rangle-\bigl\langle\mathrm{Ch}_{\{3,1\}}^{\mathcal{A}_3},\bigl[P_{(0,\omega)}\bigl(\tilde H_{V_-}(k_2)\bigr)\bigr]_0\bigr\rangle
    \end{equation*}
    for every $k_2\in (0,1)$.
\end{theorem}

\subsection{Proof of Theorem~\ref{th: bulk interface 3D lowest band}}

Only the case $j=2$ is dealt with as the argument for $j=3$ is analogous after exchanging the role for $x_2$ and $x_3$. Firstly, let $\idB \otimes \mathcal{Z}_{\parallel}$ be the partial Zak transform in the $x_2$ and $x_3$ direction parallel to the interface and $\mathcal{Z}_\perp \otimes \idB$ the partial Zak transform in the $x_1$ direction.
Then
\begin{align*}
\Bigl((\idB\otimes & \mathcal{Z}_{\parallel})\tilde H_V^{[3]}(k_3)(\idB\otimes\mathcal{Z}^*_{\parallel})\Bigr)(\tilde k_2,\tilde k_3)\\
&=(\idB\otimes\mathcal{Z}_{\parallel})V^{-\frac{1}{2}}(\mathcal{Z}_\perp\otimes\mathcal{Z}_{\parallel})^*\Bigl(\int_{[0,1]}^\oplus\mathcal{G}^*_{(0,0,\tilde k_3)}H_\mathbb{I}^{[3],(\tilde k_1,\tilde k_2,k_3)}\mathcal{G}_{(0,0,\tilde k_3)}d\tilde k_1\Bigr)(\mathcal{Z}_\perp\otimes\mathcal{Z}_{\parallel})V^{-\frac{1}{2}}(\idB\otimes\mathcal{Z}^*_{\parallel})\\
&=G_{\tilde k_3}^*(\idB\otimes\mathcal{Z}_{\parallel})V^{-\frac{1}{2}}(\mathcal{Z}_\perp\otimes\mathcal{Z}_{\parallel})^*\Bigl(\int_{[0,1]}^\oplus H_\mathbb{I}^{[3],(\tilde k_1,\tilde k_2,k_3)}d\tilde k_1\Bigr)(\mathcal{Z}_\perp\otimes\mathcal{Z}_{\parallel})V^{-\frac{1}{2}}(\idB\otimes\mathcal{Z}^*_{\parallel})G_{\tilde k_3}\\
&=G_{\tilde k_3}^*\Bigl((\idB\otimes \mathcal{Z}_{\parallel})H_V^{[3]}(\idB\otimes \mathcal{Z}^*_{\parallel})\Bigr)(\tilde k_2, k_3)G_{\tilde k_3},
\end{align*}
where 
\[
    G_{\tilde k_3}:\psi \mapsto e^{2\pi i \tilde k_3x_3}\psi(x)
\]
is unitary on $L^2(\mathbb{R}\times [0,1]^2,\mathbb{C}^6)$ and commutes with $(\idB\otimes\mathcal{Z}_{\parallel})V^{-\frac{1}{2}}(\idB\otimes\mathcal{Z}_{\parallel})^*$ due to $V\in M_6(L_{\ap}^\infty(\mathbb{R}\times \mathbb{T}^2))$. Now bounded continuous functional calculus guarantees that 
\begin{align*}
    G_{\tilde k_3}^*\Bigl((\idB\otimes\mathcal{Z}_{\parallel})e^{2\pi i\theta_\omega(H_V^{[3]})}(\idB\otimes\mathcal{Z}_{\parallel}^*)\Bigr)(\tilde k_2,k_3)G_{\tilde k_3}
     =\Bigl((\idB\otimes\mathcal{Z}_{\parallel})e^{2\pi i\theta_\omega(\tilde H_V^{[3]}(k_3))}(\idB\otimes\mathcal{Z}^*_{\parallel})\Bigr)(\tilde k_2,\tilde k_3).
\end{align*}
With \eqref{eq: winding number pairing}, part (i) of Theorem~\ref{th: bulk interface 3D} and
\[
\bigl((k_2,k_3)\mapsto U_\omega(k_2,k_3)\bigr)\coloneqq (\idB \otimes \mathcal{Z}_{\parallel})e^{2\pi i \theta_\omega(H_V^{[3]})}(\idB\otimes \mathcal{Z}^*_{\parallel}),
\]
one then has 
\begin{align}
    \#_{\omega,2}
    & 
    =\bigl\langle\mathrm{Ch}_{\{2\}}^{\mathcal{E}_3},[E_\omega(H_V^{[3]})]_1\bigr\rangle
        \nonumber
\\
&
=\frac{i}{2\pi}\int_{[0,1]^2}\mathrm{tr}\bigl(\bigl(U_\omega(k_2,k_3)^*-\mathbb{I}\bigr)\nabla_2U_\omega(k_2,k_3)\bigr)d(k_2,k_3)
    \label{eq: layer decomp winding number}
    \\
    &
    =\frac{i}{2\pi}\int_{(0,1)}dk_3\int_{[0,1]^2}d(\tilde k_2,\tilde k_3) \,\mathrm{tr}\bigl(G_{\tilde k_3}^*\bigl(U_\omega(\tilde k_2,k_3)^*-\mathbb{I}\bigr)\nabla_2U_\omega(\tilde k_2,k_3)G_{\tilde k_3}\bigr)
    \nonumber
    \\
    &
    =\int_{(0,1)}dk_3\bigl\langle\mathrm{Ch}_{\{2\}}^{\mathcal{E}_3},[e^{2\pi i\theta_\omega(\tilde H_V^{[3]}(k_3))}]_1\bigr\rangle .
    \nonumber
    \end{align}
Note that since $G_{\tilde k_3}$ is unitary for each $\tilde k_3$, the integrand is constant in $\tilde k_3$. 
In the remainder of this proof, it will first be shown that for each fixed $k_3\in \mathbb{R}\setminus\mathbb{Z}$, the bulk-interface correspondence for the self-adjoint operator $\tilde H_V^{[3]}(k_3)$ holds which, in particular, entails 
\begin{align}
    \bigl\langle & \mathrm{Ch}_{\{2\}}^{\mathcal{E}_3},[e^{2\pi i\theta_\omega(\tilde H_V^{[3]}(k_3))}]_1\bigr\rangle
    \nonumber
    \\
    & =\bigl\langle\mathrm{Ch}_{\{2,1\}}^{\mathcal{A}_3},\bigl[P_{(0,\omega)}(\tilde H_{V_+}^{[3]}(k_3))\bigr]_0\bigr\rangle-\bigl\langle\mathrm{Ch}_{\{2,1\}}^{\mathcal{A}_3},\bigl[P_{(0,\omega)}(\tilde H_{V_-}^{[3]}(k_3))\bigr]_0\bigr\rangle.
    \label{eq: numerical 3D invar}
\end{align}
Secondly, it will be shown that the right hand side is independent of $k_3$. Combining this with \eqref{eq: layer decomp winding number} then yields \eqref{eq: formula 3D number of interface modes} as claimed. 

\vspace{.2cm}

To establish the bulk-interface correspondence for $\tilde H_V^{[3]}(k_3)$, let us again first investigate when the functional calculus of the free case $\tilde H_\mathbb{I}^{[3]}(k_3)$ lies in the relevant algebras and then use Lemma~\ref{lemma: general version of argument} to deal with general $V$.  
The free case of the usual Maxwell Hamiltonian could easily be handled by the Fourier transform (see Lemma~\ref{lemma: properties of H_I}), but this is not useful for $\tilde H_\mathbb{I}^{[3]}(k_3)$. 
Instead, a somewhat lengthy computation in the Zak representation is carried out. 
\begin{lemma}
    \label{lemma: spectral decomp of 3D}
    For $k_3\in \mathbb{R}$ fixed, consider the self-adjoint operator $\tilde H_\mathbb{I}^{[3]}(k_3)$ defined in \eqref{eq: def of H tilde} with the direct integral decomposition 
    \begin{equation*}
        \mathcal{Z}\tilde H_\mathbb{I}^{[3]}(k_3)\mathcal{Z}^*=\int_{[0,1]^3}^\oplus \bigl(\tilde H_\mathbb{I}^{[3]}(k_3)\bigr)^{\tilde k}d\tilde k \qquad \text{ where }\bigl(\tilde H_\mathbb{I}^{[3]}(k_3)\bigr)^{\tilde k}=\mathcal{G}_{(0,0,\tilde k_3)}^* \bigl(H_\mathbb{I}^{[3],(\tilde k_1,\tilde k_2,k_3)}\bigr)\mathcal{G}_{(0,0,\tilde k_3)}.
    \end{equation*}
    \begin{enumerate}
    \item[(i)] $\sigma\bigl(\bigl(\tilde H_\mathbb{I}^{[3]}(k_3)\bigr)^{\tilde k}\bigr)=\{0\}\cup \bigl\{\pm 2\pi \sqrt{(\tilde k_1+m_1)^2+(\tilde k_2+m_2)^2+(k_3+m_3)^2}\,:\,m\in\mathbb{Z}^3\bigr\}$ for every $\tilde k\in\mathbb{R}^3$
    and thus 
    \begin{equation}
        \label{eq: claim spectrum tildeH}
        \sigma\bigl(\tilde H_\mathbb{I}^{[3]}(k_3)\bigr)=\{0\}\cup\bigl\{\pm2\pi\sqrt{k_1^2+k_2^2+(k_3+n)^2}\,:\,k_1,k_2\in \mathbb{R}, n\in\mathbb{Z}\bigr\}
    \end{equation}
    has a gap directly above and below $0$ if $k_3\notin\mathbb{Z}$.  
    Moreover, for $a=(a_1,a_2,a_3)\in \mathbb{R}^3$ with $a_3\ne 0$, the vectors 
        \begin{align*}
        &e_1(a)=\frac{1}{|a|}\bigl(a_1,a_2,a_3,0,0,0\bigr)\\
        &e_2(a)=\frac{1}{|a|}\bigl(0,0,0,a_1,a_2,a_3\bigr)\\
        &e_3(a)=\frac{1}{\sqrt{2a_1^2+2a_3^2}}\Bigl(-\frac{a_1a_2}{|a|},\frac{a_1^2+a_3^2}{|a|},-\frac{a_2a_3}{|a|},-a_3,0,a_1\Bigr)\\
        &e_4(a)=\frac{1}{\sqrt{2a_1^2+2a_3^2}}\Bigl(a_3,0,-a_1,-\frac{a_1a_2}{|a|},\frac{a_1^2+a_3^2}{|a|},-\frac{a_2a_3}{|a|}\Bigr)\\
        &e_5(a)=\frac{1}{\sqrt{2a_1^2+2a_3^2}}\Bigl(\frac{a_1a_2}{|a|},-\frac{a_1^2+a_3^2}{|a|},\frac{a_2a_3}{|a|},-a_3,0,a_1\Bigr)\\
        &e_6(a)=\frac{1}{\sqrt{2a_1^2+2a_3^2}}\Bigl(-a_3,0,a_1,-\frac{a_1a_2}{|a|},\frac{a_1^2+a_3^2}{|a|},-\frac{a_2a_3}{|a|}\Bigr)
        \end{align*}
    form an orthonormal basis of $\mathbb{C}^6$ and the maps $\{a_3\ne 0\}\ni a\mapsto e_j(a)$ are continuous.  
    With $\psi_m^{\tilde k_3}=([0,1]^3\ni x\mapsto e^{2\pi i(m\cdot x-\tilde k_3x_3)})\in L^2([0,1]^3)$ for $m\in\mathbb{Z}^3$, $k_3\notin\mathbb{Z}$ and $\tilde k\in \mathbb{R}^3$ fixed, the set
    \begin{equation*}
        \bigl\{e_j(\tilde k_1+m_1,\tilde k_2+m_2,k_3+m_3)\psi_m^{\tilde k_3}\,:\,m\in\mathbb{Z}^3, j\in\{1,...,6\}\bigr\}  
    \end{equation*}
    is then an orthonormal basis of $L^2([0,1]^3,\mathbb{C}^6)$ consisting of eigenvectors of $\bigl(\tilde H_\mathbb{I}^{[3]}(k_3)\bigr)^{\tilde k}$ with eigenvalue $\lambda_j(\tilde k,m,k_3)$, where
    \begin{equation*}
        \lambda_j(\tilde k, m,k_3)=\begin{cases}
            0, & j\in\{1,2\},\\
            -2\pi \sqrt{(\tilde k_1+m_1)^2+(\tilde k_2+m_2)^2+(k_3+m_3)^2}, & j\in\{3,4\},\\
            2\pi \sqrt{(\tilde k_1+m_1)^2+(\tilde k_2+m_2)^2+(k_3+m_3)^2}, & j\in\{5,6\}.\\
        \end{cases}
    \end{equation*}
    \item[(ii)] If $k_3\notin \mathbb{Z}$ and $f\in C_0(\mathbb{R})$, then 
    \begin{equation*}
        f\bigl(\tilde H_\mathbb{I}^{[3]}(k_3)\bigr)-f(0)P_{\{0\}}\bigl(\tilde H_\mathbb{I}^{[3]}(k_3)\bigr)\in M_6(\mathcal{A}_3)\subseteq M_6(\hat{\mathcal{A}_3}). 
    \end{equation*}
    \item[(iii)] If $k_3\notin\mathbb{Z}$, then $\tilde k\mapsto \bigl((\tilde H_\mathbb{I}^{[3]}(k_3))^{\tilde k}+i\bigr)^{-1}$ is continuous in operator norm and 
    \begin{equation*}
        \bigl(\tilde H_\mathbb{I}^{[3]}(k_3)+i\bigr)^{-1} \in M_6\bigl(\mathcal{M}(\mathcal{A}_3)\bigr)\subseteq M_6\bigl(\mathcal{M}(\hat{\mathcal{A}_3})\bigr)
    \end{equation*}
    \end{enumerate}
\end{lemma}
The main point is that for $k_3\in\mathbb{R}\setminus\mathbb{Z}$, the self-adjoint operator $\tilde H_\mathbb{I}^{[3]}(k_3)$ has gaps directly above and below zero. Analogously to the $2d$ case, this is crucial for establishing that certain operators constructed from functional calculus actually lie in the relevant $C^*$-algebras (see part (ii)) because it isolates the infinite dimensional kernel from the rest of the spectrum. 
That does not work for $k_3\in\mathbb{Z}$, which is the reason why one cannot formulate a $K$-theoretic bulk-interface correspondence for the lowest band of the usual $3d$ Maxwell Hamiltonian with these C*-algebras and instead have to resort to this layer stacking construction. 
\begin{proof}[Proof of Lemma~\ref{lemma: spectral decomp of 3D}]
    Part (i) is an explicit computation similar to the one carried out in \cite[Lemma A.4]{dNL1}. Note that it suffices to check things for $\tilde k=(\tilde k_1,\tilde k_2,0)$ due to the unitary equivalence
    \begin{equation*}
        \bigl(\tilde H_\mathbb{I}^{[3]}(k_3)\bigr)^{(\tilde k_1,\tilde k_2,\tilde k_3)}=\mathcal{G}_{(0,0,\tilde k_3)}^*\bigl(\tilde H_\mathbb{I}^{[3]}(k_3)\bigr)^{(\tilde k_1,\tilde k_2,0)}\mathcal{G}_{(0,0,\tilde k_3)},
    \end{equation*}
    which immediately determines the dependence of the eigenfunctions on $\tilde k_3$ and the fact that $\sigma\bigl(\bigl(\tilde H_\mathbb{I}^{[3]}(k_3)\bigr)^{(\tilde k_1,\tilde k_2,\tilde k_3)}\bigr)$ is independent of $\tilde k_3$. 

\vspace{.2cm}

    Now fix $k_3\in\mathbb{R}\setminus\mathbb{Z}$; then $\tilde H_\mathbb{I}^{[3]}(k_3)$ has gaps directly above and below zero and thus it suffices to show $g(\tilde H_\mathbb{I}^{[3]}(k_3))\in M_6(\mathcal{A}_3)$ for all $g\in C_0(\mathbb{R}\setminus\{0\})$ to establish (ii).     For such $g$, one has
    \begin{equation*}
        \mathcal{Z}g\bigl(\tilde H_\mathbb{I}^{[3]}(k_3)\bigr)\mathcal{Z}^*=g\bigl(\mathcal{Z}\tilde H_\mathbb{I}^{[3]}(k_3)\mathcal{Z}^*\bigr)=\Bigl(\mathbb{R}^3\ni \tilde k\mapsto g\bigl((\tilde H_\mathbb{I}^{[3]}(k_3))^{\tilde k}\bigr)\Bigr).
    \end{equation*}
    Therefore, by Proposition~\ref{prop: Bloch-Floquet rep}, one needs to show that 
    \begin{equation}
        \label{eq: claim Zak rep in algebra}
        \Bigl(\mathbb{R}^3\ni \tilde k\mapsto g\bigl((\tilde H_\mathbb{I}^{[3]}(k_3))^{(\tilde k)}\bigr)\Bigr)\in C_\mathcal{G}\bigl(\mathbb{R}^3, K(L^2([0,1]^3,\mathbb{C}^6))\bigr). 
    \end{equation}
    Firstly, if $g$ additionally has compact support, then part (i) guarantees that $g\bigl((\tilde H_\mathbb{I}^{[3]}(k_3))^{\tilde k}\bigr)$ has finite rank for each fixed $\tilde k$ and the $\tilde k$ dependence is continuous.  
    Moreover, it follows from \eqref{eq: covariance tilde Maxwell} that 
    \begin{equation*}
        \mathcal{G}_n^* g\bigl((\tilde H_\mathbb{I}^{[3]}(k_3))^{\tilde k}\bigr)\mathcal{G}_n=g\bigl((\tilde H_\mathbb{I}^{[3]}(k_3))^{\tilde k+n}\bigr)
    \end{equation*}
    and hence one indeed has $\eqref{eq: claim Zak rep in algebra}$.  
    Lastly $g(\tilde H_\mathbb{I}^{[3]}(k_3))\in M_6(\mathcal{A}_3)$ for general $g\in C_0(\mathbb{R}\setminus\{0\})$ follows by uniformly approximating $g$ by compactly supported continuous functions. 
    
\vspace{.1cm}

    For (iii), note that 
    \begin{equation*}
        \bigl(\tilde H_\mathbb{I}^{[3]}(k_3)+i\bigr)^{-1}=-iP_{\{0\}}\bigl(\tilde H_\mathbb{I}^{[3]}(k_3)\bigr)+\Bigl(\bigl(\tilde H_\mathbb{I}^{[3]}(k_3)+i\bigr)^{-1}+iP_{\{0\}}\bigl(\tilde H_\mathbb{I}^{[3]}(k_3)\bigr)\Bigr),
    \end{equation*}
    where $\bigl(\tilde H_\mathbb{I}^{[3]}(k_3)+i\bigr)^{-1}+iP_{\{0\}}\bigl(\tilde H_\mathbb{I}^{[3]}(k_3)\bigr)\in M_6(\mathcal{A}_3)\subseteq M_6(\mathcal{M}(\mathcal{A}_3))$ by (ii).  
    Let us claim that 
    \begin{equation*}
        \mathcal{Z}P_{\{0\}}(\tilde H_\mathbb{I}^{[3]}(k_3))\mathcal{Z}^*=\bigl(\mathbb{R}^3\ni \tilde k\mapsto P_{\{0\}}\bigl((\tilde H_\mathbb{I}^{[3]}(k_3))^{\tilde k}\bigr)\bigr)
    \end{equation*}
    is a continuous function of bounded operators satisfying the equivariance relation 
    \begin{equation}
    \label{eq: kernel convariance claim}
    P_{\{0\}}\bigl((\tilde H_\mathbb{I}^{[3]}(k_3))^{\tilde k+n}\bigr)=\mathcal{G}_n^*P_{\{0\}}\bigl((\tilde H_\mathbb{I}^{[3]}(k_3))^{\tilde k}\bigr)\mathcal{G}_n 
    \qquad \text{ for all } n\in\mathbb{Z}^3 \text{ and }\tilde k\in \mathbb{R}^3.
    \end{equation}
    This makes $\mathcal{Z}P_{\{0\}}(\tilde H_\mathbb{I}^{[3]}(k_3))\mathcal{Z}^*$ a multiplier of $M_6(C_\mathcal{G}(\mathbb{R}^3, K(L^2([0,1]^3))))=\mathcal{Z}M_6(\mathcal{A}_3)\mathcal{Z}^*$.  
    But by (i), $P_{\{0\}}\bigl((\tilde H_\mathbb{I}^{[3]}(k_3))^{\tilde k}\bigr)$ is the orthogonal projection onto the closure of
    \begin{equation}
        \label{eq: expression kernel span}
        \mathrm{span}\bigl\{e_j(\tilde k_1+m_1,\tilde k_2+m_2,k_3+m_3)\psi_m^{\tilde k_3}\,:\,\,m\in\mathbb{Z}^3, \;j\in\{1,2\}\bigr\}
    \end{equation}
    and one can check from the explicit form of the $e_j$ that for $k_3\notin\mathbb{Z}$, this indeed yields a continuous function of bounded linear maps.  
    The equivariance follows again from \eqref{eq: covariance tilde Maxwell}. 
\end{proof}
\begin{lemma}
    \label{lemma: tilde H affiliated}
    For every $k_3\in\mathbb{R}\setminus\mathbb{Z}$, $\tilde H_{V_\pm}^{[3]}(k_3)$ is affiliated with $M_6(\mathcal{A}_3)$ and $\tilde H_V^{[3]}(k_3)$ is affiliated with $M_6(\hat{\mathcal{A}}_3)$.  
    Moreover, 
    \begin{equation*}
    q\bigl(\tilde H_V^{[3]}(k_3)\bigr)=\bigl(\tilde H_{V_+}^{[3]}(k_3), \tilde H_{V_-}^{[3]}(k_3)\bigr). 
    \end{equation*}
\end{lemma}
\begin{proof} 
   Let us start with the affiliation of $\tilde H_{V_\pm}^{[3]}(k_3)$. 
   By \cite[Lemma 2.6(iii)]{KSt}, it suffices to show that $(\tilde H_{V_\pm}^{[3]}(k_3)+i)^{-1}\in M_6(\mathcal{M}(\mathcal{A}_3))$ and that 
   \[D_{\mathcal{A}_3}(\tilde H_{V_\pm}^{[3]}(k_3))=\{A\in M_6(\mathcal{A}_3)| \tilde H_{V_\pm}^{[3]}(k_3)A\in M_6(\mathcal{A}_3)\}\] is dense in $M_6(\mathcal{A}_3)$. 
    Lemma \ref{lemma: spectral decomp of 3D} establishes that 
   \[
       \tilde k\mapsto \bigl(\bigl(\tilde H_\mathbb{I}^{[3]}(k_3)\bigr)^{\tilde k}+i\bigr)^{-1}
   \]
   is equivariant and continuous in operator norm. 
   Hence Lemma \ref{lemma: Zak condition affiliation} guarantees that $\tilde H_\mathbb{I}^{[3]}(k_3)$ is affiliated with both $M_6(\mathcal{A}_3)$ and $M_6(\hat{\mathcal{A}}_3)$. 
   In particular, $(\tilde H_\mathbb{I}^{[3]}(k_3)+i)^{-1}\in M_6(\mathcal{M}(\mathcal{A}_3))$ and $D_{\mathcal{A}_3}(\tilde H_\mathbb{I}^{[3]}(k_3))$ is dense in $M_6(\mathcal{A}_3)$.    One can now  rewrite the resolvent as in the proof of Lemma~\ref{lemma: Maxwell operators are affiliated} and use the fact that $V_\pm\in M_6(\mathcal{M}(\mathcal{A}_3))$ by Lemma~\ref{lemma: V is multiplier} to conclude that indeed also $ (\tilde H_{V_\pm}^{[3]}(k_3)+i)^{-1}\in M_6(\mathcal{M}(\mathcal{A}_3))$. 
    Moreover, by definition $V_\pm^{\frac{1}{2}}D_{\mathcal{A}_3}(\tilde H_\mathbb{I}^{[3]}(k_3))\subseteq D_{\mathcal{A}_3}(\tilde H_{V_\pm}^{[3]}(k_3))$ and as $V_\pm^{\frac{1}{2}}$ is an invertible multiplier of $M_6(\mathcal{A}_3)$, this already establishes that $D_{\mathcal{A}_3}(\tilde H_{V_\pm}^{[3]}(k_3))$ is dense in $M_6(\mathcal{A}_3)$. 
    
\vspace{.1cm}

    An analogous argument using that $V\in \mathcal{M}(M_6(\hat{\mathcal{A}}_3))$ due to Lemma \ref{lemma: V is multiplier} also proves that $\tilde H_V^{[3]}(k_3)$ is affiliated with $M_6(\hat{\mathcal{A}}_3)$. 
    Lastly, the proof of $q\bigl(\tilde H_V^{[3]}(k_3)\bigr)=\bigl(\tilde H_{V_+}^{[3]}(k_3), \tilde H_{V_-}^{[3]}(k_3)\bigr)$ works exactly like the one of Lemma~\ref{lemma: q(H_V^{[d]})}.     
\end{proof}

\begin{proof}[Proof of Theorem~\ref{th: bulk interface 3D lowest band}]
Now due to Lemmas~\ref{lemma: spectral decomp of 3D} and~\ref{lemma: tilde H affiliated},  Lemma~\ref{lemma: general version of argument} is applicable and yields that for fixed $k_3\in \mathbb{R}\setminus\mathbb{Z}$ and $f\in C_0(\mathbb{R}\setminus\{0\})$
\begin{equation}
    \label{eq: functional calc tilde}
    f\bigl(\tilde H_{V_\pm}(k_3)\bigr)\in M_6(\mathcal{A}_3)\;\;\text{ and }\;\;f\bigl(\tilde H_{V}(k_3)\bigr)\in M_6(\hat{\mathcal{A}}_3).
\end{equation}
This allows us to obtain a bulk-interface correspondence for $\tilde H_V^{[3]}(k_3)$ for $k_3\in \mathbb{R}\setminus\mathbb{Z}$ fixed.   Note first that by \eqref{eq: Zak decomp 3D Maxwell}, $\omega \in \rho (H_{V_\pm}^{[3]})$ implies that $\omega \in \rho \bigl((H_{V_\pm}^{[3]})^{k}\bigr)$ for all $k$. 
But by \eqref{eq: def of H tilde} and unitarity of $\mathcal{G}_{(0,0,\tilde k_3)}$, this also implies that 
\begin{equation*}
\omega \in \rho\bigl((\tilde H_{V_\pm}^{[3]}(k_3))^{\tilde k}\bigr)=\rho\bigl(\mathcal{G}_{(0,0,\tilde k_3)}^*(H_{V_\pm}^{[3]})^{(\tilde k_1,\tilde k_2,k_3)}\mathcal{G}_{(0,0,\tilde k_3)}\bigr) \qquad \text{ for all }\tilde k\in\mathbb{R}^3. 
\end{equation*}
Therefore, \eqref{eq: functional calc tilde} guarantees that  $P_{(0,\omega)}\bigl(\tilde H_{V_\pm}(k_3)\bigr)\in M_6(\mathcal{A}_3)$ for each $k_3\in\mathbb{R}\setminus\mathbb{Z}$ as claimed. 

\vspace{.1cm}

Now \eqref{eq: functional calc tilde} also allows us to again define the edge  invariant of $\tilde H_V^{[3]}(k_3)$ as $[E_\omega(\tilde H_V^{[3]}(k_3))]_1=[\exp(2\pi i\theta_\omega(\tilde H_V^{[3]}(k_3)))]_1\in K_1(\mathcal{E}_3)$ with some $\theta_\omega\in C(\mathbb{R}, \mathbb{R})$ satisfying $\theta_\omega(t)=0$ for $t\leq\omega_-$ and $\theta_\omega(t)=1$ for $t\geq\omega_+$ just as in part (i) of Theorem~\ref{th: bulk interface correspondence for Maxwell}.  
As $\tilde H_V^{[3]}(k_3)$ is also chiral, running the same argument as in the proof of part (ii) of Theorem~\ref{th: bulk interface correspondence for Maxwell} yields
\begin{equation}
    \label{eq: bulk interface correspondence tilde}
    \bigl[E_\omega(\tilde H_V ^{[3]}(k_3))\bigr]_1=\partial_h\bigl([P_{(0,\omega)}(\tilde H_{V_+}^{[3]}(k_3))]_0-[P_{(0,\omega)}(\tilde H_{V_-}^{[3]}(k_3))]_0\bigr),
\end{equation}
where $\partial_h$ is the exponential map of the short exact sequence \eqref{eq: short exact halfspace}.  
After pairing with the Chern cocycles and using Theorem~\ref{th: duality of chern pairings}, it follows that \eqref{eq: numerical 3D invar} holds. 

\vspace{.1cm}

To establish \eqref{eq: formula 3D number of interface modes}, it remains to prove that 
\begin{equation}
    \label{eq: claim continuity in k_3}
    (0,1)\ni k_3\mapsto P_{(0,\omega)}\bigl(\tilde H_{V_\pm}(k_3)\bigr)\in M_6(\mathcal{A}_3)
\end{equation}
is continuous.  
First note that by \eqref{eq: def of H tilde}, $\mathbb{R}\ni k_3\mapsto \tilde H_{V_\pm}^{[3]}(k_3)$ is a self-adjoint analytic family of type A in the sense of Kato \cite{Kat}.  
In particular, \cite[Section VII.1 Theorem 1.3]{Kat} guarantees that $k_3\mapsto (\tilde H_{V_\pm}^{[3]}(k_3)+i)^{-1}$ is continuous in operator norm. 
But combining Lemma \ref{lemma: spectral decomp of 3D} with part (ii) of Lemma \ref{lemma: general version of argument} implies that $\omega \in \rho (\tilde H_{V_\pm}^{[3]}(k_3))$ and $(0,2\pi \mathrm{dist}(k_3,\mathbb{Z})\|V_\pm^{\frac{1}{2}}\|^{-2})\subseteq \rho (\tilde H_{V_\pm}^{[3]}(k_3))$ for all $k_3\in \mathbb{R}\setminus\mathbb{Z}$. 
Then the same Stone-Weierstrass type argument as in the proof of Lemma~\ref{lemma: functional calc for Maxwell zero at zero}  shows that $(0,1)\ni k_3\mapsto P_{(0,\omega)}(\tilde H_{V_\pm}^{[3]}(k_3))$ is continuous in operator norm as well. 
\end{proof}

\appendix

\section{Appendix}

\subsection{Operators affiliated with a $C^*$-algebra}
\label{app-Affiliated}

This appendix collects some facts about the notion of affiliation of unbounded operators with $C^*$-algebras introduced in \cite{Wor1} and \cite{Wor2}. For the present purposes, it is enough to consider the special case where $\mathcal{B}_1,\mathcal{B}_2$  are non-degenerate $C^*$-subalgebras of $B(\mathcal{H}_{1})$ and $B(\mathcal{H}_2)$ respectively for Hilbert spaces $\mathcal{H}_{1,2}$ (see \cite[Examples 3 and 4]{Wor1}).  
In this situation, a self-adjoint (possibly unbounded) operator $T$ on $\mathcal{H}_1$ is called affiliated with $\mathcal{B}_1$ if the bounded transform
\begin{equation*}
    F(T)=T(\mathbb{I}+T^*T)^{-\frac{1}{2}}
\end{equation*}
lies in the multiplier algebra $\mathcal{M}(\mathcal{B}_1)$ and $(1+T^*T)^{-\frac{1}{2}}\mathcal{B}_1$ is dense in $\mathcal{B}_1$.

\vspace{.2cm}

Now if $\phi:\mathcal{B}_1\rightarrow\mathcal{B}_2$ is a *-homomorphism  for which $\phi(\mathcal{B}_1)\mathcal{B}_2$ is dense in $\mathcal{B}_2$, then there is a unique *-homomorphism $\mathcal{M}(\mathcal{B}_1)\rightarrow\mathcal{M}(\mathcal{B}_2)$, also denoted by $\phi$ in the following, that extends $\phi$ (see {\it e.g.} \cite{Wor1}) determined by 
\begin{equation*}
    \phi(x)\bigl(\phi(b_1)b_2\bigr)=\phi(xb_1)b_2\qquad \text{ for all }b_1\in\mathcal{B}_1,\;b_2\in\mathcal{B}_2,\; x\in \mathcal{M}(\mathcal{B}_1)\,.
\end{equation*}
The assumption $\phi(\mathcal{B}_1)\mathcal{B}_2\subseteq \mathcal{B}_2$ dense is, in particular, automatically satisfied if $\phi$ is surjective. If $\mathcal{B}_{1,2}$ are separable, then \cite[Proposition 3.12.10]{Ped} shows that also the extension $\phi:\mathcal{M}(\mathcal{B}_1)\rightarrow\mathcal{M}(\mathcal{B}_2)$ is surjective if $\phi$ is surjective.

\begin{proposition}
    \label{prop: facts affiliated}
    Let $T$ be a self-adjoint operator on $\mathcal{H}_1$ that is affiliated with $\mathcal{B}_1$. 
    \begin{enumerate}
        \item[(i)]  \cite[Theorem 1.2 and Theorem 1.4]{Wor1}
        For each $T$ one can define a (possibly unbounded) self-adjoint operator $\phi(T)$ on $\mathcal{H}_2$, which is affiliated with $\mathcal{B}_2$. The associated map $T\mapsto \phi(T)$ agrees with  the above extension $\phi:\mathcal{M}(\mathcal{B}_1)\rightarrow \mathcal{M}(\mathcal{B}_2)$ for multipliers $T\in\mathcal{M}(\mathcal{B}_1)$. Both extensions are just denoted by $\phi$.  
        Moreover, it satisfies $F(\phi(T))=\phi(F(T))$ \cite[Theorem 1.4]{Wor2}. 
        \item[(ii)] \cite[Theorem 1 and below]{Wor2}
        The usual bounded functional calculus of $T=T^*$ on $\Hh_1$ provides a map $C_b(\mathbb{R})\rightarrow\mathcal{M}(\mathcal{B}_1)$ which satisfies $\phi\bigl(f(T)\bigr)=f\bigl(\phi(T)\bigr)$ for all $f\in C_b(\mathbb{R})$.
    \end{enumerate}
\end{proposition}

\subsection{Bloch-Floquet version of the Chern cocycles}
\label{app-BlochFlo}

The construction of the Chern cocycles in Section~\ref{sec: duality of Chern} was based on the use of the strongly continuous $\RM^d$-action $\beta:\mathbb{R}^d\rightarrow {\rm Aut}(\mathcal{A}_d)$ given by translation in the Zak representation $\mathcal{Z}\pi_0(\mathcal{A}_d)\mathcal{Z}^*=C_\mathcal{G}\bigl(\mathbb{R}^d, K(L^2([0,1]^d))\bigr)$ (see \eqref{eq: dual action in Zak} and Proposition~\ref{prop: Bloch-Floquet rep}) as it arises as the dual action on the crossed product $\mathcal{A}_d=C(\mathbb{T}^d)\rtimes _\alpha \mathbb{R}^d$. It is thus well-suited for proving duality results like Theorem~\ref{th: duality of chern pairings}, but it is also natural to consider the strongly continuous action $\tilde \beta :\mathbb{R}^d\rightarrow {\rm Aut}(\mathcal{A}_d)$ that acts by translation in the Bloch-Floquet representation $\mathcal{B}\pi_0(\mathcal{A}_d)\mathcal{B}^*=C\bigl(\mathbb{T}^d, K(L^2([0,1]^d))\bigr)$ instead of the Zak representation, that is
\begin{equation*}
    \mathcal{B}\pi_0(\tilde \beta _r(f))\mathcal{B}^*=\bigl(\mathbb{T}^d\ni k\mapsto (\mathcal{B}\pi_0(f)\mathcal{B}^*)(k+r)\bigr)\qquad \text{ for }f\in\mathcal{A}_d \text{ and }r\in\mathbb{R}^d. 
\end{equation*}
These two actions are related by 
\begin{equation}
    \label{eq: relation beta and beta tilde} 
    \mathcal{Z}\pi_0(\tilde\beta_r(f))\mathcal{Z}^*=\bigl(\mathbb{R}^d\ni k\mapsto \mathcal{G}_r\bigl(\mathcal{Z}\pi_0(f)\mathcal{Z}^*\bigr)(k+r)\mathcal{G}_r^*\bigr)= \mathcal{G}_r\bigl(\mathcal{Z}\pi_0(\beta _r(f))\mathcal{Z}^*\bigr)\mathcal{G}_r^*
\end{equation}
for $f\in \mathcal{A}_d$ and $r\in\mathbb{R}^d$ where $\mathcal{G}_r$ are the unitaries introduced in \eqref{eq: def of G}. Thus, in Zak representation, $\beta$ and $\tilde \beta$ differ by the uniformly continuous action $\gamma:\mathbb{R}^d\rightarrow {\rm Aut}\bigl(C_\mathcal{G}\bigl(\mathbb{R}^d, K(L^2([0,1]^d))\bigr)\bigr)$ given by 
\begin{equation*}
    \gamma_r\bigl(k\mapsto A(k)\bigr)=\bigl(k\mapsto \mathcal{G}_rA(k)\mathcal{G}_r^*\bigr)=\mathcal{G}_r\bigl(k\mapsto A(k)\bigr)\mathcal{G}_r^*.
\end{equation*}
By cyclicity of the trace, $\gamma$ also restricts to an isometric group action on the Banach algebra $(\mathcal{A}^\mathcal{T}_d, \|\cdot\|_\mathcal{T})$ by automorphisms which is, moreover, also
uniformly continuous for the norm $\|\cdot\|_\mathcal{T}$. 
Indeed for $A=(k\mapsto A(k))\in \pi_\mathcal{Z}(\mathcal{A}_d^\mathcal{T})\subseteq C_\mathcal{G}(\mathbb{R}^d, K(L^2([0,1]^d)))$, one has
\begin{align*}
    \mathcal{T}(|\gamma_r(A)-A|)
    & 
    =\int_{[0,1]^d}\mathrm{tr}\bigl(\big|\mathcal{G}_r^*A(k)\mathcal{G}_r-A(k)\big|\bigr)dk
    \\
    & \leq \int_{[0,1]^d}\mathrm{tr}\bigl(\big|(\mathcal{G}_r^*-\mathbb{I})A(k)\mathcal{G}_r\big|\bigr)+\mathrm{tr}\bigl(\big|A(k)(\mathcal{G}_r-\mathbb{I})\big|\bigr)dk\\
    & \leq\int_{[0,1]^d}\mathrm{tr}(|A(k)|)\|\mathcal{G}^*_r-\mathbb{I}\|+\mathrm{tr}(|A(k)|)\|\mathcal{G}_r-\mathbb{I}\|dk
    \\
    &
    =2\|\mathcal{G}_r-\mathbb{I}\|\cdot\mathcal{T}(|A|).
\end{align*}
But then $\tilde\beta$ inherits the strong continuity with respect to $\|\cdot\|_\mathcal{T}$ from $\beta$ due to \eqref{eq: relation beta and beta tilde}.  
In particular, for $j\in\{1,...,d\}$, the infinitesimal generators $\tilde \nabla_j$ of $\mathbb{R}\ni t\mapsto \tilde \beta _{te_j}$ are closed unbounded *-derivations on $\mathcal{A}_d^\mathcal{T}$ whose domains $D(\tilde \nabla_j)$ are the same as the domains $D(\nabla_j)$ of the infinitesimal generators of $\beta$.  
Therefore, replacing $\nabla_j$ by $\tilde \nabla_j$ in the definition of the Chern cocycles \eqref{eq: definition Chern cocycle} also yields a cyclic $n$-cocycle on the Banach *-algebra $C^1(\mathcal{A}_d^\mathcal{T})$, namely one can set
\begin{equation}
    \label{eq: def of Bloch Floquet chern}
    \tilde{\mathrm{Ch}}_J^{\mathcal{A}_d}(a_0,...,a_n)\coloneqq c_n\sum_{\sigma\in S_n}\mathrm{sgn}(\sigma)\mathcal{T}\bigl(a_0\tilde \nabla_{j_{\sigma(1)}}a_1...\tilde \nabla_{j_{\sigma(n)}}a_n\bigr),\qquad \;a_0,...,a_n\in C^1(\mathcal{A}_d^\mathcal{T})
\end{equation}
for an ordered subset $J=\{j_1,...,j_n\}\subseteq \{1,...,d\}$. We will call \eqref{eq: def of Bloch Floquet chern} the Bloch-Floquet version of the Chern cocycle, which is different from the Zak version \eqref{eq: definition Chern cocycle}. Both versions are frequently used in the physics literature (see {\it e.g.}  \cite{Oz}), and the following lemma shows that they yield the same pairings with the $K$-groups of $\mathcal{A}_d$ and thus the same topological invariants.  Let us first recall some notions from cyclic cohomology (see {\it e.g.} \cite[Chapter 3]{Con1} for more details).  For $n\in\mathbb{N}_0$, let $\Coc_n(C^1(\mathcal{A}_d^\mathcal{T}))$ be the vector space of all $(n+1)$-linear functionals $\varphi$ on the algebra $C^1(\mathcal{A}_d^\mathcal{T})$ into $\mathbb{C}$ which satisfy 
\begin{equation*}
    \varphi (a_1,...,a_n,a_0)=(-1)^n\varphi(a_0,...,a_n)\qquad \text{ for all }a_j\in C^1(\mathcal{A}_d^\mathcal{T}).
\end{equation*}
With the Hochschild coboundary maps $b_n:\Coc_n(C^1(\mathcal{A}_d^\mathcal{T}))\rightarrow \Coc_{n+1}(C^1(\mathcal{A}_d^\mathcal{T}))$ given by
\begin{equation*}
    (b_n\varphi)(a_0,...,a_{n+1})=\sum_{j=0}^n(-1)^j\varphi(a_0,...,a_ja_{j+1},...,a_{n+1})+(-1)^{n+1}\varphi(a_{n+1}a_0,a_1,...,a_n),
\end{equation*}
one has a cochain complex $(\Coc_n(C^1(\mathcal{A}_d^\mathcal{T})), b_n)$ whose cohomology $HC^*(C^1(\mathcal{A}_d^\mathcal{T}))$ is called the cyclic cohomology of the algebra $C^1(\mathcal{A}_d^\mathcal{T})$. For $\varphi\in \ker(b_n)\subseteq \Coc_n(C^1(\mathcal{A}_d^\mathcal{T}))$, we will denote by $[\varphi]\in HC^n(C^1(\mathcal{A}_d^\mathcal{T}))$ the corresponding equivalence class $\varphi+\mathrm{ran}(b_{n-1})\subseteq \ker (b_n)$. 
\begin{lemma}
    \label{lemma: Bloch Floquet version of Chern}
   One has $\bigl[\tilde{\mathrm{Ch}}_J^{\mathcal{A}_d}\bigr]=\bigl[\mathrm{Ch}_J^{\mathcal{A}_d}\bigr]$ for all ordered subsets $J=\{j_1,...,j_n\}\subseteq \{1,...,d\}$.  
    In particular, 
    \begin{equation}
        \label{eq: equality Zak BF chern pairing}
        \bigl\langle\tilde{\mathrm{Ch}}_J^{\mathcal{A}_d}, g\bigr\rangle=\bigl\langle\mathrm{Ch}_J^{\mathcal{A}_d},g\bigr\rangle\qquad \text{ for all }g\in K_{n\,\mathrm{mod}2}(\mathcal{A}_d).
    \end{equation}
\end{lemma}
\begin{proof}
To show that $\bigl[\tilde{\mathrm{Ch}}_J^{\mathcal{A}_d}\bigr]=\bigl[\mathrm{Ch}_J^{\mathcal{A}_d}\bigr]$ one has to check $\tilde{\mathrm{Ch}}_J^{\mathcal{A}_d}-\mathrm{Ch}_J^{\mathcal{A}_d}\in \mathrm{ran}(b_{n-1})$. 
Then    \eqref{eq: equality Zak BF chern pairing} is a standard consequence of this (see {\it e.g.}  \cite[Section 3.3]{Con1}). 
    
\vspace{.1cm}
    
    By construction, the infinitesimal generator of $t\mapsto \gamma_{te_j}$ is given by $\delta_j=[v_j,\cdot]$, where $v_j\in C(\mathbb{R}^d, B(L^2([0,1]^d)))$ and $v_j(k)\in B(L^2([0,1]^d))$ is the multiplication operator by $2\pi ix_j$. As $v_j(k)$ is, in particular, independent of $k$, one has $v_jC^1(\mathcal{A}_d^\mathcal{T}),\,C^1(\mathcal{A}_d^\mathcal{T})v_j\subseteq C^1(\mathcal{A}_d^\mathcal{T})$ as well as $\nabla_i(v_ja)=v_j\nabla_i(a)$ and $\nabla_i(av_j)=\nabla_i(a)v_j$ for all $a\in C^1(\mathcal{A}_d^\mathcal{T})$.  
    For $s\in [0,1]$ and $j\in\{1,...,d\}$ define $\nabla_j^{(s)}=\nabla_j+s[v_j,\cdot]$. Since for each $s$, the derivations $\nabla_j^{(s)}$ on $C^1(\mathcal{A}_d^\mathcal{T})$ commute pairwise on a dense subalgebra and satisfy $\mathcal{T}\circ \nabla^{(s)}_j=0$, setting
    \begin{equation*}
        \varphi^{(s)}(a_0,...,a_n)=c_n\sum_{\sigma\in S_n}\mathrm{sgn}(\sigma)\mathcal{T}\bigl(a_0 \nabla^{(s)}_{j_{\sigma(1)}}a_1... \nabla^{(s)}_{j_{\sigma(n)}}a_n\bigr), \qquad a_0,...,a_n\in C^1(\mathcal{A}_d^\mathcal{T}),
    \end{equation*}
    yields a family of cyclic $n$-cocycles which interpolates between $\varphi^{(0)}=\mathrm{Ch}_J^{\mathcal{A}_d}$ and $\varphi^{(1)}=\tilde {\mathrm{Ch}}_J^{\mathcal{A}_d}$. 
    Then also 
    \begin{equation*}
        \frac{d}{ds}\varphi^{(s)}\in \Coc_{n}(C^1(\mathcal{A}_d^\mathcal{T})).
    \end{equation*}
    For $l\in \{1,...,n\} $ and $s\in[0,1]$ define $\psi_l ^{(s)}$ by 
    \begin{equation*}
        \psi^{(s)}_l(a_0,...,a_{n-1})=c_n\sum_{\sigma\in S_{n}}\mathrm{sgn}(\sigma)\mathcal{T}\bigl(a_0\nabla^{(s)}_{j_{\sigma(1)}}(a_1)...\nabla^{(s)}_{j_{\sigma(l-1)}}(a_{l-1})v_{j_{\sigma(l)}}\nabla^{(s)}_{j_{\sigma(l+1)}}(a_{l})...\nabla^{(s)}_{j_{\sigma(n)}}(a_{n-1})\bigr),
    \end{equation*}
    and set $\psi^{(s)} =\sum_{l=1}^n (-1)^l\psi_l ^{(s)}$. 
    Let us claim that for all $s\in[0,1]$
    \begin{equation}
        \label{eq: claim Hochschild coboundary}
        \psi^{(s)}\in \Coc_{n-1}\bigl(C^1(\mathcal{A}_d^\mathcal{T})\bigr)
        \quad\text{ and }\quad b_{n-1}\psi^{(s)}=\frac{d}{ds}\varphi^{(s)} .
    \end{equation}
    Then indeed
    \begin{equation*}
        \tilde{\mathrm{Ch}}_J^{\mathcal{A}_d}-\mathrm{Ch}_J^{\mathcal{A}_d}=\int_0^1\frac{d}{ds}\varphi^{(s)}ds\in \mathrm{ran}(b_{n-1})
    \end{equation*}
    as claimed. This procedure is very similar to standard strategies to establish that certain cyclic cocycles are Hochschild coboundaries (compare {\it e.g.}  \cite[Proposition 3.1.8]{Con1}).

\vspace{.1cm}
    
    To prove \eqref{eq: claim Hochschild coboundary}, one can first check explicitly using the Leibniz rule $\nabla^{(s)}_j(ab)=\nabla_j^{(s)}(a)b+a\nabla_j^{(s)}(b)$ as well as $\nabla_j^{(s)}(v_ia)=v_i\nabla_j^{(s)}(a)$ and $\mathcal{T}\circ\nabla_j^{(s)}=0$ that, for $l\in\{1,...,n-1\}$, 
        \begin{align*}
        &\psi_l^{(s)}(a_1,...,a_{n-1},a_0)\\
        &=c_n\sum_{\sigma\in S_{n}}\mathrm{sgn}(\sigma)\mathcal{T}\bigl(a_1\nabla^{(s)}_{j_{\sigma(1)}}(a_2)...\nabla^{(s)}_{j_{\sigma(l-1)}}(a_{l})v_{j_{\sigma(l)}}\nabla^{(s)}_{j_{\sigma(l+1)}}(a_{l+1})...\nabla^{(s)}_{j_{\sigma(n-1)}}(a_{n-1})\nabla^{(s)}_{j_{\sigma(n)}}(a_{0})\bigr)\\
        &=c_n(-1)^{n-1}\sum_{\sigma\in S_{n}}\mathrm{sgn}(\sigma)\mathcal{T}\bigl(\nabla^{(s)}_{j_{\sigma(1)}}(a_{0})a_1\nabla^{(s)}_{j_{\sigma(2)}}(a_2)...\nabla^{(s)}_{j_{\sigma(l)}}(a_{l})v_{j_{\sigma(l+1)}}\nabla^{(s)}_{j_{\sigma(l+2)}}(a_{l+1})...\nabla^{(s)}_{j_{\sigma(n)}}(a_{n-1})\bigr)\\
        &=(-1)^nc_n\sum_{\sigma\in S_{n}}\mathrm{sgn}(\sigma)\mathcal{T}\bigl(a_{0}\nabla^{(s)}_{j_{\sigma(1)}}(a_1)\nabla^{(s)}_{j_{\sigma(2)}}(a_2)...\nabla^{(s)}_{j_{\sigma(l)}}(a_{l})v_{j_{\sigma(l+1)}}\nabla^{(s)}_{j_{\sigma(l+2)}}(a_{l+1})...\nabla^{(s)}_{j_{\sigma(n)}}(a_{n-1})\bigr)\\
        &= (-1)^n\psi_{l+1}^{(s)}(a_0,...,a_{n-1}),
        \end{align*}
    and similarly, for $a_j\in C^1(\mathcal{A}_d^\mathcal{T})$, 
        \begin{align*}
        \psi_n^{(s)}(a_1,...,a_{n-1},a_0)
&        =c_n\sum_{\sigma\in S_{n}}\mathrm{sgn}(\sigma)\mathcal{T}\bigl(a_1\nabla^{(s)}_{j_{\sigma(1)}}(a_2)...\nabla^{(s)}_{j_{\sigma(n-2)}}(a_{n-1})\nabla^{(s)}_{j_{\sigma(n-1)}}(a_{0})v_{j_{\sigma(n)}}\bigr)\\
&        =c_n(-1)^{\mathfrak{s}(n)}\sum_{\sigma\in S_{n}}\mathrm{sgn}(\sigma)\mathcal{T}\bigl(\nabla^{(s)}_{j_{\sigma(2)}}(a_{0})v_{j_{\sigma(1)}}a_1\nabla^{(s)}_{j_{\sigma(3)}}(a_2)...\nabla^{(s)}_{j_{\sigma(n)}}(a_{n-1})\bigr)\\
  &      =(-1)^{\mathfrak{s}(n)+1}\psi_1^{(s)}(a_0,...,a_{n-1})
  \\
  &
  =\psi_1^{(s)}(a_0,...,a_{n-1}),
        \end{align*}
    where $\mathfrak{s}(n)=n$ for $n$ odd and $\mathfrak{s}(n)=n-1$ for $n$ even yields the sign of the permutation associated with the change of variables in the sum going from the second to the third line. 
    But then in total
    \begin{align*}
        \psi^{(s)}(a_1,...,a_{n-1},a_0) & =\sum_{l=1}^{n}(-1)^l\psi_l^{(s)}(a_1,...,a_{n-1},a_0)
        \\
        &
        =\sum_{l=1}^n(-1)^{l-1}(-1)^n\psi_l^{(s)}(a_0,...,a_{n-1})\\
        & =(-1)^{n-1}\psi^{(s)}(a_0,...,a_{n-1}),
    \end{align*}
    which shows that indeed $\psi^{(s)}\in \Coc_{n-1}(C^1(\mathcal{A}_d^\mathcal{T}))$ for each $s\in[0,1]$.  
    Lastly, one can compute explicitly by using the Leibniz rule again that 
    \begin{align*}
        & \sum_{j=0}^{n-1}(-1)^j\psi_l^{(s)}(a_0,...,a_ja_{j+1},...,a_n)+(-1)^n\psi_l^{(s)}(a_na_0,a_1,...,a_{n-1})\\
        & =(-1)^lc_n\sum_{\sigma\in S_{n}}\mathrm{sgn}(\sigma)\mathcal{T}\bigl(a_0\nabla^{(s)}_{j_{\sigma(1)}}(a_1)\cdots\nabla^{(s)}_{j_{\sigma(l-1)}}(a_{l-1})[v_{j_{\sigma(l)}},a_l]\nabla^{(s)}_{j_{\sigma(l+1)}}(a_{l+1})\cdots \nabla^{(s)}_{j_{\sigma(n)}}(a_{n})\bigr)
    \end{align*}
    for each $l\in\{1,...,n\}$ and $s\in [0,1]$. 
    But then 
    \begin{align*}
        b_{n-1} & \psi^{(s)}(a_0,...,a_n)=\sum_{l=1}^n(-1)^l\sum_{j=0}^{n-1}(-1)^j\psi_l^{(s)}(a_0,...,a_ja_{j+1},...,a_n)+(-1)^n\psi_l^{(s)}(a_na_0,a_1,...,a_{n-1})\\
        & =\sum_{l=1}^n(-1)^{2l}c_n\sum_{\sigma\in S_{n}}\mathrm{sgn}(\sigma)\mathcal{T}\bigl(a_0\nabla^{(s)}_{j_{\sigma(1)}}(a_1)...\nabla^{(s)}_{j_{\sigma(l-1)}}(a_{l-1})[v_{j_{\sigma(l)}},a_l]\nabla^{(s)}_{j_{\sigma(l+1)}}(a_{l+1})...\nabla^{(s)}_{j_{\sigma(n)}}(a_{n})\bigr)\\
        & =\frac{d}{ds}\varphi^{(s)}(a_0,...,a_n)
    \end{align*}
    for each $s\in[0,1]$ as claimed. 
\end{proof}

\noindent {\bf Acknowledgements:} AI was used for proofreading of the manuscript. This work  was supported by the DFG grant SCHU 1358/8-1. The authors declare that the data supporting the findings of this study are available within the paper. 


\end{document}